\documentclass[
    aps,prx,amsmath, amssymb, reprint, author-numerical,
    twocolumn, nofootinbib, superscriptaddress, noshowpacs,
    floatfix
]{revtex4-2}

\setcitestyle{numbers,square}


\usepackage[T1]{fontenc}
\usepackage[utf8]{inputenc}
\usepackage{lmodern}
\usepackage[english]{babel}
\makeatletter
\let\l@en\l@english
\expandafter\let\csname l@en-GB\endcsname\l@english
\makeatother
\usepackage{enumitem}
\usepackage{amsmath, amssymb}

\usepackage{xcolor}
\usepackage{graphicx}
\setcitestyle{numbers,square}
\usepackage{tabularray}
\usepackage{mathtools}
\usepackage{physics}
\usepackage{subcaption}
\usepackage{caption}
\DeclareCaptionFont{capsize}{\fontsize{9.5pt}{11pt}\selectfont}
\usepackage{comment}

\usepackage{hyperref}
\hypersetup{
    colorlinks=true,
    linktoc=page,
    linkcolor={myblue},
    citecolor={myred},
    urlcolor={myred}
}

\definecolor{myred}{HTML}{A8473C}
\definecolor{chillred}{HTML}{da8d83}
\definecolor{darkgreen}{HTML}{006457}
\definecolor{lightgreen}{HTML}{448d3d}
\definecolor{corrorange}{HTML}{D35400}
\definecolor{mycyan}{HTML}{009df8}
\definecolor{mypurple}{HTML}{ae54a2}
\definecolor{myorange}{RGB}{234, 160, 63}
\definecolor{myceleste}{HTML}{9cbfdf}
\definecolor{myblue}{HTML}{3a4856}
\definecolor{mygray}{RGB}{154, 154, 154}
\definecolor{rect}{rgb}{0.2,0.45,0.9}
\definecolor{myyellow}{HTML}{ebae34}
\definecolor{corrviolet}{HTML}{8E44AD}
\usepackage{titlesec}

\setlist{beginpenalty=10000}

\titleformat{\section}[block]
  {\centering\normalsize\bfseries}
  {\thesection.}
  {0.5em}
  {\MakeUppercase}
\titleformat{\subsection}[block]
  {\centering\normalsize\bfseries}
  {\thesubsection.}
  {1em}
  {}

\titleformat{\subsubsection}[block]
  {\centering\normalsize\bfseries\itshape}
  {\thesubsubsection.}
  {1em}
  {}

\titleformat{\paragraph}[block]
  {\centering\normalsize\itshape}
  {\theparagraph.}
  {1em}
  {}

\titlespacing*{\paragraph}
  {0pt}    
  {2.2ex}    
  {0.7ex}    

\titlespacing*{\subsection}
  {0pt}    
  {3ex}    
  {1.5ex}    
\titlespacing*{\subsubsection}
  {0pt}    
  {2.7ex}    
  {1ex}    
\titlespacing*{\section}
  {0pt}    
  {4ex}    
  {1.5ex}    

\titleformat{name=\paragraph,numberless}[runin]
  {\normalfont\normalsize\bfseries}
  {}
  {0pt}
  {}

\titlespacing*{name=\paragraph,numberless}
  {0pt}
  {1ex}
  {1em}

\makeatletter
\let\orig@makefntext\@makefntext
\renewcommand\@makefntext[1]{%
  \setlength{\parskip}{0pt}%
  \linespread{1}\selectfont
  \orig@makefntext{#1}}
\makeatother

\newcommand{\qrfmap}{https://m4gic42.github.io/qrf-map/}
\newcommand{\maplink}[2]{\href{\qrfmap\##1}{#2}}

\renewcommand{\doi}[1]{\href{https://doi.org/#1}{\urlstyle{rm}\nolinkurl{doi:#1}}}

\setlist[itemize]{leftmargin=1.2em}
\setlist[enumerate]{leftmargin=2em}
\makeatletter
\def\post@absbox{\par\dimen@\prevdepth\nointerlineskip
  \vbox to 8pt{\vskip 14.65pt
    \hbox{\let\addcontentsline\@gobblethree\let\phantomsection\relax
      \bib@device{\textwidth}{245.5\p@}}\vss}%
  \prevdepth\dimen@}
\makeatother

\begin{document}

\title{A unified algebraic framework for quantum reference frames}
\begin{abstract}
We present a simple unified algebraic framework that reproduces all current approaches to ideal quantum reference frames (QRFs) for $N$ particles on a line. The framework rests on three conceptual elements: (I) the degree of belief in an external structure, (II) the choice of quantum reference systems and the observables defined relative to them, as described from the perspective of a hypothetical external agent, and (III) the set of observables actually directly accessible to the internal agents. Within it, all these approaches to QRFs are recovered using only standard quantum information tools. The result is a clear overview of the landscape of approaches and their connections, complemented by an \href{https://m4gic42.github.io/qrf-map/}{interactive meta-map}. We find that, in this setting, all approaches are realizations of standard quantum mechanics in different tensor product structures and with different accessible information. In particular, the distinction between physical and gauge symmetries in some of these approaches reduces to a difference in belief about the external structure, with no operational consequences for internal agents. Finally, we discuss the limitations of this idealized setting, in which a Heisenberg cut shared by all agents sidesteps the description of preparation and measurement within the perspectives, and argue that genuinely new features require non-ideal frames or perspective-dependent Heisenberg cuts.
\end{abstract}

\author{Alberto Spalvieri}
\affiliation{University of Vienna, Faculty of Physics, Vienna Doctoral School in Physics, and Vienna Center for Quantum Science and Technology (VCQ), Boltzmanngasse 5, A-1090 Vienna, Austria}
\affiliation{Institute for Quantum Optics and Quantum Information - Vienna, Austrian Academy of Sciences, Vienna, Austria}
\author{Giacomo Boschi}
\affiliation{Université Paris Cité, Laboratoire Matériaux et Phénomènes Quantiques, 75013 Paris, France}
\author{Anne-Catherine de la Hamette}
\affiliation{Institute for Theoretical Studies, ETH Zürich, Scheuchzerstrasse 70, 8006 Zürich, Switzerland}
\affiliation{Institute for Theoretical Physics, ETH Zürich, Wolfgang-Pauli-Strasse 27, 8093 Z\"urich, Switzerland}
\author{\v{C}aslav Brukner}
\affiliation{University of Vienna, Faculty of Physics, Vienna Doctoral School in Physics, and Vienna Center for Quantum Science and Technology (VCQ), Boltzmanngasse 5, A-1090 Vienna, Austria}
\affiliation{Institute for Quantum Optics and Quantum Information - Vienna, Austrian Academy of Sciences, Vienna, Austria}
\maketitle

\linespread{1}
\setlength{\parskip}{6pt plus 2pt}
\setlength{\parindent}{0pt}

\section{Introduction}

In recent years, there has been increasing interest in the concept of quantum reference frames (QRFs), with the aim of extending the notions of reference frame and coordinates from classical systems to fully quantum ones \cite{aharonov_charge_1967,aharonov_quantum_1984,Rovelli_1991_QRF,Kitaev_2004,bartlett_reference_2007,angelo_physics_2011,Palmer_2014}. At the heart of this programme is the idea that physical perspectives should be allowed to be quantum, given that the ``clocks'' and ``rods'', or even entire laboratories, through which we operationally describe time and space may themselves be quantum systems.

Motivated by different mathematical techniques and interpretational emphases, several approaches to QRFs have been developed, including the Quantum Information Theoretic (QIT) approach \cite{bartlett_reference_2007,poulin_dynamics_2007,bartlett_quantum_2009,angelo_physics_2011,Palmer_2014,smith_quantum_2016}, the Operational approach \cite{Loveridge_2016,miyadera_approximating_2016,loveridge_symmetry_2018,Glowacki_2023,carette_operational_2025_c}, the Perspectival approach \cite{giacomini_quantum_2019_c,flaminiagiacomini_relativistic_2019_c,delaHamette_2020,Giacomini_2021,ballesteros_group_2021,apadula_quantum_2024_c,kabel_quantum_2025_c,wang_relational_2024,cepollaro2024,luppi_reduced_2026, valente_mutual_2026}, the Perspective Neutral approach \cite{vanrietvelde_change_2020,Vanrietvelde_2018b,Hoehn_2018a,hoehn_trinity_2021,hamette_perspectiveneutral_2021,Hoehn_2021,aliahmad_quantum_2022,Hoehn_2023_subsystems,araujo-regado_relational_2025}, and the Compositional approach (often referred to as the Extra Particle approach) of Refs.~\cite{castro-ruiz_relative_2025,garmier_perspectives_2025,sahdo_compositionality_2026}. While several works have pointed out relations between these different approaches \cite{castro-ruiz_interpreting_2025_c,doat_what_2026,hamette_accessibility_2026_c, palumbo_framedependent_2026,sahdo_compositionality_2026,vuyst_relation_2026_c}, the discussion has often emphasized their conceptual differences, without fully clarifying whether these differences are fundamental or rather reflect different descriptions of a common physical situation.

To address this question, we consider throughout this work the relational description of what we refer to as \emph{internal agents}, who can individually access only certain observables and who can classically communicate with each other, thereby comparing their perspectives and possibly inferring a QRF model of the situation they are in (see Section~\ref{sec:persp}). This means that we associate the relational description provided by each approach with such agents, irrespective of whether the original works explicitly refer to them. \textit{The reference systems they use are taken to be ideal QRFs}, meaning that the different states of a reference, such as its different positions, are perfectly distinguishable.

Most importantly, we assume here that \textit{all agents share the same Heisenberg cut}, even if in general they might not share the same measurement apparatus, and thus the same information. This distinguishes our setting from Wigner's friend scenarios, in which an agent can be described as a quantum system by another, so that the cut is placed differently for each of them~\cite{wigner_remarks_1961,bruknerproblem2017,bong_strong_2020,Schmid_2023,adlam_wigners_2025a,biagio_adlams_2026_c}. \textit{Here, instead, internal agents should be understood simply as different experimenters who share the same classical world and can therefore communicate their measurement outcomes. Their perspectives differ only in the reference systems they use and the observables they can access.} We consider this to be an important limitation, since it excludes the scenarios in which different perspectives can come into conflict~\cite{frauchiger_quantum_2018,brukner_nogo_2018,baumann_measurement_2016,delsanto2025} (see also Section~\ref{sec:epilogue}).

\begin{figure*}[t]
    \centering
    \begin{subfigure}{0.28\textwidth}
        \centering
        \includegraphics[width=\textwidth]{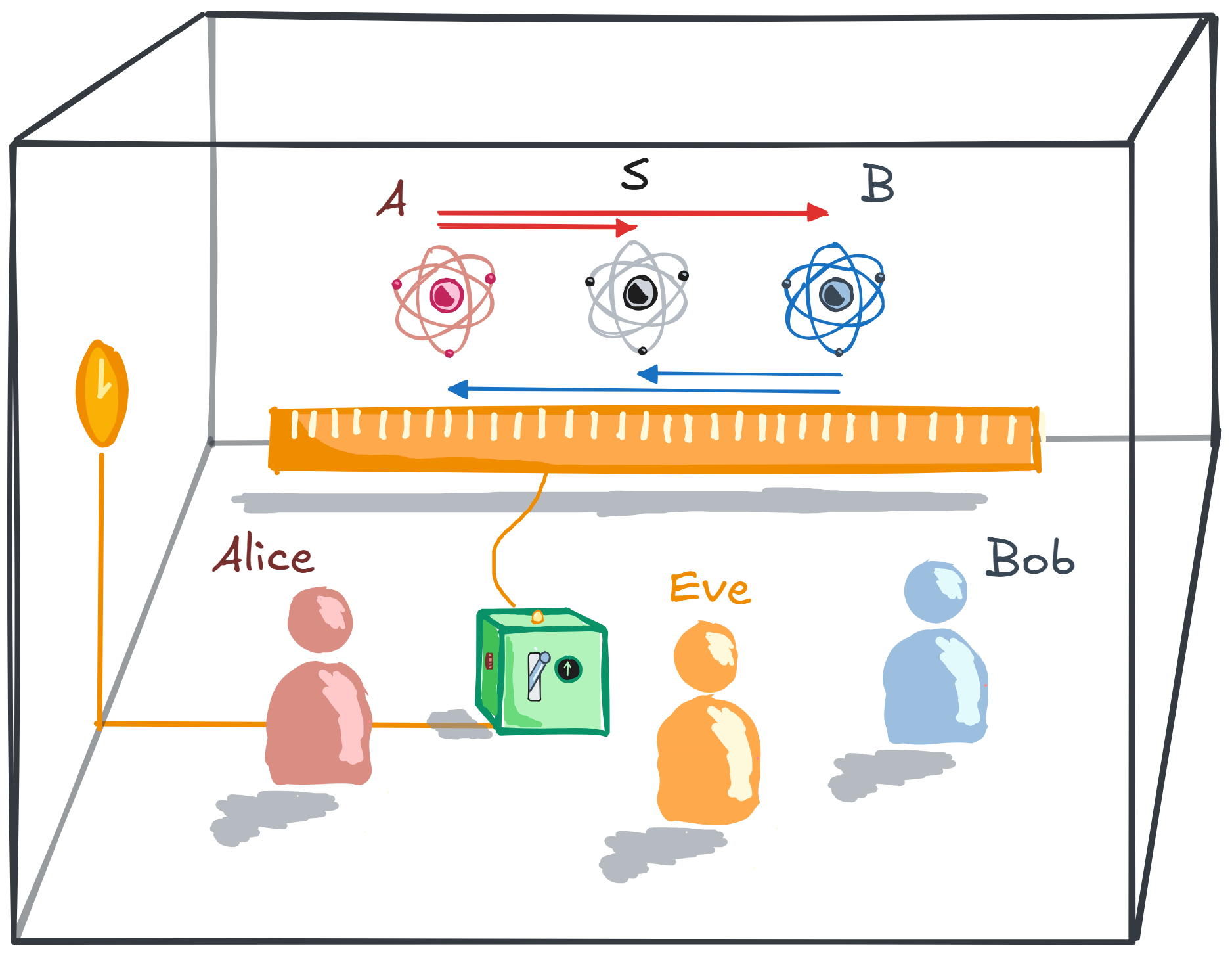}
    \caption{Symmetry-based approach. The yellow ruler and clock represent the reference frame of the external agent Eve.}
        \label{fig:a}
    \end{subfigure}
    \hfill
    \begin{subfigure}{0.28\textwidth}
        \centering
        \includegraphics[width=\textwidth]{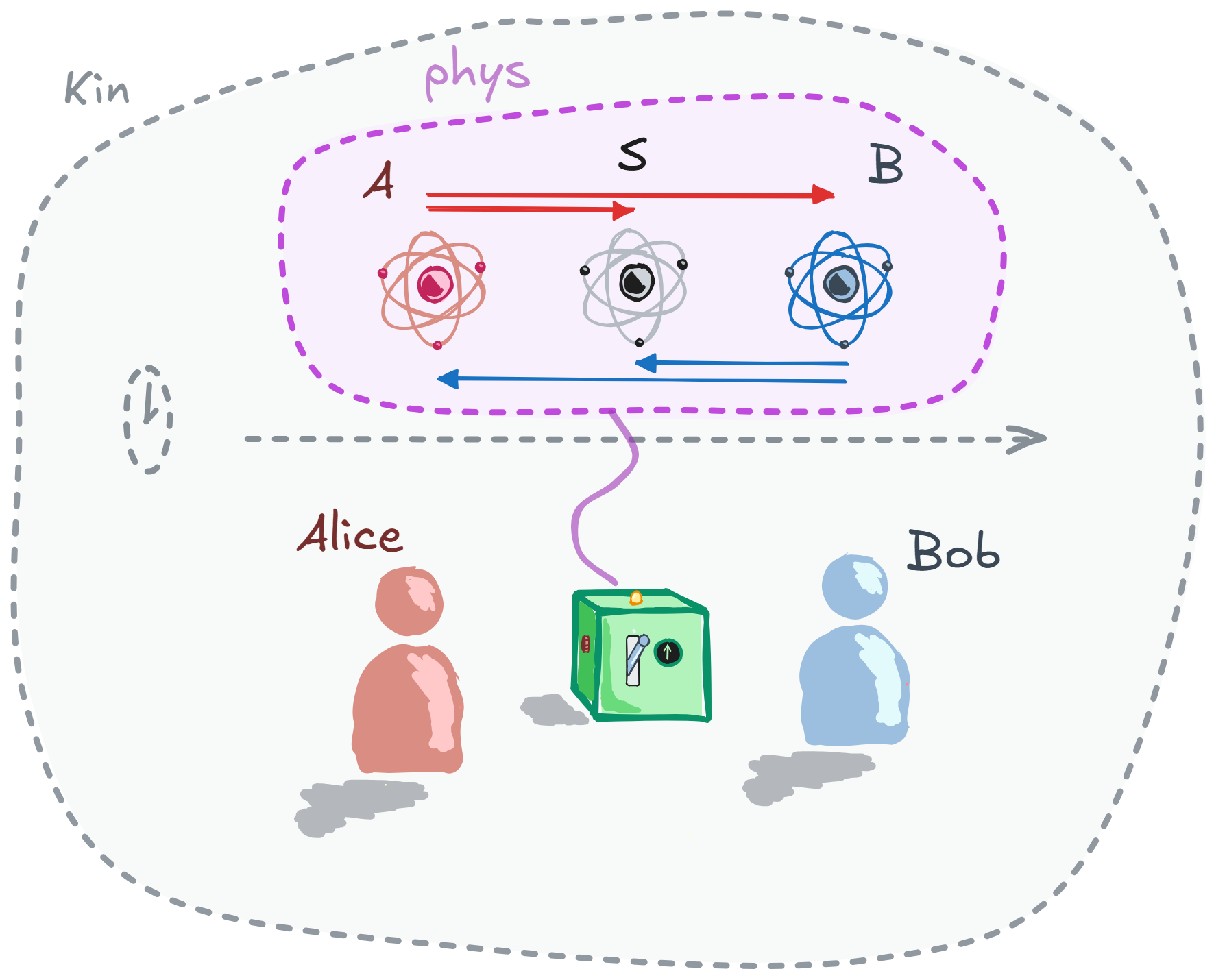}
    \caption{Gauge-based approach. Dotted lines represent non-physical mathematical constructions.}
        \label{fig:b}
    \end{subfigure}
    \hfill
    \begin{subfigure}{0.30\textwidth}
        \centering
        \includegraphics[width=\textwidth]{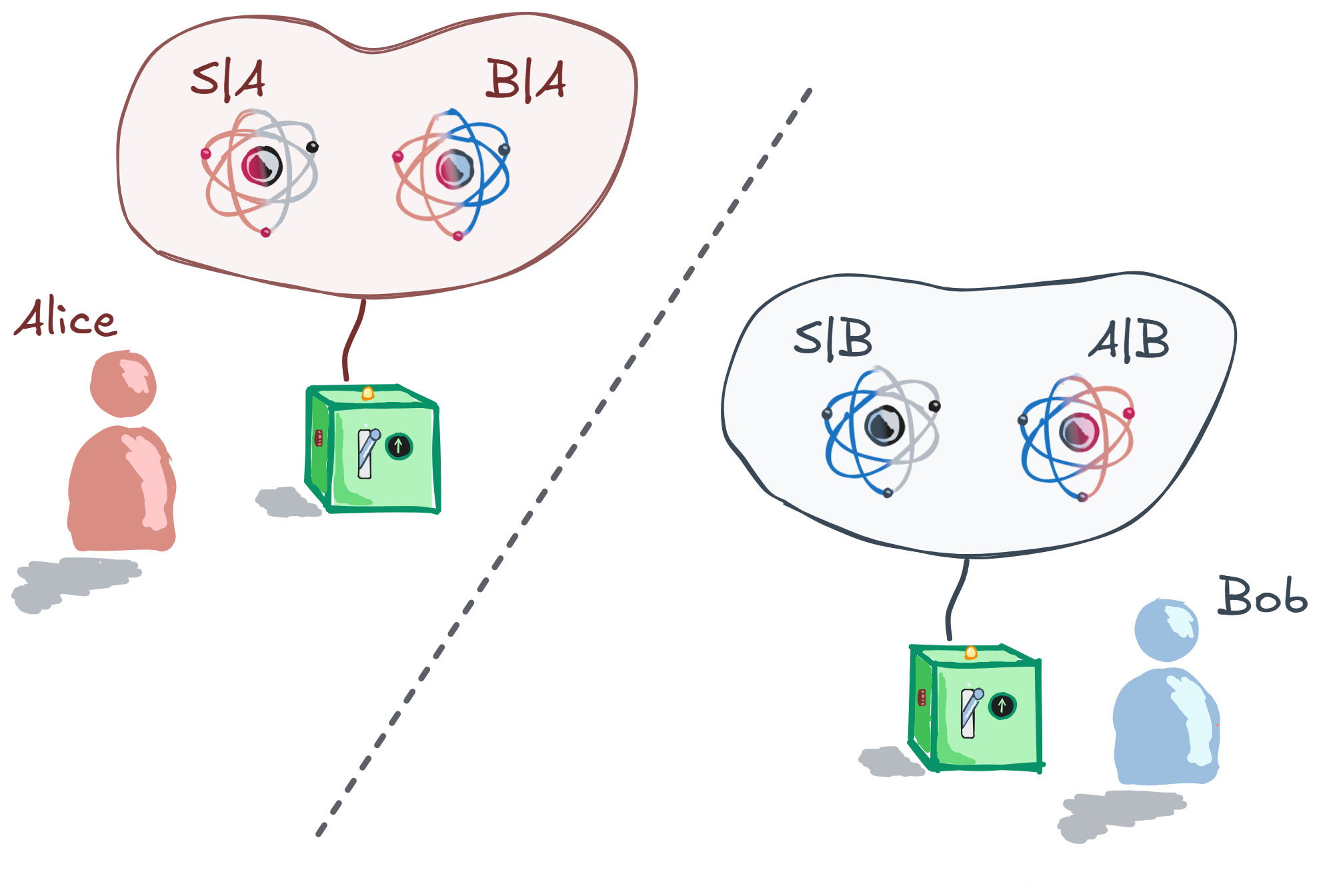}
    \caption{Perspectival approach. The dotted line separates the two internal perspectives; red (blue) shading denotes systems relative to $A$ ($B$).}
        \label{fig:c}
    \end{subfigure}
    \caption{Schematic overview of the three types of approaches to QRFs. The quantum systems $A$ and $B$ are used as references by the agents Alice and Bob, respectively, and $S$ is another quantum system. The green box represents the measurement apparatus with which the agents perform their measurements and which, together with them, lies on the classical side of the Heisenberg cut. Note that there could also be several apparatuses, each used by a different agent. In (c), shaded colours indicate that only two of the three systems can be considered, each relative to the other.}
    \label{fig:approaches_types}
\end{figure*}

Existing approaches to QRFs differ, first of all, in their starting point. Those that start from an external description fall broadly into two types. In \textbf{gauge-based} approaches, this external description is usually expressed through constraints and by employing the structure of the Dirac quantization of gauge theories (Figure~\ref{fig:b}). In what we call \textbf{symmetry-based} approaches (by ``symmetry'' we mean physical symmetries, not gauge redundancies), instead, one starts from an external reference frame and then removes, restricts, or relativizes the information that is not accessible to internal agents (Figure~\ref{fig:a}). A different route, referred to as the \textbf{Perspectival} approach, attempts to describe the situation directly from the internal perspectives, without assuming an external reference frame a priori, but possibly inferring one from the internal descriptions (Figure~\ref{fig:c}).

We propose a unified algebraic framework for QRFs that encompasses all the routes and approaches discussed above as special cases. It rests on the following three elements, whose operational meaning will become clearer throughout the paper:
\begin{enumerate}[label=\textnormal{(\Roman*)}]

    \item \label{th1}\textbf{Degree of belief in an external structure.}
    This specifies whether the external reference frame is assumed to be a purely mathematical construction without physical existence, as in gauge-based approaches, or to exist physically but be inaccessible to the internal agents, as in symmetry-based approaches. The Perspectival approach instead takes the internal descriptions as its starting point, from which an external description of either kind may be inferred, depending on the agents' beliefs.
    \item \label{th2}\textbf{Choice of quantum reference systems and the observables defined relative to them.}
    This specifies which quantum systems are employed as reference systems by the internal agents and the observables defined relative to them, as described from the perspective of a hypothetical external agent. 

    \item \label{th3}\textbf{Accessible set of observables.}
    This specifies which observables are directly accessible to the internal agents.
\end{enumerate}

We show that different choices of these three elements specify the main QRF approaches mentioned above. In particular, under certain restrictions on the accessible algebras associated with the internal perspectives, \textit{the distinction between symmetry-based and gauge-based approaches reduces to a difference in belief} about the status of an ideal external reference frame: whether it exists but is inaccessible, or whether it is unphysical at the fundamental level and just a mathematical construction. In that case, the difference between the two descriptions has no operational consequences for the internal agents.

To summarize the purpose of this work, our aim is not to propose a new approach to QRFs. Rather, our goal is deliberately more modest: to provide a straightforward and accessible framework that coherently organizes known results, originally derived in different contexts, within a \textit{single} common language. In particular, we show that the three elements identified above are sufficient to determine the corresponding QRF treatment for a given symmetry group in a given approach. This allows one to compare different approaches without having to take as fundamental concepts and terminologies specific to any one of them, such as ``strong'' versus ``weak'' symmetrization, reduction maps, relativization maps, and related constructions. While these notions remain useful within their respective formulations, relying on them as starting points can obscure the relations between approaches and create unnecessary conceptual separation.

The present work should therefore be understood primarily as a work of \textit{synthesis} and \textit{simplification}: it does not seek to multiply frameworks, but to clarify how several existing ones fit within a common structural picture. In this spirit, its novelty lies in developing a unified and simple framework for ideal QRFs that incorporates the various approaches and allows one to switch between them in a mathematically consistent and physically justified way. We \textbf{strongly encourage} the reader to consult the \href{https://m4gic42.github.io/qrf-map/}{interactive meta-map} and to explore it while reading the paper, since it contains by itself most of the information needed to understand the present work. In addition, many key concepts throughout the text are linked directly to the corresponding entries of the meta-map, so that the reader can open them at any point while reading.

\section{The framework}\label{sec:framework}
As already discussed, we consider ideal QRFs and a Heisenberg cut shared by all agents. As in standard quantum mechanics, all the states assigned to the systems under study can, in principle, be reconstructed operationally through state tomography, that is, by repeating measurements on many copies. All the states considered in the following are thus taken as reconstructed in this way from the internal perspectives (see Section~\ref{sec:persp}).

\paragraph*{Element (I).} The framework we present is built from an absolute, external description of all systems under study. Internal agents may treat this external perspective in one of two ways. They can regard it as physically real but inaccessible, that is, as the perspective of an external agent Eve whose ``absolute'' quantities (for example those defined with respect to an ideal existing laboratory reference) are in principle measurable by her (Figure~\ref{fig:a}). Alternatively, they can treat it as an unphysical, purely mathematical construction, the so-called ``god’s-eye'' view, whose absolute quantities carry no direct physical meaning for any agent. In this stance the external background plays the role of a \textit{bookkeeping device}, analogous to the gauge-dependent vector potential $A^{\mu}$ in electrodynamics, useful for constructing a global description but not itself physically observable (Figure~\ref{fig:b}). 

The Perspectival approach differs from both stances, as it does not start from the external description at all (Figure~\ref{fig:c}). In this paper, however, we take it as both the landing point and the starting point for all the symmetry-based and gauge-based approaches. Each of these approaches ultimately yields the descriptions available to the internal agents and, conversely, any internal agent begins from their own perspective, without knowledge of the global structure. \emph{The external constructions presented in the following can thus also be read as models that internal agents may formulate to account for their observations, possibly by collaborating with other agents} (see Section~\ref{sec:persp}). Which stance they adopt regarding element (I) is a matter of belief, while their observations constrain which models remain viable within it.

This choice of belief is precisely the first element of our framework, \emph{(I) the degree of belief in an external structure}, and it is what distinguishes the symmetry-based from the gauge-based approaches. In our framework the two constructions differ in how one interprets the emerging invariance: either as arising from physically distinct situations that are distinguishable in principle from Eve's perspective but indistinguishable to internal agents, or as reflecting a mathematical redundancy that renders the different global settings fundamentally inaccessible. In Sections~\ref{sec:symm-based} and~\ref{sec:gauge-based} we explain in more detail if and how this conceptual choice translates into our formalism. 

\paragraph*{Element (II).} Let us now proceed with the next element of our framework. The proposed framework is based on the notion of accessible local algebras. Following the construction of Zanardi et al.\ \cite{zanardi_quantum_2004}, we begin with the full Hilbert space $\mathcal{H}$ describing the system from the external perspective and identify a family of local algebras $\{\mathcal{A}_i\}_{i=1}^N$ satisfying:
\begin{itemize}
    \item \textbf{Local accessibility:} each $\mathcal{A}_i$ corresponds to observables accessible to the external agent;
    \item \textbf{Subsystem independence:} $[\mathcal{A}_i,\mathcal{A}_j]=0$ for $i\neq j$, meaning that all elements of $\mathcal{A}_i$ commute with all elements of $\mathcal{A}_j$;
    \item \textbf{Completeness:}\rule{0pt}{13pt} $\displaystyle \smash[t]{\bigvee_{i=1}^{N} \mathcal{A}_i \cong \bigotimes_{i=1}^{N} \mathcal{A}_i \cong \mathcal{O}}$, where $\mathcal{O}$ denotes the full algebra of operators acting on $\mathcal{H}$.
\end{itemize}
Such a set of algebras induces a tensor product structure (TPS) on the full Hilbert space,
\begin{equation}\label{eq:H_sp_dec}
\mathcal{H}=\bigotimes_{i=1}^{N}\mathcal{H}_i,
\end{equation}
with each $\mathcal{A}_i$ acting non-trivially only on the corresponding factor $\mathcal{H}_i$. 

Choosing a set of local algebras, and thus a TPS, represents the second element of the framework, which we interpret as \emph{(II) the choice of quantum reference systems and the observables defined relative to them}. One must specify which physical systems are used as references by a given internal agent and which observables those QRFs serve to define, as described from the perspective of a hypothetical external agent. \textit{This choice uniquely specifies the Hilbert-space decomposition, providing the natural basis in which the external agent expresses the state associated with the internal perspective}.

The external description we consider consists of $N$ particles on a line. For example, we can identify the following local algebras:
\begin{equation}\label{eq:og_basis}
    \mathcal{A}_i=\langle \hat{x}_i, \hat{p}_i \rangle, 
    \qquad i\in\{1,\dots,N\}.
\end{equation}
The generators $\hat{x}_i$ and $\hat{p}_i$ can represent the position and momentum of each particle measured with respect to a hypothetical absolute frame of Eve, or gauge coordinates in a kinematical Hilbert space, and satisfy the canonical commutation relations. This choice satisfies all three conditions of Zanardi et al.\ and thus identifies the corresponding TPS, decomposing the full Hilbert space as the tensor product of the subspaces of each particle, as in Eq.~\eqref{eq:H_sp_dec}. A generic global state $\rho^E$ of the $N$ systems can therefore be written in the position and momentum bases, respectively, as 
\begin{equation}\label{eq:Eve_state}
\hspace{-0.3em}\rho^E\!=\!\!\int\!\!\mathrm{d}x\,\mathrm{d}x'\rho_x(x,x')|x\rangle\langle x'|\!=\!\!\int\!\!\mathrm{d}p\,\mathrm{d}p'\rho_p(p,p')|p\rangle\langle p'|,
\end{equation}
where we defined $x=(x_1,\dots,x_N)$, $p=(p_1,\dots,p_N)$, $\ket{x}=\ket{x_1,\dots,x_N}$, and $\ket{p}=\ket{p_1,\dots,p_N}$. 
To remain agnostic regarding element (I), we assume this is the natural basis describing the external structure, which defines the description relative to a perfect absolute frame, regardless of whether that perspective is considered as physically real or as a fictitious mathematical construction.

Starting from this default external frame, one can pick element (II) for any internal agent. As we will show, this specifies a precise set of local algebras and hence a TPS of the global Hilbert space, corresponding to the most natural basis that, from the external perspective, is associated with an agent who employs particular quantum systems as references to define specific observables. For example, one can define the decomposition for agent Alice \textit{using particle $k$ to measure the relative positions of all other particles while taking the absolute reference for momentum}. We explore this and other possibilities in the following sections. It is important to stress that, because of the algebraic requirements discussed above, there are restrictions on what a quantum system can serve to define: \textit{for instance, a single particle cannot define both the relative positions and the momenta of the others}.

\paragraph*{Element (III).} The choice of TPS, specified by (II), only determines a collection of local algebras. Since these algebras are still defined on the total Hilbert space, they may contain absolute operators that can only be accessed externally. Thus element (II) is not sufficient to characterize the internal perspectives: \textit{it is merely a refactorization of the full Hilbert space from the external viewpoint}. Therefore, having now determined the model and the natural decomposition for the internal agent of interest, a final element must be fixed to obtain the internal description: \emph{(III) which observables are directly accessible to the internal agents}.

The same choice of (III) can have different physical motivations. In the present framework, all that matters is which elements of the local algebras determined by choice (II) can be used to construct the relational state observed by an internal agent performing state tomography. This is achieved through standard quantum-information-theoretic operations. For example, when the entire particle subsystem $k$ is inaccessible, it is discarded through the partial trace,
\begin{equation}\label{eq:part_trace}
    \mathrm{Tr}_{k}[\bullet]:=\int \mathrm{d} u\,\left(\bra{u}_{k}\otimes\mathbb{I}_{\bar{K}}\right)\,\bullet\,\left(\ket{u}_{k}\otimes\mathbb{I}_{\bar{K}}\right),
\end{equation}
where $\ket{u}_k$ is an orthonormal basis of subsystem $k$ and $\bar{K}$ represents the remaining subsystems. Another discard operation used in this work applies when only the coherences between the elements of a certain orthonormal basis $\ket{v}_k$ of subsystem $k$ are inaccessible. These are removed through the \emph{dephasing channel},\footnote{For non-compact groups, $\ket{v}_k$ is a generalized (Dirac-normalized) basis, and $\ket{v}\bra{v}_k$ is not a projector. Equations~\eqref{eq:part_trace} and~\eqref{eq:deph_chan} are therefore formal, and rigorously correspond to
restricting the state to the observables
that remain accessible. Similarly, the construction of Ref.~\cite{zanardi_quantum_2004} is formulated in finite dimensions, and the local algebras considered here are to be understood as generated by the corresponding Weyl operators.}
\begin{equation}\label{eq:deph_chan}
    \mathcal{D}_{v,k}[\bullet]:=
    \int \mathrm{d}v\,
    \left( \ket{v}\bra{v}_{k}\otimes\mathbb{I}_{\bar {K}}\right)\,\bullet\,
    \left( \ket{v}\bra{v}_k\otimes \mathbb{I}_{\bar {K}} \right).
\end{equation}

In the following section we implement our framework for different choices of elements (I), (II) and (III), showing how appropriate combinations of these three features reproduce the various QRF approaches. 

\section{Reproducing the\texorpdfstring{\protect\\}{} different approaches}
In this section we show how the proposed algebraic framework is capable of reproducing the QRF approaches that start from an external description. The Perspectival approach plays a different role, since in our work we regard it as the landing point of all the other approaches, and we discuss it properly in Section~\ref{sec:persp}. However, since in this section we derive the relational descriptions of all the other approaches, we inevitably also obtain the corresponding Perspectival descriptions. 

We stress that, while we interpret the choices leading to these results using the conceptual elements (I), (II) and (III) introduced above, the correspondence with each approach is established through the specific algebraic and quantum information tools presented earlier. Those tools can, in principle, be applied independently of any interpretation and therefore the results obtained can be regarded as mathematical facts of the formalism.

We begin by making a choice regarding element (I).  In the following section we take the external structure to be physical, which gives the symmetry-based approaches, and in Section~\ref{sec:gauge-based} we take it to be a purely mathematical construction, which leads to the gauge-based ones.
\subsection{Symmetry-based}\label{sec:symm-based}
We start with the symmetry-based approach, which we interpret as taking the external structure and the global description to be real and, in principle, experimentally accessible to an external agent, Eve. Together with her measurement apparatus, Eve lies on the same side of the Heisenberg cut as the other agents, namely the classical one. For the symmetry-based construction, the natural interpretation is thus to adopt the role of the external agent Eve, whose goal is to derive the description observed by internal agents who have access only to quantities measured with respect to their accessible reference systems. Of course, one need not literally occupy Eve’s role to apply the framework: in the shared Heisenberg-cut setting considered here, \emph{internal agents can ``reason as Eve'' and draw analogous conclusions within the limits of the information they can access}.\footnote{In the Compositional approach of Refs.~\cite{castro-ruiz_relative_2025, sahdo_compositionality_2026}, for example, the internal agents are agnostic and regard Eve's existence as hypothetical but useful for building a consistent construction, especially when composing systems.}

\begin{figure}[htbp]
    \includegraphics[scale=0.89]{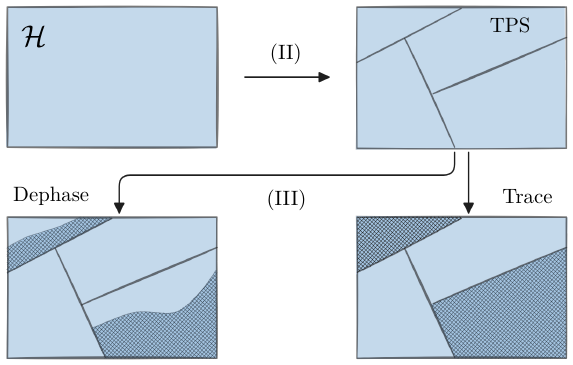}
    \caption{Schematic representation of a possible realization of the framework in the symmetry-based case. The crosshatched regions represent the portions of the space that are discarded.}
    \label{fig:symm_scheme}
\end{figure}

Figure~\ref{fig:symm_scheme} provides a qualitative schematic illustration of how the framework presented in Section~\ref{sec:framework} applies to symmetry-based approaches.

\subsubsection{Element (II) -- which is the reference?}\label{sec:TPS_choice}
Having made a choice for element (I), we can now proceed with (II), namely identifying \emph{the reference system} used by an internal agent, and \emph{the observables defined relative to it}, as described from the external perspective. In our algebraic framework this corresponds to choosing a basis or a TPS of the full Hilbert space of the $N$ particles, as prescribed by the construction of Zanardi et al.\ outlined in Section~\ref{sec:framework}. Note that this choice alone \textit{does not} fully determine the perspective of the internal agents. To derive it, one still has to specify the set of observables directly accessible to them, which corresponds to element (III), addressed in Section~\ref{sec:el_3_symm}.

\paragraph{Relative positions}\label{par:rel_pos}
A natural first step is to determine \textit{how} the internal agent Alice defines position. One possibility is that Alice lacks Eve’s perfect absolute position reference and thus employs particle $k$. This implies that, from the external perspective, Alice defines the positions of the remaining $N-1$ particles as
\begin{equation}\label{eq:rel_pos}
    \hat{r}_{i|k} := \hat{x}_i - \hat{x}_k, \quad i\neq k.
\end{equation}
This choice alone does not fix the associated conjugate momenta, creating an ambiguity in how Alice would define momentum. How to resolve this ambiguity is one of the aspects that distinguishes different approaches.\footnote{See Section 3 of Ref.~\cite{doat_what_2026}, where this ambiguity is presented as a fundamental aspect of the symmetry-based approach, which they refer to as the ``weak approach''.} We illustrate two possibilities and show how our framework provides them naturally (infinitely many others are equally viable). Nevertheless, not all choices would be allowed by the algebraic conditions in Section~\ref{sec:framework}. In fact, choosing momenta defined as relative velocities with respect to the same particle $k$ would break the subsystem independence condition and prevent a valid tensor product structure. Adopting this choice would imply a non-ideal quantum reference frame construction~\cite{Riera2025}, which we do not treat here. For a valid ideal treatment of relative momenta, we need to make a different choice for positions; see Sections~\ref{par:rel_mom} and~\ref{par:rel_pos_mom}.

\paragraph*{Absolute momenta.}
The most straightforward possibility is to take the momenta directly from the original TPS of the full Hilbert space, defining for Alice the canonical pairs
\begin{equation}\label{eq:alice_pair}
    \left\{\,(\hat{x}_i - \hat{x}_k,\, \hat{p}_i)\,\right\}_{\,i \neq k}.
\end{equation}
Note that this is the set of the relational observables defined in the Operational approach through the so-called \textit{relativization map} $\yen$ when applied to the group of 1-D translations,\footnote{For an ideal reference system $k$ and a group $G$ acting on the remaining systems $S$ through $U_S(g)$, the relativization map is defined as~\cite{loveridge_symmetry_2018,carette_operational_2025_c} \[\yen^{k}( A_S)=\int_G \mathrm{d}g\,\ket{g}\!\bra{g}_k\otimes U_S(g) A_S U_S(g)^\dagger.\]
For 1-D translations it gives $\yen^k(\hat x_i)=\hat x_i-\hat x_k$ and $\yen^k(\hat p_i)=\hat p_i$.} and the one chosen in Ref.~\cite{hamette_accessibility_2026_c}.

Now, we need to obtain the new TPS, corresponding to the factorization of the full external Hilbert space which includes the natural basis associated with Alice, determined by her canonical pair choice in Eq.~\eqref{eq:alice_pair}.
To do so we must complete this set of local algebras as prescribed by the algebraic requirements outlined in Section~\ref{sec:framework}. Concretely, we need to add one last local algebra so that the full algebra is recovered, while preserving subsystem independence and the canonical commutation relations. This yields a set of local algebras analogous to the original one in Eq.~\eqref{eq:og_basis}.

This can be achieved by the following choice of local algebras, which we refer to as the \emph{Relative positions -- absolute momenta TPS}:
\begin{equation}\label{eq:rel_pos_abs_mom_LO_AL_A}
    \mathcal{A}_{k|A}=\langle\hat{x}_k,\hat{P}\rangle,\quad\mathcal{A}_{i|A}=\langle \hat{r}_{i|k},\hat{p}_i \rangle,\quad i\neq k,
\end{equation}
where $\hat{P}:=\sum_i \hat{p}_i$ is the total momentum and $\hat{r}_{i|k}$ are the positions relative to particle $k$ defined in Eq.~\eqref{eq:rel_pos}. This set of algebras represents, from Eve's perspective, the observables \emph{potentially} accessible to Alice. Which of them are actually accessible, and hence make up Alice's perspective, is determined only by a choice of element (III), analysed in the next section.

The TPS and basis specified by this choice of algebras can be obtained from Eve's original TPS by the unitary
\begin{equation}\label{eq:triv}
\begin{aligned}
    \mathcal{U}^{rp/am}_{E\to A}
    =&
    \exp\!\left[i\,\hat{x}_k\left(\sum_{i\neq k}\hat p_i\right)\right]\\=&\int \mathrm{d}x\, \ket x\!\bra x_k \otimes\exp\!\left[i\,x\left(\sum_{i\neq k}\hat p_i\right) \right].
\end{aligned}
\end{equation}
This is precisely the refactorization unitary used in recent works on the Compositional approach \cite{sahdo_compositionality_2026}, which is also equivalent to the $N$-particle version of the trivialization map that first appeared in the gauge-based approach of Refs.~\cite{Vanrietvelde_2018b,vanrietvelde_change_2020}. The superscript $rp/am$ stands for Relative positions -- absolute momenta, and analogous superscripts are used for the other TPSs below. A unitary like this exists for any change from Eve's original TPS to any other TPS satisfying the conditions of Section~\ref{sec:framework}, such as those in Eqs.~\eqref{eq:rel_pos_abs_mom_LO_AL_B} and~\eqref{eq:rel_pos_COM_LO_AL_A}, and all those presented in the following. In Appendices~\ref{app:general_U} and~\ref{app:ext_to_int}, we provide a general treatment and derivation of the above unitary and of all the other transformations connecting the TPSs presented below.

\begin{figure}[tbp]
    \centering
    \includegraphics[scale=0.075]{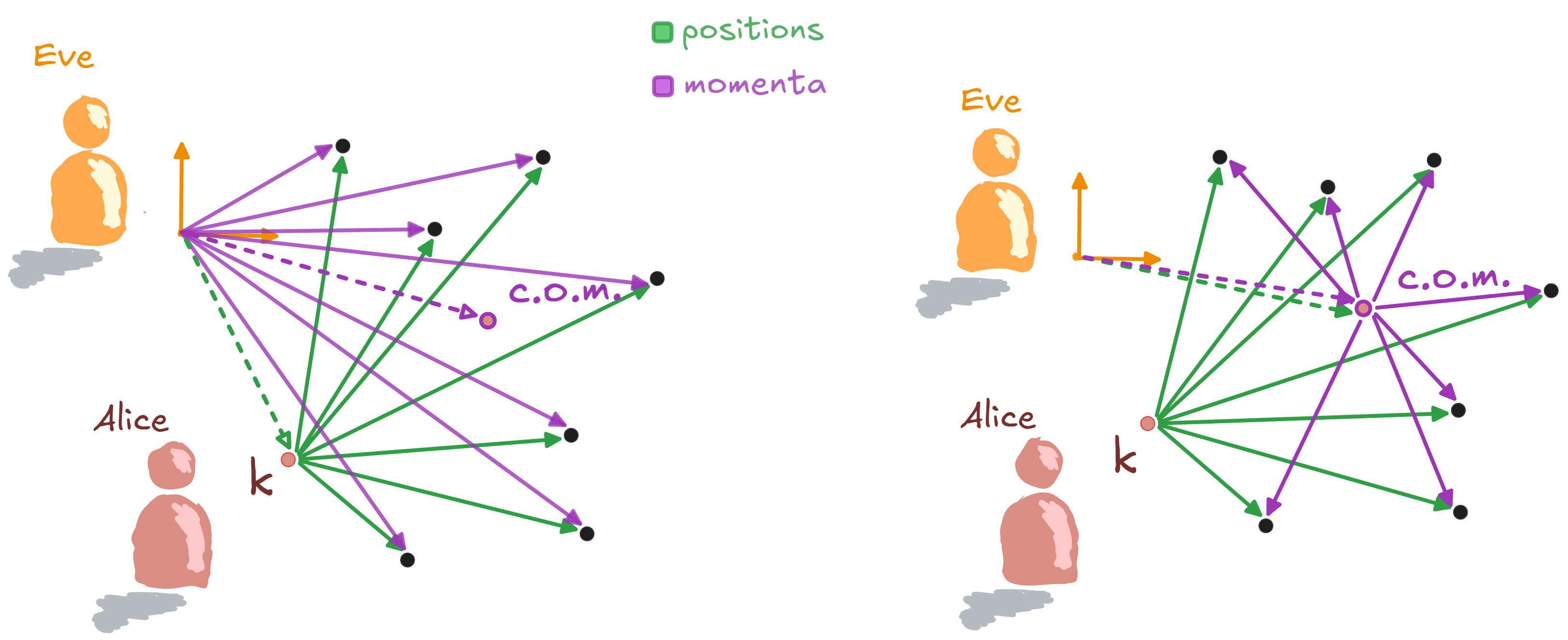}
    \caption{Schematic representations of the relative position TPSs. Left: Alice defines momenta relative to Eve's absolute frame. Right: momenta are defined relative to the centre of mass. The dotted arrows represent the generators of the non-relative algebras $\mathcal{A}_{k|A}$ (left) and $\mathcal{A}_{\mathrm{CM}}$ (right). Swapping the green and purple colours gives the corresponding relative momentum TPSs.}
    \label{fig:rel_pos}
\end{figure}

Finally, this TPS fixes element (II) of our framework and corresponds to the following setting:
\begin{center}
\textit{Positions are defined relative to particle $k$ and momenta are defined with respect to the absolute external frame.}
\end{center}
Thus, although Alice lacks an absolute position frame, she can nevertheless rely on the absolute momentum frame provided by the external structure. Given our choice of (I), which treats that external background as physically real, this situation is indeed interpreted as Alice using the same momentum frame as Eve. See the left side of Figure~\ref{fig:rel_pos} for a schematic representation. 

The same construction applies to any other internal agent. For example, Bob may use particle $h$ to define relative positions while retaining Eve's absolute momentum frame, yielding
\begin{equation}\label{eq:rel_pos_abs_mom_LO_AL_B}
\mathcal{A}_{h|B}=\langle\hat{x}_h,\hat{P}\rangle,\quad\mathcal{A}_{i|B}=\langle \hat{r}_{i|h},\hat{p}_i \rangle, \quad i\neq h.
\end{equation}
Because, at Eve's external level, no information is discarded and all transformations are reversible, one can pass from one agent's basis to another by the unitary
\begin{equation}\label{eq:RP_AM_U}
    \mathcal{U}^{rp/am}_{A\to B} \;=\; \mathcal{U}^{rp/am}_{E\to B}\circ 
    \left(\mathcal{U}^{rp/am}_{E\to A}\right)^{\dagger}.
\end{equation}
Note that \textit{this is not a QRF jump between internal perspectives}, but only a change in the factorization of the full Hilbert space. 

\paragraph*{Momenta relative to the centre of mass.}
Another possibility, also compatible with subsystem independence and the canonical commutation relations, is to assign to Alice the momenta relative to the centre of mass (CM):
\begin{equation}\label{eq:com_mom}
    \hat{\pi}_{i|k} := \hat{p}_i - \frac{m_i}{M}\,\hat{P}, \qquad M := \sum_i m_i,
\end{equation}
where again $\hat P$ is the total momentum, i.e.\ the momentum of the centre of mass, whose conjugate position is
\begin{equation}\label{eq:CM_pos}
    \hat{x}_{\mathrm{CM}} := \frac{1}{M}\sum_i m_i\,\hat{x}_i.
\end{equation}
As before, to obtain the TPS associated with Alice we must complete the algebraic set according to the usual conditions. This yields what we call the \emph{Relative positions -- centre of mass momenta TPS}:
\begin{equation}\label{eq:rel_pos_COM_LO_AL_A}
    \mathcal{A}_{\mathrm{CM}}=\langle\hat{x}_{\mathrm{CM}},\hat{P}\rangle,\qquad 
    \mathcal{A}_{i|A}=\langle \hat{r}_{i|k},\hat{\pi}_{i|k} \rangle,\quad i\neq k.
\end{equation}
This choice corresponds precisely to the standard coordinates relative to the centre of mass, well known in the literature \cite{angelo_physics_2011, smith_quantum_2016, knopki_searching_2025}. The TPS defined by these algebras can likewise be reached from the standard basis by a unitary transformation, which we denote $\mathcal{U}^{rp/com}_{E\to A}$. Notably, this TPS decomposes the full Hilbert space into the invariant and fully variant parts under the time-independent 1-D Galilei group, whose generators are the total momentum and the centre of mass position. As shown in Ref.~\cite{smith_quantum_2016}, such a decomposition singles out the content that is symmetric under the global Galilei group; we will elaborate on this point later. For now we identify this TPS with the following choice for element (II) (see Figure~\ref{fig:rel_pos}, right):
\begin{center}
\textit{Positions are defined relative to particle $k$ and momenta are defined relative to the centre of mass.}
\end{center}

The same construction applies to Bob, yielding an analogous set of local algebras:
\begin{equation}\label{eq:rel_pos_COM_LO_AL_B}
    \mathcal{A}_{\mathrm{CM}}=\langle\hat{x}_{\mathrm{CM}},\hat{P}\rangle,\qquad 
    \mathcal{A}_{i|B}=\langle \hat{r}_{i|h},\hat{\pi}_{i|h} \rangle,\quad i\neq h,
\end{equation}
where now, in contrast to the absolute momenta case, the first algebra is left invariant (up to relabelling) when passing from the TPS associated with Alice to the one associated with Bob. Note also that from the definition in Eq.~\eqref{eq:com_mom}, we find $\hat{\pi}_{i|h}=\hat{\pi}_{i|k}$ for $i\neq k,h$.

\paragraph{Relative momenta}\label{par:rel_mom}
We show how this algebraic framework accommodates more general choices of local algebras than are usually considered. Previously, we first determined how Alice defines position. We can instead begin by specifying how Alice defines \emph{momenta}. We ``flip'' the previous situation by choosing relative momenta that capture the classical intuition of relative velocities. For Alice, define
\begin{equation}\label{eq:rel_mom}
    \hat{p}_{i|k} := \hat{p}_i-\frac{m_i}{m_k}\,\hat{p}_k, \quad i\neq k.
\end{equation}
These operators clearly do \emph{not} form canonical pairs with the relative positions of Eq.~\eqref{eq:rel_pos}; in particular, the corresponding algebras do not commute. Hence, according to the algebraic requirements, they are incompatible with that choice. As before, we are therefore free to choose the conjugate positions, but these \emph{cannot} be the particle--particle relative distances.

\paragraph*{Absolute positions.}
One option is to take the absolute positions $\hat{x}_i$. This yields the direct analogue of the Relative positions -- absolute momenta TPS in Eq.~\eqref{eq:rel_pos_abs_mom_LO_AL_A}, with the roles of positions and momenta exchanged. In Figure~\ref{fig:rel_pos}, this corresponds to swapping the green and purple colours in the left panel. We call this the \emph{Relative momenta -- absolute positions TPS}, defined by
\begin{equation}\label{eq:abs_pos_rel_mom_LO_AL_A}
    \mathcal{A}_{k|A}=\langle\hat{x}_{\mathrm{CM}},\tfrac{M}{m_k}\hat{p}_k\rangle,\quad 
    \mathcal{A}_{i|A}=\langle \hat{x}_{i},\hat{p}_{i|k} \rangle,\quad i\neq k.
\end{equation}
One can show that this choice satisfies the algebraic conditions and the canonical commutation relations, being therefore a valid choice of element (II), corresponding to
\begin{center}
\textit{Momenta are defined relative to particle $k$ and positions are defined with respect to the absolute external frame.}
\end{center}
The same construction can of course be performed for Bob by exchanging the roles of particles $k$ and $h$.

\paragraph*{Positions relative to the centre of mass.}
Another interesting possibility is the ``flipped'' analogue of the Relative positions -- centre of mass momenta TPS in Eq.~\eqref{eq:rel_pos_COM_LO_AL_A}. In Figure~\ref{fig:rel_pos}, this again corresponds to swapping the green and purple colours in the right panel. Defining
\begin{equation}
    \hat{\chi}_{i|k} := \hat{x}_i-\hat{x}_{\mathrm{CM}},
\end{equation}
we can construct the \emph{Relative momenta -- centre of mass positions TPS}:
\begin{equation}\label{eq:rel_mom_com_LO_AL_A}
\mathcal{A}_{\mathrm{CM}}=\langle\hat{x}_{\mathrm{CM}},\hat{P}\rangle,\qquad 
    \mathcal{A}_{i|A}=\langle \hat{\chi}_{i|k},\hat{p}_{i|k} \rangle,\quad i\neq k.
\end{equation}
This choice is also compatible with the canonical commutation relations and the completeness condition. The TPS defined by this set is not only analogous in form to that of Eq.~\eqref{eq:rel_pos_COM_LO_AL_A}, but also gives the same decomposition into a fully variant centre of mass subsystem and a fully invariant relational subsystem under the time-independent 1-D Galilei group. These two choices therefore simply represent different parametrizations, or changes of coordinates, of the algebras $\mathcal{A}_{i|A}$. Consequently, the unitary connecting them acts only on these algebras and trivially on the centre of mass part (see Appendix~\ref{par:shared_com} for details). This corresponds to the following choice for element (II):
\begin{center}
\textit{Momenta are defined relative to particle $k$, while positions are defined relative to the centre of mass.}
\end{center}
Again, the same construction is obtained for Bob by exchanging the roles of particles $k$ and $h$.

\paragraph{Relative positions and momenta}\label{par:rel_pos_mom}
The above discussion of relative momentum bases now motivates a new question. We found that it is impossible to choose local algebras representing both position and momentum relative to a single reference particle, in the usual sense, while satisfying the Zanardi et al.\ conditions. In other words, there is no TPS in which a single particle simultaneously serves as an ideal reference for both velocities and positions. Is there a way to overcome this issue? In Ref.~\cite{castro-ruiz_relative_2025}, the Compositional approach provides exactly such a solution: under global Galilei symmetry, the formalism naturally calls for two reference particles, one for relative positions and one for relative momenta. We can address this in our framework as well by giving Alice a frame composed of two out of the $N$ particles, $k$ and $j$, and letting her define positions and momenta as
\begin{equation}
    \hat{r}_{i|k} := \hat{x}_i-\hat{x}_k, \qquad
    \hat{p}_{i|j} := \hat{p}_i-\frac{m_i}{m_j}\,\hat{p}_j,
    \qquad i\neq k,j.
\end{equation}
These pairs trivially satisfy the correct commutation relations, but are clearly not sufficient to satisfy the completeness condition. Two additional local algebras are required to determine a TPS over the full Hilbert space. There are multiple possibilities, potentially leading to interesting and physically unusual settings. Here we make the natural choice of taking the third local algebra to be the usual centre of mass subsystem, $\mathcal{A}_{\mathrm{CM}}=\langle \hat{x}_{\mathrm{CM}}, \hat{P}\rangle$.

We are then left to find the fourth local algebra. One can show that a viable choice completing the TPS is the algebra $\mathcal{A}_{A|A}$ generated by
\begin{equation}
\begin{aligned}
&\hat{r}_{A|A}:=\frac{\left(\sum_{i\neq k}m_i\right)\hat{x}_{k}-\left(\sum_{i\neq k}m_i\hat x_i\right)}{M},\\
&\hat{p}_{A|A}:=\sum_{i\neq j}\hat{p}_{i}-\frac{\left(\sum_{i\neq j}m_i\right)}{m_{j}}\hat{p}_{j}.
\end{aligned}
\end{equation}
These simplify to
\begin{equation}\label{eq:EP_algebra}
\begin{aligned}
&\hat{r}_{A|A}=\hat{x}_k-\hat{x}_{\mathrm{CM}},\\
&\hat{p}_{A|A}=M\left(\frac{\hat{P}}{M}-\frac{\hat{p}_j}{m_j}\right)=-M\frac{\hat{\pi}_{j|k}}{m_j},
\end{aligned}
\end{equation}
with $\hat{\pi}_{j|k}$ as in Eq.~\eqref{eq:com_mom}. 
They can thus be interpreted as the position of particle $k$ relative to the centre of mass, and the total mass times the velocity of the centre of mass relative to particle $j$. Recall that $k$ and $j$ are the reference particles for the relative positions and momenta, respectively. For the three-particle case, they generate the algebra of the ``extra particle'' of the Compositional approach in Ref.~\cite{castro-ruiz_relative_2025}.

\begin{figure}
    \centering
    \includegraphics[width=0.59\linewidth]{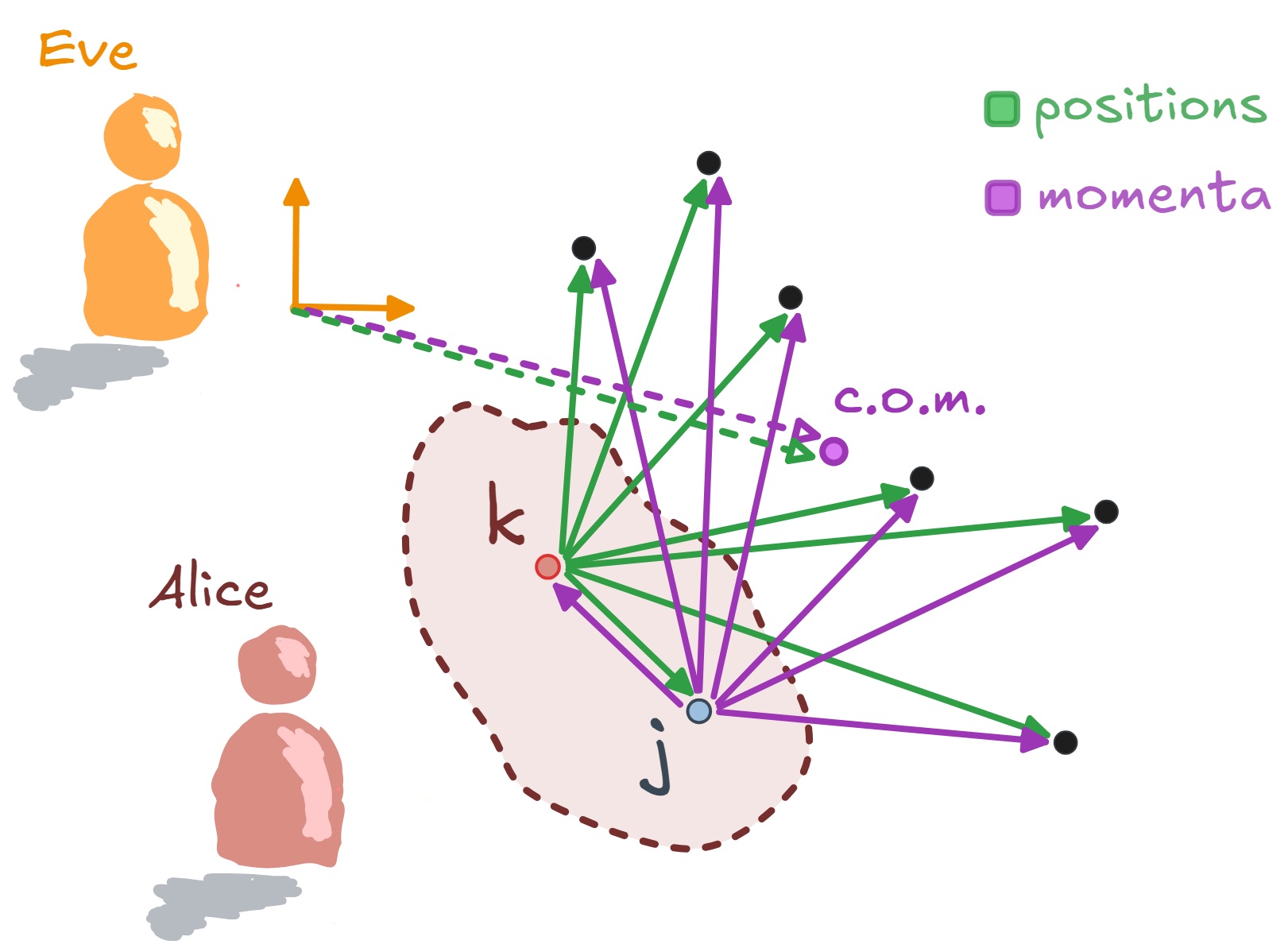}
    \caption{Scheme of the Relative positions -- relative momenta TPS. The red dotted region identifies the ``extra particle'' subsystem $\mathcal{A}_{A|A}$, while the dotted arrows represent the generators of the centre of mass algebra $\mathcal{A}_{\mathrm{CM}}$.}
    \label{fig:Ep_TPS}
\end{figure}

The full set of algebras is therefore
\begin{equation}\label{eq:ep_alg_choice_A}
\begin{gathered}
    \mathcal{A}_{\mathrm{CM}} = \langle \hat{x}_{\mathrm{CM}}, \hat{P}\rangle, \\[2pt]
    \mathcal{A}_{A|A} = \langle \hat{r}_{A|A}, \hat{p}_{A|A}\rangle,
    \quad
    \mathcal{A}_{i|A} = \langle \hat{r}_{i|k}, \hat{p}_{i|j}\rangle,
\end{gathered}
\end{equation}
with $i\neq k,j$.
As for the Relative momenta -- centre of mass positions TPS, this set gives the same decomposition as Eq.~\eqref{eq:rel_pos_COM_LO_AL_A} into a fully variant centre of mass subsystem and a fully invariant subsystem under the time-independent 1-D Galilei group, now split into relative variables and ``extra particle'' degrees of freedom. These two choices therefore again represent different parametrizations of this invariant subsystem, and the unitary connecting them acts only on it and trivially on the centre of mass part.
We call this the \emph{Relative positions -- relative momenta TPS} for Alice, represented in Figure~\ref{fig:Ep_TPS}, corresponding to element (II):
\begin{center}
\textit{Positions are defined relative to particle $k$, and momenta (velocities) are defined relative to particle $j$.}
\end{center}

The same construction can be obtained for another agent, Bob, who instead uses particles $h$ and $l$, with $i\neq h,l$,
\begin{equation}\label{eq:ep_alg_choice_B}
\begin{gathered}
      \mathcal{A}_{\mathrm{CM}} = \langle \hat{x}_{\mathrm{CM}}, \hat{P}\rangle, \\[2pt]
    \mathcal{A}_{B|B} = \langle \hat{r}_{B|B}, \hat{p}_{B|B}\rangle, \quad
    \mathcal{A}_{i|B} = \langle \hat{r}_{i|h}, \hat{p}_{i|l}\rangle,  
\end{gathered}
\end{equation}
where $k,j,h,l$ are all distinct and again the centre of mass subalgebra is shared between the two agents, while the remaining subalgebras are not.

We stop our discussion here for brevity and because the cases considered above, summarized in Table~\ref{tab:tps_choices}, are sufficient to reproduce the known approaches of interest. The framework nevertheless allows for many other choices of element (II), corresponding to different TPSs and to more general combinations of position and momentum variables. Some of these choices may be physically less natural or less relevant for the present analysis, but they are nevertheless mathematically well defined within the framework and could lead to non-trivial constructions.

The framework can also accommodate situations in which Alice and Bob adopt different TPSs. For example, Alice could use a Relative positions -- absolute momenta TPS, while Bob uses a Relative positions -- centre of mass momenta TPS. One could then study the transformation relating their respective descriptions. More exotic possibilities arise in the two-reference-particle case considered above: Alice and Bob could use \textit{different reference particles to define relative positions} while choosing the \textit{same reference particle for their relative momenta}, or vice versa. Such cases are not needed for the purposes of the present work and are therefore left for future investigation. They nevertheless illustrate the flexibility of the generalized framework and provide potentially interesting directions for further research.

\begin{table*}[htbp]
\centering
\setlength{\tabcolsep}{8pt}
\renewcommand{\arraystretch}{1.7}
\begin{tabular}{ll}
\hline
\textbf{TPS} & \textbf{Local algebras} \\
\hline
Rel. pos. -- abs. mom. &
$\mathcal{A}_{k|A}=\langle\hat{x}_k,\hat{P}\rangle$, \ $\mathcal{A}_{i|A}=\langle \hat{r}_{i|k},\hat{p}_i \rangle$ with $\hat{r}_{i|k} := \hat{x}_i - \hat{x}_k$ \\[-0.5mm]
\multicolumn{2}{l}{\footnotesize \textit{\textbf{Element (II):}} \itshape Positions are defined relative to particle $k$ and momenta are defined with respect to the absolute external frame.} \\
\hline
Rel. pos. -- c.o.m. mom. &
$\mathcal{A}_{\mathrm{CM}}=\langle\hat{x}_{\mathrm{CM}},\hat{P}\rangle$, \ $\mathcal{A}_{i|A}=\langle \hat{r}_{i|k},\hat{\pi}_{i|k} \rangle$ with $\hat{r}_{i|k} := \hat{x}_i - \hat{x}_k$, \ $\hat{\pi}_{i|k} := \hat{p}_i - \tfrac{m_i}{M}\hat{P}$ \\[-0.5mm]
\multicolumn{2}{l}{\footnotesize\textit{\textbf{Element (II):}} \itshape Positions are defined relative to particle $k$ and momenta are defined relative to the centre of mass.} \\
\hline
Rel. mom. -- abs. pos. &
$\mathcal{A}_{k|A}=\langle\hat{x}_{\mathrm{CM}},\tfrac{M}{m_k}\hat{p}_k\rangle$, \ $\mathcal{A}_{i|A}=\langle \hat{x}_{i},\hat{p}_{i|k} \rangle$ with $\hat{p}_{i|k} := \hat{p}_i - \tfrac{m_i}{m_k}\hat{p}_k$ \\[-0.5mm]
\multicolumn{2}{l}{\footnotesize\textit{\textbf{Element (II):}} \itshape Momenta are defined relative to particle $k$ and positions are defined with respect to the absolute external frame.} \\
\hline
Rel. mom. -- c.o.m. pos. &
$\mathcal{A}_{\mathrm{CM}}=\langle\hat{x}_{\mathrm{CM}},\hat{P}\rangle$, \ $\mathcal{A}_{i|A}=\langle \hat{\chi}_{i|k},\hat{p}_{i|k} \rangle$ with $\hat{\chi}_{i|k} := \hat{x}_i - \hat{x}_{\mathrm{CM}}$, \ $\hat{p}_{i|k} := \hat{p}_i - \tfrac{m_i}{m_k}\hat{p}_k$ \\[-0.5mm]
\multicolumn{2}{l}{\footnotesize\textit{\textbf{Element (II):}} \itshape Momenta are defined relative to particle $k$, while positions are defined relative to the centre of mass.} \\
\hline
Rel. pos. -- rel. mom. &
$\mathcal{A}_{\mathrm{CM}} = \langle \hat{x}_{\mathrm{CM}}, \hat{P}\rangle$, \ $\mathcal{A}_{A|A} = \langle \hat{r}_{A|A}, \hat{p}_{A|A}\rangle$, \ $\mathcal{A}_{i|A} = \langle \hat{r}_{i|k}, \hat{p}_{i|j}\rangle$ \\[-1.5mm]
& with $\hat{r}_{i|k} := \hat{x}_i - \hat{x}_k$, \ $\hat{p}_{i|j} := \hat{p}_i - \tfrac{m_i}{m_j}\hat{p}_j$, \ $\hat{r}_{A|A} := \hat{x}_k-\hat{x}_{\mathrm{CM}}$, \ $\hat{p}_{A|A} := \hat{P}-\tfrac{M}{m_j}\hat{p}_j$ \\[-0.5mm]
\multicolumn{2}{l}{\footnotesize\textit{\textbf{Element (II):}} \itshape Positions are defined relative to particle $k$, and momenta (velocities) are defined relative to particle $j$.} \\
\hline
\end{tabular}
\caption{Overview of the local-algebra choices (TPSs) associated with Alice, corresponding to different assignments of position and momentum reference in element (II) of the framework. We denote by $\hat{x}_{\mathrm{CM}}$ the position of the centre of mass, $\hat P$ the total momentum and $M$ the total mass.}
\label{tab:tps_choices}
\end{table*}
\subsubsection{Element (III) -- what is accessible?}\label{sec:el_3_symm}

Having changed from the original to the new natural bases (TPSs) adapted to the internal agents, we proceed with element (III): \textit{identify which operators contained in the local algebras are directly accessible to these agents}. As explained in Section~\ref{sec:framework}, these local algebras may still contain absolute operators that only Eve can access. 

In operational terms, the accessible observables are those that, in the Perspectival approach (see Section~\ref{sec:persp}), the internal agents can use to perform state tomography from their own perspectives. Here, for the symmetry-based approaches, we specify them by adopting the external point of view of Eve, who makes hypotheses about what is accessible internally.

For a given choice of element (II), we call \emph{relative algebras} the ones generated by the relative degrees of freedom defined with respect to the reference systems. In the notation introduced above, these are the algebras $\mathcal{A}_{i|A}$, where $i$ labels a non-reference system and the second label identifies the agent, Alice, for whom element (II) is chosen. The analogous algebras are defined for Bob. All other algebras contain both the degrees of freedom of the reference systems, which the internal agent uses to define the relative quantities, and other degrees of freedom associated with the external structure, which are not necessarily accessible to the internal agents. These algebras must therefore be treated separately when specifying the information available to the individual agents.

For each TPS constructed above, we propose two natural possibilities for deciding what to discard:
\begin{enumerate}
    \item[($\alpha$)] restrict the accessible observables to the relative algebras alone;
    \item[($\beta$)] identify the largest set of symmetry generators commuting with all relative algebras, and take its commutant as the algebra of accessible observables, i.e.\ all observables invariant under this symmetry.
\end{enumerate}
These two discard-options, applied to the different TPS choices introduced above, will be shown to reproduce specific symmetry-based approaches to quantum reference frames for different groups. We will present them explicitly in the following.

\paragraph{Operational approach for translations}\label{par:Op_tr}
We begin by considering the Relative positions -- absolute momenta TPS in Eq.~\eqref{eq:rel_pos_abs_mom_LO_AL_A}, corresponding to Alice lacking only the external reference for position, and we first treat discard-option ($\alpha$). We therefore allow Alice to access only $\mathcal{A}_{i|A}=\langle \hat{r}_{i|k},\hat{p}_i \rangle$, representing the $N-1$ remaining particles with positions defined using system $k$ and absolute momenta. This corresponds to keeping only the relational observables, those defined by the relativization map $\yen$, as available for Alice’s state tomography, thereby obtaining exactly the \maplink{L-opt}{Operational approach for translations} \cite{loveridge_symmetry_2018}. 
We thus reproduce it with the difference that we do not postulate the relativization map, but instead derive the result from operational assumptions on Alice’s reference systems (II) and information accessibility (III).

At the state-space level, removing access to the algebra $\mathcal{A}_{k|A}$ and extracting the state tomographically from the remaining local algebras is equivalent to performing a partial trace over the corresponding subsystem ($\mathcal{H}_{k|A}$) in the TPS of the full Hilbert space. Indeed, the statistics used for tomography are exactly those given by
\begin{equation}
    \mathrm{Tr}[\hat{\rho}\,\hat{O}]
    = \mathrm{Tr}\!\left[\hat{\rho}\,(\mathbb{I}_{k|A}\otimes\hat{O})\right]
    = \mathrm{Tr}\!\left[\mathrm{Tr}_{k|A}[\hat{\rho}]\,\hat{O}\right],
\end{equation}
for any operator $\hat{O}$ in $\bigvee_{i\neq k}\mathcal{A}_{i|A}$, where $\hat{\rho}$ is a generic density operator on the full external Hilbert space and $\mathrm{Tr}_{k|A}$ is the partial trace defined according to Eq.~\eqref{eq:part_trace}. This identity holds because $\hat{O}$ acts trivially on $\mathcal{H}_{k|A}$ (i.e.\ as $\mathbb{I}_{k|A}$) and non-trivially only on $\bigotimes_{i\neq k}\mathcal{H}_{i|A}$. In this way we derived what is actually accessible to Alice, meaning her \textit{internal perspective} for this specific approach.

We can, of course, consider the same case for any other perspective, e.g.\ Bob’s in Eq.~\eqref{eq:rel_pos_abs_mom_LO_AL_B}, removing access to $\mathcal{A}_{h|B}$ and granting access only to $\mathcal{A}_{i|B}$. Since obtaining the internal perspectives of the two agents required discarding information via the partial trace, we cannot simply use the unitary in Eq.~\eqref{eq:RP_AM_U} to connect the two bases.\footnote{The fact that discarding information and changing reference frame do not commute in general is also discussed in the context of the paradox of the third particle~\cite{angelo_physics_2011,angelo_kinematics_2012,krumm_quantum_2021,Hoehn_2021,castro-ruiz_relative_2025,hausmann_paradox_2026,Brukner_operational_3rd_particle_2026,palumbo_framedependent_2026,sahdo_compositionality_2026}.} Nevertheless, we can relate the generators of $\mathcal{A}_{i|A}$ to those of $\mathcal{A}_{i|B}$:
\begin{equation}\label{eq:rp_am_tr}
\begin{aligned}
&\hat{r}_{i|k}\mapsto \hat{r}_{i|h}-\hat{r}_{k|h}, \qquad \hat{r}_{h|k}\mapsto -\hat{r}_{k|h},\\
&\hat{p}_{i}\mapsto \hat{p}_{i}, \qquad \qquad \qquad\, \hat{p}_h \mapsto \hat{P}-\sum_{a\neq h}\hat{p}_a,
\end{aligned}
\end{equation}
where $i\neq k,h$.\footnote{Strictly speaking, the operators on the left- and right-hand sides act on states written in the basis associated with Alice and Bob, respectively, and should carry a superscript indicating the basis, to distinguish them from the operators of Eve's description (see Appendix~\ref{app:general_U}). Here and in the following QRF transformations, we suppress the superscript for simplicity, since no ambiguity arises.} This evidently depends on the total momentum operator $\hat{P}$, which in this setting is inaccessible to Alice and Bob alone. As argued in Ref.~\cite{hamette_accessibility_2026_c}, when the global state is an eigenstate of $\hat{P}$, the transformation reduces to a unitary that can be inferred by the agents upon communicating. In that case $\hat{P}$ becomes a real parameter, yielding the extended QRF map of Ref.~\cite{hamette_accessibility_2026_c}:
\begin{equation}\label{eq:gen_QRF}
    \hat{S}^{P}_{A \to B}= \hat{\mathcal{P}}_{AB}\,\exp\!\left[i\,\hat{r}_{h|k}\left(\sum_{i\neq k,h}\hat{p}_i - P\right)\right],
\end{equation}
which manifestly depends on the global charge $P$, with $\hat{\mathcal{P}}_{AB}$ being the parity-swap operator that maps $h|k$-labelled quantities to their negative $k|h$-labelled counterparts and exchanges the labels $k$ and $h$ for the remaining degrees of freedom~\cite{giacomini_quantum_2019_c}. In Appendix~\ref{app:jump_from_U}, we show how to derive such a QRF map from the unitaries connecting the TPSs and the corresponding application of the discard-option, while in Appendix~\ref{app:int_to_int} we present the explicit QRF maps that are not written in the main text.

Nevertheless, \textit{due to the irreversibility of the partial trace, for a generic state such a unitary is not guaranteed to exist}, and Alice and Bob might not be able to derive the transformation, \textit{even through communication}. A discussion regarding the consequences of this in a purely Perspectival description is provided in Section~\ref{sec:persp}.

\paragraph{Compositional approach for translations} \label{par:EP_tr}
We continue with discard-option ($\beta$), again considering the same Relative positions -- absolute momenta TPS as before. In this setting, however, we give Alice access to all observables invariant under translations. In this TPS, in fact, the full set of operators contained in the relative algebras $\mathcal{A}_{i|A}$ is invariant only under global translations, i.e.\ $\forall \hat O \in \bigvee_{i\neq k} \mathcal{A}_{i|A}$, we have $[\hat O,\hat P]=0$. This is because these relative algebras also contain the absolute momenta $\hat p_i$, which change under Galilei boosts. As a result, translations are the largest symmetry of these algebras, which are therefore not invariant under the larger time-independent 1-D Galilei group. This is a natural consequence of our original request for this TPS choice: imposing a lack of a position reference while allowing an absolute reference for momentum.

Nevertheless, the relative algebras do not contain all invariant operators: $\mathcal{A}_{k|A}=\langle \hat x_k,\hat P\rangle$ still contains the generator of global translations, the total momentum $\hat P$, which trivially commutes with itself and is thus invariant. Therefore, following discard-option ($\beta$), we must allow Alice direct access to it together with the relational observables, while removing access to the second generator of $\mathcal{A}_{k|A}$, the absolute position of particle $k$. This corresponds to giving Alice access to the ``extra particle'' when performing her state tomography \cite{sahdo_compositionality_2026}.

At the state-space level, this can be achieved by using the dephasing channel of Eq.~\eqref{eq:deph_chan} in the eigenbasis of the total momentum operator $\hat P$. Operationally, this removes the coherences between different total momentum sectors, leaving a classical register for $P$ and the relational degrees of freedom intact. With such an operation, the full Hilbert space is effectively decomposed as
\begin{equation}
    \begin{aligned}
    \mathcal{H}={}&\mathcal{H}_{k|A}\otimes\!\left(\bigotimes_{i\neq k}\mathcal{H}_{i|A}\right)
    \;\longmapsto\!\\
   \longmapsto& \left(\bigoplus_{P}\mathrm{span}\{\ket{P}\}\right)\otimes\!\left(\bigotimes_{i\neq k}\mathcal{H}_{i|A}\right),
\end{aligned}
\end{equation}
which corresponds to the decomposition obtained for the \maplink{L-ept}{Compositional approach for translations} in Refs.~\cite{castro-ruiz_relative_2025,sahdo_compositionality_2026}.\footnote{For continuous spectra, the direct sum is understood as a direct integral over $P$.} Here the direct sum indicates that the dephased state is block diagonal in $P$, i.e.\ it contains no coherences between different total momentum sectors, so that $P$ acts as a classical label.

We can proceed analogously for Bob, granting him access to the same total momentum operator alongside his relative algebras. Unlike in discard-option ($\alpha$), since both Alice and Bob now have access to $\hat P$, the transformation between their relative algebras in Eq.~\eqref{eq:rp_am_tr} can always be derived for a general state. It is analogous to Eq.~\eqref{eq:gen_QRF}, but with the global charge parameter promoted to the now accessible momentum operator:\footnote{Note that in Ref.~\cite{sahdo_compositionality_2026} the convention is chosen such that the momentum $\mathbf{p}_{\overline{S|A}}$ of the ``extra particle'' is defined as minus the total momentum. Hence, despite the apparent difference in sign, the QRF transformation derived there coincides exactly with the one reported here.}
\begin{equation}\label{eq:gen_QRF_EP}
    \hat{S}^{\hat P}_{A \to B}
    = \hat{\mathcal{P}}_{AB}\,\exp\!\left[i\,\hat{r}_{h|k}\left(\sum_{i\neq k,h}\hat{p}_i - \hat P\right)\right].
\end{equation}
Allowing Alice and Bob to access the group-invariant ``extra particle'' degree of freedom therefore enables them to \textit{always find the unitary transformation connecting the states in their respective relational perspectives}.

\paragraph{QIT approach for Galilei} \label{par:QIT_gal}
We now begin with another possibility for (II), namely the Relative positions -- centre of mass momenta TPS for Alice in Eq.~\eqref{eq:rel_pos_COM_LO_AL_A}. Again, we start with discard-option ($\alpha$) and allow Alice to access only the $N-1$ relative algebras generated by relative positions and momenta relative to the centre of mass, $\mathcal{A}_{i|A}=\langle \hat{r}_{i|k},\hat{\pi}_{i|k} \rangle$. This again translates to tracing out the remaining algebra, which here corresponds to performing a partial trace over the centre of mass subsystem of the TPS. Such a procedure was shown in Ref.~\cite{smith_quantum_2016} to reproduce precisely the standard QIT approach applied to the time-independent \mbox{1-D} Galilei symmetry, namely performing the incoherent group average ($G$-twirling)~\cite{bartlett_reference_2007} over both position and momentum global translations of the centre of mass.\footnote{\label{fn:twirl}For a group $G$ represented by $U(g)$, the $G$-twirl is
\[
\mathcal{G}[\hat\rho]=\int_G \mathrm{d}g\,U(g)\,\hat\rho\,U(g)^\dagger
\]
(suitably normalized for non-compact groups).  For the 1-D Galilei group, $U(a,b)=e^{-ia\hat P}e^{iMb\,\hat x_{\mathrm{CM}}}$, and the twirl over both translations and boosts gives $\mathbb{I}_{\mathrm{CM}}\otimes\mathrm{Tr}_{\mathrm{CM}}[\hat\rho]$ \cite{smith_quantum_2016}.}
Thus, with this choice of elements (I–III), our algebraic framework reproduces the \maplink{L-qitg}{QIT approach for Galilei}, providing the internal perspective of an agent lacking both absolute position and momentum references.

Turning to Bob’s perspective, we can investigate the QRF transformation between the two. The treatment is analogous, and, as already noted, the centre of mass algebra is the same in the TPSs associated with Alice and Bob, $\mathcal{A}_{\mathrm{CM}}=\langle\hat{x}_{\mathrm{CM}},\hat{P}\rangle$. This already suggests that, unlike before, tracing out this information does not remove anything needed for connecting the accessible relative algebras. Indeed, one easily finds that the generators for Alice and Bob transform as
\begin{equation}\label{eq:rp_com_tr}
  \begin{aligned}
&\hat{r}_{i|k}\mapsto \hat{r}_{i|h}-\hat{r}_{k|h}, \qquad \hat{r}_{h|k}\mapsto -\hat{r}_{k|h},\\
&\hat{\pi}_{i|k}\mapsto \hat{\pi}_{i|h}, \qquad \quad\,\,\,\,\,\,\,\,\, \hat{\pi}_{h|k} \mapsto -\sum_{a\neq h}\hat{\pi}_{a|h},
\end{aligned}  
\end{equation}
with $i\neq k,h$. These relations are manifestly independent of any information regarding the centre of mass algebra. The map in Eq.~\eqref{eq:rp_com_tr} corresponds precisely to the standard QRF map first presented in Ref.~\cite{giacomini_quantum_2019_c}, generalized to $N$ particles (see also Ref.~\cite{Vanrietvelde_2018b}). Accordingly, there exists a unitary connecting the relational states extracted by the two internal perspectives:
\begin{equation}\label{eq:QRF_Persp}
    \hat{S}_{A \to B}
    = \hat{\mathcal{P}}_{AB}\,\exp\!\left[i\,\hat{r}_{h|k}\left(\sum_{i\neq k,h}\hat{\pi}_{i|k}\right)\right],
\end{equation}
which corresponds to a simple change of coordinates within the subsystem determined by the relative algebras. This is the $N$-particle version of the unitary found in Ref.~\cite{giacomini_quantum_2019_c}, meaning that the relational description obtained here corresponds to the one first derived within the original Perspectival approach, which is only one of the possible Perspectival descriptions in our framework (see also Section~\ref{sec:persp} for a more detailed discussion).

Finally, consider discard-option ($\beta$). In this TPS, the relative algebras are exactly the invariant set under the full group of centre of mass position and momentum translations, while the centre of mass algebra is fully variant. Thus, in this case discard-options ($\alpha$) and ($\beta$) coincide, since, by removing access to the centre of mass subsystem, we have already granted the internal agents access to the full set of operators invariant under the largest global symmetry compatible with the relative algebras.

\paragraph{Operational and Compositional approaches\\ for boosts}\label{par:OP_EP_boost}
We now briefly proceed with the other element (II) possibilities presented in the previous section, starting with the Relative momenta -- absolute positions TPS in Eq.~\eqref{eq:abs_pos_rel_mom_LO_AL_A}. This is the direct analogue of the Relative positions -- absolute momenta TPS, and therefore, when combined with the discard-options ($\alpha$) and ($\beta$) required by element (III), it realizes the same results with the roles of position and momentum exchanged.

In particular, under discard-option ($\alpha$), we keep only the relative algebras $\mathcal{A}_{i|A}=\langle \hat{x}_{i},\hat{p}_{i|k} \rangle$ and trace out the algebra $\mathcal{A}_{k|A}=\langle\hat{x}_{\mathrm{CM}},\tfrac{M}{m_k}\hat{p}_k\rangle$. This gives again the set of observables determined by the relativization map $\yen$, now applied to boosts,\footnote{See Section 4.2.1 in Ref.~\cite{loveridge_symmetry_2018}.} thereby reproducing the \maplink{L-opb}{Operational approach for boosts}.

Let us now consider discard-option ($\beta$). The relative algebras contain only operators commuting with the centre of mass position operator, and are thus invariant under global boosts of the centre of mass. Therefore, to include all invariant observables, we must keep $\hat{x}_{\mathrm{CM}}$ by applying a dephasing channel in its eigenbasis, while removing access only to $\hat{p}_k$. This yields an alternative version of the Compositional approach, in which the ``extra particle'' is represented by the centre of mass position rather than by the total momentum. We call this the \maplink{L-epb}{Compositional approach for boosts}. Considerations analogous to Sections~\ref{par:Op_tr} and~\ref{par:EP_tr} apply to Bob, and to the transformation connecting the two perspectives, again with the roles of position and momentum exchanged.
\paragraph{QIT approach for Galilei in a different basis}\label{par:QIT_gal_diff}
Proceeding with the Relative momenta -- centre of mass positions TPS in Eq.~\eqref{eq:rel_mom_com_LO_AL_A}, we can draw the same conclusions as for the Relative positions -- centre of mass momenta TPS. As already noted in the previous section, both choices contain the same centre of mass algebra, and their difference is only a reshuffling of the relative algebras $\mathcal{A}_{i|A}=\langle \hat{\chi}_{i|k},\hat{p}_{i|k} \rangle$. Also in this case, the largest global symmetry compatible with the relative algebras is therefore the time-independent 1-D Galilei group.

We are thus left with a single discard-option $(\alpha)=(\beta)$: removing access to the full centre of mass subsystem by partial tracing. This again yields the \maplink{L-qitgr}{QIT approach for Galilei}, but with a \maplink{L-qitg+L-qitgr}{different parametrization} of the relational degrees of freedom. The same considerations as in Section~\ref{par:QIT_gal} apply to Bob's perspective and to the QRF transformation connecting the two. In particular, one obtains the map, with $i\neq k,h$,
\begin{equation}\label{eq:rm_com_tr}
\begin{aligned}
&\hat{\chi}_{i|k}\mapsto \hat{\chi}_{i|h}, 
\qquad\qquad
\hat{\chi}_{h|k}\mapsto -\frac{1}{m_h}\sum_{a\neq h}m_a\hat{\chi}_{a|h},\\
&\hat{p}_{i|k}\mapsto \hat{p}_{i|h}-\frac{m_i}{m_k}\hat{p}_{k|h}, 
\qquad
\hat{p}_{h|k} \mapsto -\frac{m_h}{m_k}\hat p_{k|h},
\end{aligned}    
\end{equation}
which is the expected analogue of Eq.~\eqref{eq:rp_com_tr}, now written for relative momenta. 

\paragraph{Compositional approach for Galilei}\label{par:EP_gal}
We conclude with the last possibility for element (II) presented above, namely the Relative positions -- relative momenta TPS in Eq.~\eqref{eq:ep_alg_choice_A}. This time, let us begin with discard-option ($\beta$) for element (III). Since the relative algebras $\mathcal{A}_{i|A}$ are composed of both relative positions and relative momenta, they contain observables invariant under both global translations and boosts. This holds by construction, since the remaining centre of mass algebra is generated by the corresponding global generators, respectively $\hat P$ and $\hat{x}_{\mathrm{CM}}$. Therefore, removing access to this subalgebra simply amounts to tracing out the centre of mass subsystem, and precisely realizes discard-option ($\beta$). In particular, this leaves Alice with access to the algebra $\mathcal{A}_{A|A}=\langle \hat{r}_{A|A}, \hat{p}_{A|A}\rangle$, whose generators in Eq.~\eqref{eq:EP_algebra} trivially commute with $\hat{P}$ and $\hat{x}_{\mathrm{CM}}$, and which exactly corresponds to the algebra of the ``extra particle'' in the 1-D Galilei-symmetry case derived in Ref.~\cite{castro-ruiz_relative_2025}.

The same construction can be performed for Bob. By tracing out the centre of mass subsystem, we obtain his internal perspective, giving him access to his ``extra particle'' $\mathcal{A}_{B|B}=\langle \hat{r}_{B|B}, \hat{p}_{B|B}\rangle$. We can then search for the transformation connecting the two internal perspectives. This is obtained by solving the linear system relating the two sets of relational coordinates and ``extra particle'' degrees of freedom. The resulting transformation is unitary on the relational and ``extra particle'' subsystems, acts trivially on the centre of mass subsystem, and is therefore deducible from the internal perspectives, given access to both these subsystems. Most generators transform as before. Alice's relative positions follow the standard QRF map of Eq.~\eqref{eq:rp_com_tr}, and her relative momenta its momentum analogue in Eq.~\eqref{eq:rm_com_tr}, with $k,h$ replaced by $j,l$. Only four generators change in a more involved way, namely Alice's ``extra particle'' $\hat{r}_{A|A}$, $\hat{p}_{A|A}$, the position of Bob's momentum reference $\hat{r}_{l|k}$, and the momentum of his position reference $\hat{p}_{h|j}$ (see Eq.~\eqref{eq:ep_gal_tr} in Appendix~\ref{app:int_to_int}).

We have thus exactly reproduced the \maplink{L-epg}{Compositional approach for Galilei} presented in Ref.~\cite{castro-ruiz_relative_2025}. As for the previous approach, this can be seen as a \maplink{L-qitg+L-epg}{different parametrization of the QIT approach for Galilei}, where the invariant subsystem is split into relative variables and ``extra particle'' degrees of freedom. There remains, of course, the possibility of implementing discard-option ($\alpha$), by granting access only to the relative algebras corresponding to the $N-2$ particles $i\neq k,j$ for Alice and $i\neq h,l$ for Bob, and tracing out the corresponding ``extra particle'' degrees of freedom. This can be understood as a realization of the \maplink{L-opg}{Operational approach for Galilei} obtained by applying the $\yen$ map to the extended Galilei group.

As in the Operational approach for translations discussed in Section~\ref{par:Op_tr}, the transformation connecting the two perspectives depends on the ``extra particle'' algebra. After it is discarded, Alice and Bob might not be able to implement such a transformation within their accessible algebras, due to the irreversibility of the partial trace.

\subsection{Gauge-based}
\label{sec:gauge-based}
We now proceed with the second possibility for element (I), namely the case in which the external structure has no physical realization and represents only a mathematical construction of the model, i.e.\ a ``god's-eye view''. In contrast to the previous case, we can no longer interpret the background structure as something physical and measurable by a real agent, previously identified with Eve. 
Instead, the starting Hilbert space must be regarded as a redundant mathematical construction, useful for deriving the individual perspectives but fundamentally inaccessible. Consequently, one can no longer adopt Eve's point of view, as we did in the symmetry-based case, to give the external structure an operational interpretation. \textit{The only operational standpoint is that of the internal agents, so that the models below can only be read as the candidate constructions of the framework in Section~\ref{sec:framework}, formulated by agents who do not believe in Eve.}

\begin{figure}
    \includegraphics[scale=0.89]{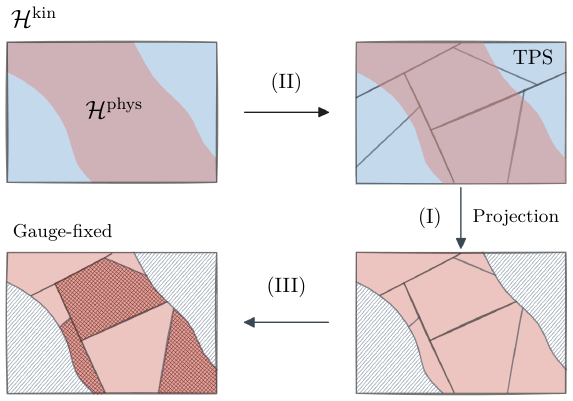}
    \caption{Schematic representation of a realization of the framework in the gauge-based case. Crosshatched regions here represent the gauge-dependent degrees of freedom that are discarded.}
    \label{fig:gauge_scheme}
\end{figure}

The gauge-based prescription corresponds to the ideas of the Perspective Neutral (PN) approach \cite{vanrietvelde_change_2020}, which we take as the most exemplary gauge-based approach to QRFs. Many other extensions and generalizations have been developed over the years and can be understood as instances of the PN approach \cite{hamette_perspectiveneutral_2021,araujo-regado_relational_2025, hamette_accessibility_2026_c,ludescher_quantum_2026}. In our algebraic framework, we formalize this by inserting an additional step between the choice of TPS and the discard-option, corresponding to the imposition of the gauge constraint. The corresponding schematic for gauge-based approaches is shown in Figure~\ref{fig:gauge_scheme}, in contrast to the one for symmetry-based approaches in Figure~\ref{fig:symm_scheme}, which lacks the physical projection step.

\subsubsection{Element (II) for a non-believer}
Let us apply the framework to this choice of element (I). We again start from the global Hilbert space of $N$ particles, which we now identify as the kinematical Hilbert space $\mathcal{H}^{\mathrm{kin}}$, in accordance with the Perspective Neutral language, \emph{rather than as a physical Hilbert space}. The physical Hilbert space is obtained only after imposing the gauge constraint.

Following the formalism of Section~\ref{sec:framework}, $\mathcal{H}^{\mathrm{kin}}$ is initially decomposed in the $N$-particle
basis of Eq.~\eqref{eq:og_basis},
\begin{equation}
    \mathcal{A}_i=\langle \hat{x}_i,\hat{p}_i\rangle,
    \qquad
    i\in\{1,\dots,N\}.
\end{equation}
For the symmetry-based choice of element (I) discussed in the previous section, this TPS represented Eve's description of $N$ physical systems. The corresponding external frame was operationally meaningful, and the individual particles could be interpreted as physical systems described relative to it.

In the present case, by contrast, the same Hilbert space is only a redundant mathematical construction. The starting TPS is therefore a convention: it describes no physical system and cannot be directly tested by any experimenter. Consequently, neither the absolute external frame nor the interpretation of the kinematical factors as independently accessible particles has an operational meaning. Only relational degrees of freedom can become physical after reduction.

One may still perform the same changes of TPS derived in Section~\ref{sec:TPS_choice} and summarized in Table~\ref{tab:tps_choices}. Before imposing the constraint, however, these transformations must be understood only as mathematical reparametrizations of $\mathcal{H}^{\mathrm{kin}}$. For example, the statement
\begin{center}
\textit{Positions are defined relative to particle $k$ and momenta are
    defined with respect to the absolute external frame}
\end{center}
has no physical content at this stage, since both ``particle $k$'' and the ``absolute frame'' belong to the redundant kinematical description. The TPS choices acquire an operational interpretation only after reduction to the physical Hilbert space.

\subsubsection{Element (I) -- imposing the constraint}

The unphysicality of the external, ``god's-eye'', description is implemented by imposing a gauge constraint. This reduces the redundant kinematical Hilbert space $\mathcal{H}^{\mathrm{kin}}$ to a physical space $\mathcal{H}^{\mathrm{phys}}$ containing only the physically meaningful relational information.

In the standard Dirac treatment of constrained systems, gauge constraints arise from a singular Lagrangian, namely one for which the Legendre transform is not invertible \cite{henneaux_quantization_1992}. At the quantum level, physical states satisfy
\begin{equation}
    \hat{\mathcal C}\ket{\psi}^{\mathrm{phys}}=0,
\end{equation}
where $\hat{\mathcal C}$ is the quantum constraint. Equivalently, the constraint identifies kinematical states related by the gauge flow, so that physical states represent gauge equivalence classes \cite{rovelli_what_1998}.

The specific constraints considered below do not arise from physical conditions imposed by the internal agents. Each follows from a particular Lagrangian, itself proposed by the agents as a model \textit{compatible} with their observations, rather than as a definitive specification of the underlying physical dynamics and the observables they can access. In this work, the Lagrangian only serves to motivate the constraint, which we then use at the kinematical level \textit{to specify which degrees of freedom of the redundant construction are to be regarded as unphysical}. The choice of constraint is therefore part of the definition of the gauge-based QRF model, together with elements (II) and (III). As we will see, the constraint alone does not fix the model, and which model is viable can only be decided by what the internal agents observe (see Section~\ref{sec:persp}). Further details on the Lagrangian constructions are given in Appendix~\ref{app:gauge_models}.

\paragraph{The Machian constraint}\label{par:machian}
In the original Perspective Neutral (PN) formalism~\cite{vanrietvelde_change_2020}, the starting point is a Lagrangian obtained by subtracting the centre of mass kinetic energy from the standard free one. For $N$ particles, it reads
\begin{equation}\label{eq:mach_lagrangian_main}
    L_{\mathrm{Mach}}=\frac{1}{2}\sum_i m_i\dot{x}_i^2-\frac{1}{2M}\left(\sum_i m_i\dot{x}_i\right)^2.
\end{equation}
We refer to it as \emph{Machian}, since it depends only on relative variables, in the spirit of Mach's principle~\cite{barbour_machs_1982,ferraro_relational_2016}. The conjugate momenta are
\begin{equation}\label{eq:mach_mom}
    p_i=m_i\left(\dot{x}_i-\dot{x}_{\mathrm{CM}}\right),
\end{equation}
so that their sum, the total momentum, vanishes identically. This is a so-called primary constraint, and quantizing it yields the total momentum constraint
\begin{equation}\label{eq:or_constr}
    \sum_i\hat p_i\ket{\psi}^{\mathrm{phys}}=\hat{P}\ket{\psi}^{\mathrm{phys}}=0.
\end{equation}
It expresses the redundancy of the abstract kinematical variables, rather than a restriction imposed on a physical system of $N$ particles.

This constraint can be understood as imposing a ``strong symmetry'', which, instead of merely suppressing coherences between different charge sectors, selects a single sector \cite{doat_what_2026}. The condition $\hat{P}=0$, however, \textit{should not be interpreted as an external agent preparing the universe in a state of zero total momentum}. As we argue below, in the Machian PN both the centre of mass position and its conjugate momentum are redundant degrees of freedom.

Whether the Machian constraint is appropriate can then only be judged by the internal agents themselves. In the gauge-based approach, the Lagrangian can only be understood as a hypothesis they make to motivate the constraint and therefore to identify which gauge-invariant combinations of $\hat x_i$ and $\hat p_i$ represent the physical quantities they can actually observe. Remaining agnostic on the choices of elements (II) and (III), let us imagine that two agents, Alice and Bob, perform some momentum measurements, which are thus by definition the physical ones, and test whether their observations are compatible with the Machian model. By communicating, they can combine their measurement results to compute the sum of the momenta, and thus check the value appearing in Eq.~\eqref{eq:or_constr}. If they always find zero, their observations are compatible with the Machian model. But what if they always find a value $c\neq0$? This question has been raised, for instance, in Refs.~\cite{hamette_accessibility_2026_c,doat_what_2026}.

It is well known that adding to any Lagrangian the total time derivative of a velocity-independent function $F(x,t)$ shifts the canonical momenta, $p_i \mapsto p_i + \partial F/\partial x_i$, without changing the equations of motion. Choosing $F=c\,x_{\mathrm{CM}}$, in particular, shifts the momenta as
\begin{equation}\label{eq:mach_shift}
   p_i\mapsto p_i+\frac{m_i}{M}c,
\end{equation}
so that $\hat P=0$ is replaced by $\hat P=c$ in Eq.~\eqref{eq:or_constr}, while everything that can be observed through the equations of motion stays the same.\footnote{This construction is shown explicitly in the appendix of Ref.~\cite{castro-ruiz_relative_2025}.} Alice and Bob can thus choose a convention for their momenta in which the value they observe is reabsorbed, recovering the Machian constraint of Eq.~\eqref{eq:or_constr}. This can be understood as a \emph{calibration}, which changes the convention of the momenta in their internal description. In the quantum case, it corresponds to changing the phases of the position eigenstates by a factor depending on $x_{\mathrm{CM}}$ (see Appendix~\ref{app:machian_model}). Always observing zero or always observing any other value is therefore completely equivalent, and within the Machian model a non-zero value of this sum does not define a different physical charge sector.

This also clarifies the gauge nature of positions and momenta in the Machian model. The constraint generates common translations, $\hat x_i\mapsto\hat x_i+a$ and $\hat p_i\mapsto\hat p_i$, so that the absolute positions are gauge-dependent, while the momenta $\hat p_i$ commute with it. As Eq.~\eqref{eq:mach_shift} shows, however, changing the value in the constraint always amounts to a redefinition of the momenta, and cannot be done independently of it. Once a calibration has been fixed, the value of the total momentum thus carries no physical information. In particular, the total momentum cannot be understood as describing the state of motion of the joint system of particles, since a non-zero value would only reflect an offset due to the choice of calibration, rather than a physical property. Consequently, like the centre of mass position, it has no physical meaning within the internal relational description, and the model is invariant under both translations and boosts. As we will see in Section~\ref{par:og_PN}, element (II) can then single out the momenta relative to the centre of mass, which are invariant under both these transformations.

A doubt, however, remains. What if Alice and Bob observe a non-zero value $c$ in one run, remove it through their momentum convention, and then observe a different value $c'$ in another run? They cannot remove it again while keeping the same convention. They must then conclude that the value they obtain represents a physical charge, which the Machian model cannot describe, and look for an alternative. One option is to abandon the ``non-believer stance'' on element (I) and adopt a symmetry-based approach, interpreting the value they observe as the total momentum of the global state in Eve's frame. If they want to keep the gauge-based approach, however, an alternative model is possible, which turns out to be the one implicitly considered in Ref.~\cite{hamette_accessibility_2026_c}.

\paragraph{Non-zero sector constraint}
\label{par:ext_PN}
We now present a gauge model capable of making different charge sectors physical while keeping the gauge-based choice of element (I). It is obtained from the Lagrangian
\begin{equation}\label{eq:toy_lagrangian_main}
    L_{\mathrm{toy}}^{P_0}=\frac{1}{2}\sum_i m_i\left(\dot{x}_i-\lambda\right)^2+\lambda P_0,
\end{equation}
where $\lambda$ is an auxiliary variable and $P_0$ is a free parameter. Each value of $P_0$ identifies a different Lagrangian $L_{\mathrm{toy}}^{P_0}$, and thus a distinct instance of the model. Since the time derivative of $\lambda$ does not appear in the Lagrangian, its conjugate momentum vanishes identically, giving the primary constraint
\begin{equation}
    p_{\lambda}=0.
\end{equation}
In this model, the primary constraint is not a condition on the momenta of the particles, which instead are 
\begin{equation}\label{eq:toy_mom}
    p_i=m_i\left(\dot{x}_i-\lambda\right).
\end{equation}
Requiring the primary constraint to be preserved in time yields the so-called secondary constraint
\begin{equation}
    \sum_i p_i-P_0=0.
\end{equation}
Unlike in the Machian model, this condition does not hold identically, but restricts the allowed values of the physical momenta $p_i$. As in the canonical Dirac procedure, $\lambda$ acts as a Lagrange multiplier and is eliminated at the classical level~\cite{henneaux_quantization_1992}, and only this condition is quantized, yielding
\begin{equation}\label{eq:toy_constr}
    \hat{\mathcal{C}}_{P_0}\ket{\psi}^{\mathrm{phys}}
    :=
    \left(\sum_i \hat{p}_i-P_0\right)\ket{\psi}^{\mathrm{phys}}
    =0,
\end{equation}
which depends on the free parameter $P_0$ of the model. 

As in the Machian model, the positions $\hat{x}_i$ are gauge-dependent, whereas the momenta $\hat{p}_i$ commute with the constraint. Adding an appropriate total derivative to the Lagrangian redefines the momenta in Eq.~\eqref{eq:toy_mom} and can again bring the value in the constraint to zero. A single such redefinition, however, does this in all runs only if $P_0$ stays the same in all of them. Since $P_0$ is a free parameter of the model, it can change from one run to another while the momentum convention stays the same, unlike in the Machian case, where changing the value in the constraint as in Eq.~\eqref{eq:mach_shift} always requires a redefinition of the momenta. The model thus also regards the sum of the momenta as physical, and the constraint fixes it to the value $P_0$ on the physical Hilbert space. Since a boost would change this sum, the model only has translation invariance, unlike the Machian one, which is invariant under both translations and boosts.

Again, it is important to stress that, as long as $P_0$ stays the same in all runs, it is not possible to distinguish the Machian model from this one. Eliminating $\lambda$ through its equation of motion, the Lagrangian in Eq.~\eqref{eq:toy_lagrangian_main} reduces to the Machian one in Eq.~\eqref{eq:mach_lagrangian_main}, up to a total derivative and a constant (see Appendix~\ref{app:toy_model}). As we said, in both models a value of the constraint that stays the same in all runs can always be removed by a single calibration, but in the Machian model this value is fixed by the convention, since a change of convention adds the same constant in every run. In the present model, instead, $P_0$ can change independently of the convention, which is precisely what is needed to account for the observations of Alice and Bob discussed above. Different values of $P_0$, and thus different instances of the model, then label charge sectors that can be told apart.

The structure of this model is analogous to that of electromagnetism. The auxiliary variable $\lambda$ plays the role of the scalar potential $A_0$, and the term $\lambda P_0$ that of the coupling of $A_0$ to a fixed external charge density $\rho$. Since the time derivative of $A_0$ does not appear in the electromagnetic Lagrangian, its conjugate momentum satisfies the primary constraint
\begin{equation}
    p^{0}=0.
\end{equation}
Requiring it to be preserved in time yields Gauss's law as a secondary constraint. In the canonical procedure, $A_0$ acts as a Lagrange multiplier and only Gauss's law is imposed on physical states,
\begin{equation}
    \left(\boldsymbol{\nabla}\cdot\hat{\mathbf{E}}-\rho\right)\ket{\psi}^{\mathrm{phys}}=0.
\end{equation}
This is the analogue of Eq.~\eqref{eq:toy_constr}. In both cases, the gauge-invariant quantity is defined independently of the source, which enters the Lagrangian only through its coupling to the multiplier. This is what allows different charges, like different values of $P_0$, to be compared while keeping the same definition of the field, or of the momenta.

Since no external reference frame exists in the gauge-based approach, which of the two models applies can only be decided by the observations of the internal agents. This differs from the symmetry-based case, where one can, at least in principle, conceive of Eve's frame, relative to which the total momentum is measurable, even if the internal agents have no access to it. To avoid confusion, we assume in the following, unless stated otherwise, that Alice and Bob agreed on a calibration once and for all.

\paragraph{Centre of mass constraint}
\label{par:xcm_gauge_model}

The final possibility we consider is obtained by exchanging the roles of momentum and position and imposing a constraint on the centre of mass position $\hat{x}_{\mathrm{CM}}$. As in the preceding model with a non-zero sector, this can be achieved by considering a classical Lagrangian in which the centre of mass kinetic term is removed and replaced by two terms involving two auxiliary variables, $P$ and $\lambda$, and a free parameter $X_0$ (see Appendix~\ref{app:xcm_gauge_model}). Each value of $X_0$ again identifies a different instance of the model. Since the time derivatives of $P$ and $\lambda$ do not appear in the Lagrangian, one obtains the primary constraints $\pi_P= 0$ and $p_\lambda= 0$, together with a third primary constraint $\sum_i p_i-P= 0$ arising from the definition of the momenta. Together, the first and the third only identify $P$ with the sum of the momenta and eliminate it. Requiring $p_\lambda=0$ to be preserved in time yields the secondary constraint $x_{\mathrm{CM}}-X_0= 0$, while $\lambda$ acts as a Lagrange multiplier. Only this secondary constraint is quantized on the $N$-particle kinematical Hilbert space, giving
\begin{equation}
    \hat{\mathcal{C}}_{X_0}\ket{\psi}^{\mathrm{phys}}
    :=
    \left(\hat{x}_{\mathrm{CM}}-X_0\right)
    \ket{\psi}^{\mathrm{phys}}
    = 0.
    \label{eq:xcm_secondary_constraint_main}
\end{equation}

No further constraint involving the sum of the momenta $P$ is generated. In particular, because the centre of mass kinetic term is absent, the velocity of the centre of mass is not tied to $P$ by the usual relation
\begin{equation}
    \frac{\mathrm{d}x_{\mathrm{CM}}}{\mathrm{d}t}
    =\frac{P}{M},
\end{equation}
as it would be for the centre of mass of ordinary free particles. Instead, $P$ is gauge-dependent, while the centre of mass position is fixed by the constraint. The constraint generates boosts of the momenta, $\hat p_i\mapsto\hat p_i+m_i v$ with $\hat x_i\mapsto\hat x_i$, and the physical observables must be invariant under them.

This construction provides a gauge-based model with boost invariance only, complementary to the two previous models, whose constraints generate translations. The reasoning of the previous model applies with positions and momenta exchanged. A single value of $X_0$ is a convention, now fixed by the choice of origin of the positions, while differences between runs observed with the same origin can be told apart. In the two previous models no such choice was needed, since the absolute positions were gauge-dependent. Here the momenta are gauge-dependent instead, and it is the origin of the positions that the agents must calibrate.

\subsubsection{Element (III) -- discarding gauge dependence}\label{sec:el_3_gauge}

Having imposed the constraint and projected the kinematical Hilbert space onto its physical subspace, we can now analyse how the different TPS choices introduced at the kinematical level through element (II) are modified upon restriction to the physical subspace, and subsequently implement the information discard required by element (III).

In the symmetry-based case, element (III) amounted to discarding information that is, in principle, accessible from an external perspective, but is practically inaccessible to the internal agents because of their lack of an external reference frame. In the present case, however, this inaccessibility is fundamental. Only the quantities surviving the discard are interpreted by the internal agents as physically meaningful; the discarded quantities are instead regarded as unphysical.

Of course, the physical observables cannot be selected arbitrarily. Most naturally, the two possible discard prescriptions considered in the symmetry-based case reduce here to a single one: ($\gamma$) all gauge-dependent degrees of freedom, namely those that do not commute with the constraint imposed by element (I), must be discarded.\footnote{Therefore, within the gauge-based realization of the algebraic framework, the combined implementation of elements (II) and (III) can be understood as a gauge fixing procedure \textit{à la} Ref.~\cite{vanrietvelde_change_2020}.}

\paragraph{The Original Perspective Neutral approach}\label{par:og_PN}
Let us begin by considering the two possibilities arising from the choice of element (II) in which particle $k$ serves as the reference for the relative positions (see Table~\ref{tab:tps_choices}). Recalling $\hat{r}_{i|k}:=\hat{x}_i-\hat{x}_k$ and $\hat{\pi}_{i|k}:=\hat{p}_i-\frac{m_i}{M}\hat{P}$, we have the two TPSs
\begin{equation}\label{eq:rel_pos_ags}
  \begin{aligned}
    &\mathcal{A}_{k|A}=\langle\hat{x}_k,\hat{P}\rangle,\qquad\,\,\,\,\, 
    \mathcal{A}_{i|A}=\langle\hat{r}_{i|k},\hat{p}_i\rangle;\\
    &
    \mathcal{A}_{\mathrm{CM}}=\langle\hat{x}_{\mathrm{CM}},\hat{P}\rangle,\qquad 
    \mathcal{A}_{i|A}=\langle\hat{r}_{i|k},\hat{\pi}_{i|k}\rangle,
\end{aligned}  
\end{equation}
with $i\neq k$. We then implement element (I), and choose to impose the Machian constraint in Eq.~\eqref{eq:or_constr} and project onto the physical subspace corresponding to the trivial eigenspace of $\hat{P}$. The two sets of local algebras then schematically become
\begin{equation}
\begin{aligned}
    &
    \mathcal{A}_{k|A}=\langle\hat{x}_k,0\rangle,\quad\,\,\,\,\, 
    \mathcal{A}_{i|A}=\langle\hat{r}_{i|k},\hat{p}_i\rangle;\\
    &
    \mathcal{A}_{\mathrm{CM}}=\langle\hat{x}_{\mathrm{CM}},0\rangle,\quad 
    \mathcal{A}_{i|A}=\langle\hat{r}_{i|k},\hat{p}_i\rangle,
\end{aligned}    
\end{equation}
where we have used the fact that, on the $P=0$ surface, the operators $\hat{\pi}_{i|k}$ reduce to $\hat{p}_i$. Thus, on the physical subspace, the two TPSs become equivalent except for the position operator appearing in the non-relative algebras. However, both $\hat{x}_k$ and $\hat{x}_{\mathrm{CM}}$ are now clearly gauge-dependent quantities under the translations generated by $\hat{P}$ and, consequently, neither can have physical relevance within the gauge-based construction.

Applying element (III), we must therefore discard these quantities. All gauge-dependent degrees of freedom that fail to commute with the constraint operator $\hat{P}$ are regarded as inaccessible. In both cases, this amounts to tracing out the non-relative algebra, $\mathcal{A}_{k|A}$ for the first TPS and $\mathcal{A}_{\mathrm{CM}}$ for the second, since these are the only algebras containing gauge-dependent quantities. This is equivalent to the partial trace prescribed by discard-option ($\alpha$) in the symmetry-based approach. By contrast, all relative positions $\hat{r}_{i|k}$ and momenta $\hat{p}_i$ commute with $\hat{P}$. \textit{Both TPSs therefore lead to the same relational perspective for Alice}, namely the one obtained in Ref.~\cite{vanrietvelde_change_2020} for the \maplink{L-ogpn}{Original Perspective Neutral approach}.

This equivalence follows directly from the fact that imposing the Machian constraint renders the absolute positions gauge-dependent and the value of the total momentum a mere convention (see Section~\ref{par:machian}). Before imposing the constraint, $\hat{P}=\sum_i\hat{p}_i$ is a non-trivial quantum observable, whereas the momenta relative to the centre of mass are constructed such that their sum vanishes identically:
\begin{equation}
    \sum_{i}\hat{\pi}_{i|k}
    =
    \sum_{i}\hat{p}_i-\hat{P}
    =
    0.
\end{equation}
Moreover, under the change of convention by a total derivative in Eq.~\eqref{eq:mach_shift}, the momenta $\hat p_i$ are shifted, whereas the $\hat\pi_{i|k}$ are not. Requiring $\hat{P}$ to vanish intuitively just amounts to projecting onto the subspace in which the absolute momenta coincide with those defined relative to the centre of mass, which are independent of the convention. Therefore the gauge-based procedure in this case effectively results in the same accessible algebras and thus the description of the QIT approach for Galilei obtained in Section~\ref{par:QIT_gal}, where the centre of mass momenta are adopted and then the full centre of mass algebra is discarded.

The transformation connecting different perspectives is in fact equivalent to that in Eq.~\eqref{eq:rp_com_tr}, yielding the same unitary as in Eq.~\eqref{eq:QRF_Persp}:
\begin{equation}\label{eq:OPN_jump}
\begin{aligned}
    \hat{S}_{A \to B}
    &=
    \hat{\mathcal{P}}_{AB}\,
    \exp\!\left[
        i\,\hat{r}_{h|k}
        \left(
            \sum_{i\neq k,h}\hat{\pi}_{i|k}
        \right)
    \right]\\
    &=
    \hat{\mathcal{P}}_{AB}\,
    \exp\!\left[
        i\,\hat{r}_{h|k}
        \left(
            \sum_{i\neq k,h}\hat{p}_{i}
        \right)
    \right],
\end{aligned}    
\end{equation}
as expected for the Original PN construction and as also obtained in Ref.~\cite{vanrietvelde_change_2020}. As for the QIT approach for Galilei, this is also the relational description of the original Perspectival approach of Ref.~\cite{giacomini_quantum_2019_c}.

In other words, when internal agents do not assume the existence of any external structure and adopt the Machian constraint $\hat{P}=0$, \textit{the resulting relational description is equivalent to requiring invariance under both global translations and boosts} (see Footnote~\ref{fn:twirl}), or, equivalently, to restricting to quantities commuting with both the total momentum and the centre of mass position. From the relational description of the internal perspectives, the gauge-based Original PN and the symmetry-based QIT approach for Galilei are therefore \maplink{L-ogpn+L-qitg}{effectively indistinguishable} (see also Section~\ref{sec:persp}).

As a final comment, in the original paper in Ref.~\cite{vanrietvelde_change_2020}, element (II) is effectively implemented only after imposing the constraint, through the so-called trivialization map in Eq.~\eqref{eq:triv}. This map corresponds precisely to the unitary connecting the initial external TPS to the Relative positions -- absolute momenta TPS. The final information discard is then implemented through the Schr\"odinger reduction map $\mathcal{R}_S^{(k)}(0)=\sqrt{2\pi}\,\bra{0}_{k}$.

In the idealized situation considered here, imposing the constraint and choosing the TPS commute, and therefore yield the same final result. We have nevertheless chosen to invert their order for two main reasons. First, the QIT tools of partial trace and dephasing offer, in our view, a more transparent description of the information discarding procedures than a projection onto a reference state at the origin, which implements such a discard in a more implicit manner and whose operational interpretation is less clear. Second, choosing the decomposition at the kinematical level, where the Hilbert-space factorization is guaranteed by construction, appears more natural. This choice is especially appropriate in view of possible extensions to more general settings, in which imposing the constraint may prevent the physical Hilbert space from factorizing in a straightforward manner.

\paragraph{The non-zero sector constraint and the\\ Extended Perspective Neutral approach}

\label{par:gen_PN}

We now consider again the two relative position TPSs introduced in Eq.~\eqref{eq:rel_pos_ags}, but implement element (I) through the non-zero sector constraint of Section~\ref{par:ext_PN}. This restricts the physical states to the sector with total momentum $P_0$, which does not need to vanish~\cite{hamette_accessibility_2026_c}. The resulting local algebras are
\begin{equation}
\begin{aligned}
    &\mathcal{A}_{k|A}
    =
    \langle\hat{x}_k,P_0\rangle,
    \qquad\,\,\,\,\,
    \mathcal{A}_{i|A}
    =
    \langle\hat{r}_{i|k},\hat{p}_i\rangle;\\
    &\mathcal{A}_{\mathrm{CM}}
    =
    \langle\hat{x}_{\mathrm{CM}},P_0\rangle,
    \qquad
    \mathcal{A}_{i|A}
    =
    \left\langle
        \hat{r}_{i|k},
        \hat{p}_i-\frac{m_i}{M}P_0
    \right\rangle.
\end{aligned}
\end{equation}
Unlike in the Machian case, the two TPSs remain distinct after the constraint is imposed. The constraint fixes the sum of the absolute momenta to $P_0$, whereas the momenta relative to the centre of mass still trivially satisfy $\sum_i\left(\hat{p}_i-\frac{m_i}{M}P_0\right)=0$. Thus, for $P_0\neq 0$, the absolute momenta do not coincide with the ones relative to the centre of mass on the physical subspace, unlike for the Machian choice of element (I). The difference between the two choices will thus persist in their relative algebras.

Implementing element (III) again requires discarding the gauge-dependent quantities not commuting with the total momentum operator $\hat{P}$. In both cases, this amounts to tracing out the non-relative algebra, $\mathcal{A}_{k|A}$ for the first TPS and $\mathcal{A}_{\mathrm{CM}}$ for the second. The two choices of TPS nevertheless lead to inequivalent relational descriptions.

For the second TPS, the accessible momenta are defined relative to the centre of mass and sum to zero by construction. Consequently, this choice gives the same relational theory as the Original PN approach and the QIT approach for Galilei. The first TPS leads instead to a different description, reproducing the \maplink{L-extpn}{Extended Perspective Neutral approach} proposed in Ref.~\cite{hamette_accessibility_2026_c}, in which different values of $P_0$ label physical charge sectors that can be told apart from within the internal perspectives (see Section~\ref{par:ext_PN}). Since the absolute momenta are restricted by the constraint to the sector with total momentum $P_0$, the resulting relational theory is \maplink{L-opt+L-extpn}{equivalent to the Operational approach for translations} presented in Section~\ref{par:Op_tr} (same choices of elements (II) and (III)), provided that, on the symmetry-based side, Eve prepares the global state in a definite total momentum sector.

As already discussed in Section~\ref{par:Op_tr}, the transformations connecting the corresponding perspectives are
therefore given by
\begin{equation}\label{eq:PN_ext_trnsf}
    \hat{S}^{P_0}_{A \to B}
    =
    \hat{\mathcal{P}}_{AB}\,
    \exp\!\left[
        i\,\hat{r}_{h|k}
        \left(
            \sum_{i\neq k,h}\hat{p}_i-P_0
        \right)
    \right].
\end{equation}
This is precisely the extended unitary in Ref.~\cite{hamette_accessibility_2026_c}, as required. Due to the presence of $P_0$, this unitary acts differently on each physical charge sector, unlike in the Original PN approach, where only one sector is physical.

In this Extended PN approach, Alice has access to the momenta $\hat p_i$ of all particles other than $k$, while Bob can access that of particle $k$, so that by communicating they can compute the sum of all momenta, as assumed in Section~\ref{par:machian}. The change of phases discussed there, by which the agents can recalibrate their momenta, appears in the transformation between their perspectives only as a relative phase depending on $\hat r_{h|k}$, multiplying Eq.~\eqref{eq:PN_ext_trnsf} (see Appendix~\ref{app:toy_model}). This corresponds to replacing $P_0$ by $P_0+c$ and, for $c=-P_0$, gives back the unitary of the Original PN approach in Eq.~\eqref{eq:OPN_jump}. \textit{A single value of $P_0$ can thus always be absorbed in this way, whereas differences between runs with a fixed calibration cannot.}

\paragraph{The relative momentum frame and the gauge-based approaches for boosts}\label{par:rel_mom_boost}
We now consider the TPSs in which particle $k$ defines the relative momenta; see Table~\ref{tab:tps_choices}. Recalling that $\hat{p}_{i|k}:=\hat{p}_i-\frac{m_i}{m_k}\hat{p}_k $ and $\hat{\chi}_{i|k}:=\hat{x}_i-\hat{x}_{\mathrm{CM}}$, the corresponding choices of local algebras are
\begin{equation}\label{eq:rel_mom_ags}
\begin{aligned}
    &\mathcal{A}_{k|A}
    =
    \langle\hat{x}_{\mathrm{CM}},\tfrac{M}{m_k}\hat{p}_k\rangle,
    \qquad
    \mathcal{A}_{i|A}
    =
    \langle\hat{x}_i,\hat{p}_{i|k}\rangle;\\
    &\mathcal{A}_{\mathrm{CM}}
    =
    \langle\hat{x}_{\mathrm{CM}},\hat{P}\rangle,
    \qquad
    \,\,\,\,\,\,\,\,\,\mathcal{A}_{i|A}
    =
    \langle\hat{\chi}_{i|k},\hat{p}_{i|k}\rangle.
\end{aligned}
\end{equation}
One easily finds that the first TPS loses all its quantum content after imposing the total momentum constraint and applying element (III). Since every local algebra contains gauge-dependent quantities that do not commute with the total momentum operator $\hat P$, keeping only the elements of each local algebra that commute with $\hat P$, namely the momenta, removes all quantum coherences, leaving no quantum particles but only classical labels. Combinations of generators of different local algebras, such as $\hat x_i-\hat x_j$, also commute with $\hat P$, but they do not belong to any single subsystem of this TPS and are therefore not kept by ($\gamma$).

For the second TPS, the centre of mass algebra is discarded, while the relative algebras $\mathcal{A}_{i|A}=\langle\hat{\chi}_{i|k},\hat{p}_{i|k}\rangle$ remain accessible. This gives the so-called \maplink{L-pnr}{\textit{relative momentum frame} of the Perspective Neutral approach}, derived using a different gauge procedure in Ref.~\cite{zelezny_quantum_2023}. It represents an \maplink{L-ogpn+L-pnr}{alternative parametrization of the same relational structure} as the Original PN approach, which is formulated using relative positions. It is likewise \maplink{L-qitgr+L-pnr}{equivalent to the alternative basis of the QIT approach for Galilei} discussed in Section~\ref{par:QIT_gal_diff}.

For completeness, we also implement element (I) through the centre of mass constraint in Eq.~\eqref{eq:xcm_secondary_constraint_main}, rather than through the total momentum constraint. The resulting analysis is analogous to those presented in Sections~\ref{par:og_PN} and~\ref{par:gen_PN} for the momentum constraint, with the roles of position and momentum exchanged. The first TPS yields a relational description, which we call the \maplink{L-gb}{gauge-based approach for boosts} and which is \maplink{L-opb+L-gb}{indistinguishable from the Operational approach for boosts} discussed in Section~\ref{par:OP_EP_boost}, restricted to a definite centre of mass position sector. Here the agents have access to the absolute positions $\hat x_i$, from which they can compute the centre of mass position, and a change of the origin of positions plays the role of the calibration of Section~\ref{par:xcm_gauge_model}. The second TPS again yields the relative momentum frame. In particular, its relational description is independent of the value of $X_0$, whereas that of the first TPS depends on the chosen sector. As in the momentum case, the two descriptions coincide in the trivial sector $X_0=0$. More details regarding these cases are discussed in Appendix~\ref{app:rel_mom_boost}.

\paragraph{Gauge-based approach for\\ relative positions and relative momenta}\label{par:PN_EP}

We conclude by presenting another possibility that illustrates the generality of our unified algebraic framework: \maplink{L-pn2}{the gauge-based approach for relative positions and relative momenta}. Recall the definitions
\begin{equation}
\begin{aligned}
    \hat{r}_{i|k}
    &:=\hat{x}_i-\hat{x}_k,
    \qquad
    \hat{p}_{i|j}
    :=\hat{p}_i-\frac{m_i}{m_j}\hat{p}_j,\\
    \hat{r}_{A|A}
    &:=\hat{x}_k-\hat{x}_{\mathrm{CM}},
    \qquad
    \hat{p}_{A|A}
    :=\hat{P}-\frac{M}{m_j}\hat{p}_j.
\end{aligned}
\end{equation}
The local algebras of the Relative positions -- relative momenta TPS associated with Alice, as in Table~\ref{tab:tps_choices}, are
\begin{equation}
\begin{gathered}
    \mathcal{A}_{\mathrm{CM}}
    =
    \langle\hat{x}_{\mathrm{CM}},\hat{P}\rangle,\\[2pt]
    \mathcal{A}_{A|A}
    =
    \langle\hat{r}_{A|A},\hat{p}_{A|A}\rangle,
    \quad
    \mathcal{A}_{i|A}
    =
    \langle\hat{r}_{i|k},\hat{p}_{i|j}\rangle,
\end{gathered}
\end{equation}
with $i\neq k,j$. We now implement element (I) by imposing the constraint. By construction, the relational and the ``extra particle'' algebras commute with the total momentum constraint $\hat{P}$. The only non-zero commutation relation involving this constraint occurs with the centre of mass algebra $\mathcal{A}_{\mathrm{CM}}$.

Let us thus first impose the Machian constraint. This restricts the physical states to the trivial total momentum sector and renders the entire centre of mass subsystem redundant. Applying element (III) then removes access to the gauge-dependent centre of mass algebra. The remaining accessible algebras are then $\mathcal{A}_{A|A} = \langle\hat{r}_{A|A},\hat{p}_{A|A}\rangle$, $\mathcal{A}_{i|A} =\langle\hat{r}_{i|k},\hat{p}_{i|j}\rangle$.
Consequently, the resulting relational description is \maplink{L-epg+L-pn2}{equivalent to the Compositional approach for Galilei} discussed in Section~\ref{par:EP_gal}. As for the relative momentum frame of Section~\ref{par:rel_mom_boost}, it thus represents an \maplink{L-ogpn+L-pn2}{alternative parametrization of the same relational structure} as the Original PN approach, with the gauge-invariant subsystem split into relative variables and ``extra particle'' degrees of freedom.

The same conclusion holds if one imposes a non-zero total momentum sector. The value of $P_0$ restricts the physical states to a definite total momentum sector, but it does not alter the relational description, since all relative positions, relative momenta, and ``extra particle'' observables commute with $\hat{P}$. Hence the resulting relational description is the same as in the zero momentum sector, although the allowed physical states belong to a different global sector, which the internal agents cannot detect.

An entirely analogous argument applies when the centre of mass position constraint is imposed instead. Since the relational and ``extra particle'' algebras also commute with $\hat{x}_{\mathrm{CM}}$, applying element (III) again removes only the centre of mass algebra and leaves the same accessible algebras as with the momentum constraint. Therefore, the choices $P_0=0$, $P_0\neq0$, $X_0=0$, and $X_0\neq0$ lead to the same relational algebraic description, even though they differ in the global constraint sector imposed on the physical states.

\section{The Perspectival Approach}
\label{sec:persp}

In the previous section, we reproduced most approaches to ideal quantum reference frames within our algebraic framework. The Perspectival approach, first introduced in Ref.~\cite{giacomini_quantum_2019_c}, differs from
the others in that it does not appeal to any external structure, whether physical or abstract. Its original realization was shown to be kinematically equivalent to the Perspective Neutral approach of Refs.~\cite{Vanrietvelde_2018b,vanrietvelde_change_2020,hamette_perspectiveneutral_2021,Hoehn_2021}. Here, we interpret it as one realization of a broader construction.

We define the \maplink{pic-perspectival}{Perspectival approach} as the description adopted by an internal agent who has no information about the global structure. Such an agent may subsequently attempt to infer that structure, and the corresponding QRF approach, based on their assumptions about element (I), their definitions in element (II), and their accessible observables in element (III). Accordingly, each global approach considered above can give rise to a different realization of the Perspectival approach.

\subsection{Internal state tomography}

Let Alice, in principle, have access to state tomography based only on her accessible observables, that is, to the statistics she obtains by repeatedly measuring them. In the Perspectival description proposed here, her relational perspective is defined operationally through these statistics. Since Alice has no prior information about the global structure, \textit{she does not in general know how the observables she measures are related within the external description}. From Table~\ref{tab:approaches_summary}, we see that every internal description is represented by the Hilbert space of $N-1$ or $N-2$ standard quantum particles, supplemented in two cases by a classical label. Ideally, the tomography protocol can therefore yield one of two types of result:
\begin{enumerate}
    \item a quantum state of $N'$ quantum particles;
    \item a quantum state of $N'$ quantum particles together with a classical ancilla or label.
\end{enumerate}
Here, $N'$ denotes the number of quantum-particle degrees of freedom accessible to Alice, which need not coincide with the number of particles in the underlying global description. Moreover, Alice has no information about how the global state was prepared, regardless of whether she believes such a global state to be accessible in principle.

The difference between 1 and 2 above distinguishes only a limited subset of the approaches summarized in Table~\ref{tab:approaches_summary}. Situation 2 arises only in the Compositional approaches for translations and boosts, where Alice has direct access to the label identifying the sector but cannot detect coherent superpositions between sectors. In other words, the ``extra particle'' effectively acts as a classical ancilla to which Alice has direct access.

All the remaining approaches lead to situation 1. Since Alice has no access to the global state, the $N'$-particle state she finds may arise from any of the global descriptions she might speculate about, other than those leading to situation 2. Hence, when she tries to infer the approach and the external structure, every approach except the two Compositional ones mentioned above remains a valid candidate. In most cases, the external or kinematical Hilbert space contains $N'+1$ particles. This holds for both symmetry-based and gauge-based constructions.\footnote{For gauge-based constructions, this also follows from the fact that the auxiliary variables introduced in the non-zero sector and centre of mass generalizations of the Perspective Neutral approach are eliminated at the classical level (see Sections~\ref{par:ext_PN} and~\ref{par:xcm_gauge_model}).} The only exception is the Operational approach for Galilei, where the global description contains $N'+2$ particles (see Table~\ref{tab:approaches_summary}). Consequently, the same relational state observed by Alice corresponds to different global states on different external Hilbert spaces, all compatible with her relational description but never testable, since she has no access to them.

Thus, the Perspectival description of a single internal agent determines neither the global Hilbert space, nor the constraint sector, nor the particular implementation of the quantum reference frame. It determines only the state reconstructed from the directly accessible observables, and does not allow one to distinguish uniquely between the QRF approaches.

\subsection{Collaboration helps}
\begin{table*}[t]
\centering
\begin{tblr}{
  colspec = {Q[l,wd=2.6cm] Q[l,wd=2.3cm] Q[l,wd=2.8cm] Q[l,wd=2.3cm] Q[l,wd=2.1cm] Q[l,wd=1.6cm] Q[l,wd=2.75cm]},
  cells = {font=\footnotesize},
  colsep = 3pt,
  rowsep = 2.3pt,
  row{1-2} = {font=\footnotesize\bfseries},
  row{3-5} = {bg=myceleste!55},
  row{6-7} = {bg=myceleste!40},
  row{8-9} = {bg=myceleste!25},
  row{10-11} = {bg=chillred!25},
  row{12-13} = {bg=myorange!25},
  row{17}={bg=gray!20, abovesep=3pt,belowsep=3pt},
  hline{1,3,6,8,10,12,14,15,16,18} = {0.4pt},
  hline{2} = {1-4}{0.4pt, rightpos=-0.8}, hline{2} = {5-7}{0.4pt, leftpos=-0.8},
  hline{17} = {1}{-}{0.4pt}, hline{17} = {2}{-}{0.4pt},
rulesep = 1.5pt,
}
\SetCell[c=4]{c} External description & & & & \SetCell[c=3]{c} Perspectival description (Section~\ref{sec:persp}) & & \\
{Approach\\ (Section)} & {Element (I)\\ Ext.\ structure} & {Element (II)\\ Reference systems} & {Element (III)\\ Accessible obs.} & Relational observables & {d.o.f.\\ init.\ $\to$ fin.} & {QRF unitary\\ $A\to B$} \\
\maplink{L-qitg}{QIT, Galilei} (\ref{par:QIT_gal}) & \maplink{C-n3}{Symm.} & \maplink{T-rpcm}{Pos.\ rel.\ to $k$; mom.\ rel.\ to c.o.m.} & \maplink{O-ab3}{($\alpha$)$=$($\beta$)$\to \mathrm{Tr}_{\mathrm{CM}}$} & $\hat r_{i|k},\ \hat\pi_{i|k}$ & $N\to N{-}1$ & Eq.~\eqref{eq:QRF_Persp} \\
\maplink{L-ogpn}{Original PN} (\ref{par:og_PN}) & \maplink{C-z2}{Gauge: $\hat P{=}0$} & \maplink{T-rpam}{Pos.\ rel.\ to $k$; mom.\ abs./rel.\ to c.o.m.} & \maplink{O-gog}{($\gamma$)$\to \mathrm{Tr}_{k|A/\mathrm{CM}}$} & $\hat r_{i|k},\ \hat p_i{=}\hat\pi_{i|k}$ & $N\to N{-}1$ & Eq.~\eqref{eq:QRF_Persp} \\
\maplink{L-ogpn}{Original PN, $P_0$} (\ref{par:gen_PN}) & \maplink{C-z3}{Gauge: $\hat P{=}P_0$} & \maplink{T-rpcm}{Pos.\ rel.\ to $k$; mom.\ rel.\ to c.o.m.} & \maplink{O-gog}{($\gamma$)$\to \mathrm{Tr}_{\mathrm{CM}}$} & $\hat r_{i|k},\ \hat\pi_{i|k}$ & $N\to N{-}1$ & Eq.~\eqref{eq:QRF_Persp} \\
\maplink{L-qitgr}{QIT, Galilei, rel.\ mom.} (\ref{par:QIT_gal_diff}) & \maplink{C-n5}{Symm.} & \maplink{T-rmcp}{Mom.\ rel.\ to $k$; pos.\ rel.\ to c.o.m.} & \maplink{O-ab5}{($\alpha$)$=$($\beta$)$\to \mathrm{Tr}_{\mathrm{CM}}$} & $\hat\chi_{i|k},\ \hat p_{i|k}$ & $N\to N{-}1$ & Eq.~\eqref{eq:QRF_Persp_rm} \\
\maplink{L-pnr}{PN, rel.\ mom.\ frame} (\ref{par:rel_mom_boost}) & \maplink{C-g5}{Gauge: $\hat P{=}P_0$ or $\hat x_{\mathrm{CM}}{=}X_0$} & \maplink{T-rmcp}{Mom.\ rel.\ to $k$; pos.\ rel.\ to c.o.m.} & \maplink{O-g5}{($\gamma$)$\to \mathrm{Tr}_{\mathrm{CM}}$} & $\hat\chi_{i|k},\ \hat p_{i|k}$ & $N\to N{-}1$ & Eq.~\eqref{eq:QRF_Persp_rm} \\
\maplink{L-epg}{CMP, Galilei} (\ref{par:EP_gal}) & \maplink{C-n1}{Symm.} & \maplink{T-rprm}{Pos.\ rel.\ to $k$; mom.\ rel.\ to $j$} & \maplink{O-b1}{($\beta$)$\to \mathrm{Tr}_{\mathrm{CM}}$} & $\hat r_{i|k},\ \hat p_{i|j}; $ $ \hat{r}_{A|A},\ \hat{p}_{A|A}$ & $N\to N{-}1$ & Eq.~\eqref{eq:ep_gal_U}\\
\maplink{L-pn2}{Gauge, rel.\ pos.--rel.\ mom.}$^{\star}$ (\ref{par:PN_EP}) & \maplink{C-g1}{Gauge: $\hat P{=}P_0$ or $\hat x_{\mathrm{CM}}{=}X_0$} & \maplink{T-rprm}{Pos.\ rel.\ to $k$; mom.\ rel.\ to $j$} & \maplink{O-g1}{($\gamma$)$\to \mathrm{Tr}_{\mathrm{CM}}$} & $\hat r_{i|k},\ \hat p_{i|j};$ $ \hat{r}_{A|A},\ \hat{p}_{A|A}$ & $N\to N{-}1$ & Eq.~\eqref{eq:ep_gal_U}\\
\maplink{L-opt}{OP, translations}$^{\dagger}$ (\ref{par:Op_tr}) & \maplink{C-n2}{Symm.} & \maplink{T-rpam}{Pos.\ rel.\ to $k$; mom.\ absolute} & \maplink{O-a2}{($\alpha$)$\to \mathrm{Tr}_{k|A}$} & $\hat r_{i|k},\ \hat p_i$ & $N\to N{-}1$ & Not guar.; Eq.~\eqref{eq:gen_QRF} at fixed $P$\\
\maplink{L-extpn}{Extended PN} (\ref{par:gen_PN}) & \maplink{C-p2}{Gauge: $\hat P{=}P_0$} & \maplink{T-rpam}{Pos.\ rel.\ to $k$; mom.\ absolute} & \maplink{O-g2}{($\gamma$)$\to \mathrm{Tr}_{k|A}$} & $\hat r_{i|k},\ \hat p_i$ & $N\to N{-}1$ & Eq.~\eqref{eq:PN_ext_trnsf} \\
\maplink{L-opb}{OP, boosts}$^{\dagger}$ (\ref{par:OP_EP_boost}) & \maplink{C-n4}{Symm.} & \maplink{T-rmap}{Mom.\ rel.\ to $k$; pos.\ absolute} & \maplink{O-a4}{($\alpha$)$\to \mathrm{Tr}_{k|A}$} & $\hat x_i,\ \hat p_{i|k}$ & $N\to N{-}1$ & Not guar.; Eq.~\eqref{eq:QRF_boost} at fixed $X$ \\
\maplink{L-gb}{Gauge, boosts}$^{\star}$ (\ref{par:rel_mom_boost}) & \maplink{C-x4}{Gauge: $\hat x_{\mathrm{CM}}{=}X_0$} & \maplink{T-rmap}{Mom.\ rel.\ to $k$; pos.\ absolute} & \maplink{O-g4}{($\gamma$)$\to \mathrm{Tr}_{k|A}$} & $\hat x_i,\ \hat p_{i|k}$ & $N\to N{-}1$ & Eq.~\eqref{eq:QRF_boost}, $X=X_0$ \\
\maplink{L-ept}{CMP, translations} (\ref{par:EP_tr}) & \maplink{C-n2}{Symm.} & \maplink{T-rpam}{Pos.\ rel.\ to $k$; mom.\ absolute} & \maplink{O-b2}{($\beta$)$\to\mathcal{D}_{P,\,k|A}$} & $\hat r_{i|k},\ \hat p_i$; $P$ (cl.) & $N\to N{-}1$ + cl.\ label & Eq.~\eqref{eq:gen_QRF_EP} \\
\maplink{L-epb}{CMP, boosts}$^{\star}$ (\ref{par:OP_EP_boost}) & \maplink{C-n4}{Symm.} & \maplink{T-rmap}{Mom.\ rel.\ to $k$; pos.\ absolute} & \maplink{O-b4}{($\beta$)$\to\mathcal{D}_{x_{\mathrm{CM}},\,k|A}$} & $\hat x_i,\ \hat p_{i|k}$; $X$ (cl.) & $N\to N{-}1$ + cl.\ label & Eq.~\eqref{eq:U_AB_rmap}\\
\maplink{L-opg}{OP, Galilei}$^{\star}$ (\ref{par:EP_gal}) & \maplink{C-n1}{Symm.} & \maplink{T-rprm}{Pos.\ rel.\ to $k$; mom.\ rel.\ to $j$} & \maplink{O-a1}{($\alpha$)$\to \mathrm{Tr}_{\mathrm{CM}}$, $\mathrm{Tr}_{A|A}$} & $\hat r_{i|k},\ \hat p_{i|j}$ & $N\to N{-}2$ & Not guar. \\
\SetCell[c=7]{l} Def.: $\hat r_{i|k}=\hat x_i-\hat x_k$, $\hat\chi_{i|k}=\hat x_i-\hat x_{\mathrm{CM}}$, $\hat\pi_{i|k}=\hat p_i-\tfrac{m_i}{M}\hat P$, $\hat p_{i|k}=\hat p_i-\tfrac{m_i}{m_{k}}\hat p_{k}$ (same for $j$); $\hat{r}_{A|A}=\hat x_k-\hat x_{\mathrm{CM}}$, $\hat{p}_{A|A}=\hat P-\tfrac{M}{m_j}\hat p_j$; $i\neq k,j$. & & & & & & \\
\end{tblr}
\caption{Summary of the QRF approaches reproduced within the algebraic framework presented in this work: Quantum Information Theoretic (QIT) \cite{bartlett_reference_2007}, Perspective Neutral (PN) \cite{vanrietvelde_change_2020,hamette_accessibility_2026_c,zelezny_quantum_2023}, Operational (OP) \cite{loveridge_symmetry_2018} and Compositional (CMP) \cite{castro-ruiz_relative_2025}; $^{\star}$introduced in this work. The last three columns give the Perspectival approach of each realization (see Section~\ref{sec:persp}), i.e.\ what the internal agents reconstruct and compare; its original form of Ref.~\cite{giacomini_quantum_2019_c} corresponds to the dark blue group. $\mathrm{Tr}_Y$ is the partial trace over $Y$; $\mathcal{D}_{O,\,Y}$ is the dephasing channel on subsystem $Y$, in the eigenbasis of $\hat O$. Rows with the same colour have the same accessible algebra, d.o.f.\ and QRF transformation, hence are operationally indistinguishable from the internal perspective; the three shades of blue differ by a reparametrization of the relational subsystem. $^{\dagger}$Indistinguishable from the gauge row of the same colour only for Eve's states in a definite $\hat P$ ($\hat x_{\mathrm{CM}}$) sector. ``Not guar.'' indicates that for a generic state a QRF unitary is not guaranteed to exist. The red links point to the corresponding selections in the interactive meta-map.}
\label{tab:approaches_summary}
\end{table*}

Is there, then, no way of operationally inferring anything about the global structure from a purely Perspectival description? We saw that there is none if Alice is restricted to her own perspective. The situation changes, however, if she can communicate with another internal agent and compare their results. The last column of Table~\ref{tab:approaches_summary} already shows why: different approaches require different transformations to connect the internal perspectives.

\begin{figure}
    \centering
    \includegraphics[width=0.9\linewidth]{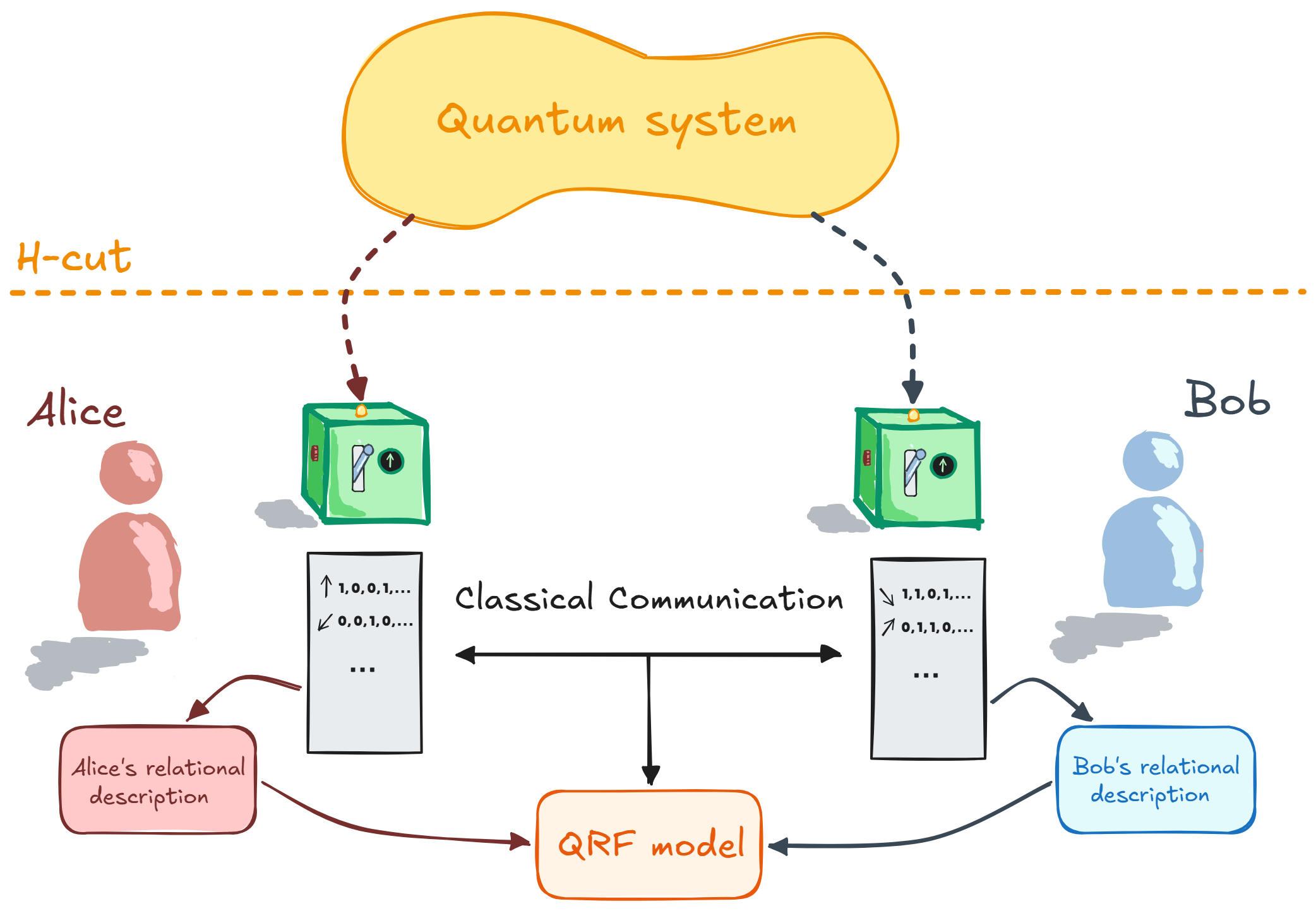}
    \caption{Schematic representation of the collaborative Perspectival protocol. Alice and Bob each perform state tomography of their accessible observables over many runs and settings, reconstructing their respective relational states. By comparing their results through classical communication, they attempt to identify a transformation connecting their perspectives, from which they may infer a QRF model of the underlying global structure.}
    \label{fig:persp_comm}
\end{figure}

Consider the following protocol, illustrated in Figure~\ref{fig:persp_comm}. Alice and Bob each collect data from their own perspective by performing repeated measurements of their accessible observables, over many runs and for many different settings. They then compare their results, run by run, through classical communication. This step is unproblematic, since we assume that all agents and measurement apparatuses lie on the classical side of the Heisenberg cut. From this comparison, they may or may not find a unitary transformation that generally connects their relational states. Using their theoretical knowledge of QRF approaches, they can then try to infer a QRF model describing the situation they are in.

Suppose first that Alice and Bob find that their relational states are always connected by the unitary in Eq.~\eqref{eq:QRF_Persp}, the standard QRF transformation of the original version of the Perspectival approach in Ref.~\cite{giacomini_quantum_2019_c}. Which approach of the algebraic framework they single out then depends on their beliefs about the external structure. If they are agnostic and admit the possible existence of an external agent Eve, they conclude that they are ``experiencing'' the QIT approach for Galilei of Section~\ref{par:QIT_gal}. If they are non-believers and regard their lack of access as fundamental, the external structure must be gauge, and they conclude that they ``live'' in the Original PN approach of Section~\ref{par:og_PN}, which, as shown there, is equivalent to the former at the level of the relational description. In either case, \textit{the situation thus models Galilei invariance, rather than translation invariance as it is usually described}. Element (I) therefore differs from the other elements: it is genuinely a matter of belief which, at least for this symmetry group, \textit{cannot be operationally decided}. The corresponding symmetry-based and gauge-based approaches are thus operationally indistinguishable, even at the collaborative Perspectival level. The same reasoning applies to the other approaches, and the colour coding in Table~\ref{tab:approaches_summary} identifies the symmetry-based and gauge-based pairs that cannot be distinguished.

Suppose instead that Alice and Bob find no unitary that connects their relational states for all settings. From the external point of view, this can happen when the reduction from the external to the internal description is irreversible, since in this case such a unitary is not guaranteed to exist. Alice and Bob, however, cannot see this directly: within the Perspectival approach the external structure is inaccessible and can only be inferred, so all they observe is that they do not find a general unitary relation between the states they reconstruct. Whether an alternative, possibly non-unitary, transformation could be derived in this case, and how, remains an open question. If no such transformation can be found, these approaches might never be detected at the internal level.

The Operational approach for translations provides an example. Here, the total momentum enters the transformation connecting the TPS choices associated with Alice and Bob. Once it is discarded through a partial trace, as prescribed by discard-option~($\alpha$) for element (III), the reduction from the external space to the relational perspectives can no longer be inverted, and for a generic state a unitary is not guaranteed to exist. If instead one restricts to a fixed eigenvalue $P_0$ of the total momentum, one obtains the extended QRF transformation, which depends on $P_0$ as a classical parameter (see Section~\ref{par:Op_tr}). The approach is then indistinguishable from its gauge-based counterpart, the Extended PN approach of Section~\ref{par:gen_PN}.

Since the translation group is abelian, different momentum sectors differ only by a phase in the transformation. Hence, if Alice and Bob only ever test states within a single sector, i.e.\ eigenstates with the same eigenvalue (equivalently, an Extended PN model with fixed $P_0$), \textit{they can absorb this phase into a relative calibration} (see Sections~\ref{par:machian} and~\ref{par:gen_PN}). They then recover the standard $P_0=0$ unitary, and the situation is again indistinguishable from the QIT approach for Galilei or the Original PN approach. Once this calibration is fixed, however, a phase that changes from one run to another rules out both the QIT approach for Galilei and the Original PN approach, in which the transformation never depends on the total momentum. The remaining candidates for the global description are the Operational approach for translations, with Eve preparing a state in a definite momentum sector in each run, and the Extended PN approach with a different value of $P_0$ in each run, which is the only possibility if Alice and Bob do not believe in Eve's existence. \textit{It is therefore the internal data, and not the imposition of a constraint, that determines whether the total momentum has a physical meaning.} In this sense, comparing transformations across sectors gives internal agents operational access to the total momentum, relative to the calibrated sector. This is precisely the situation described in Ref.~\cite{hamette_accessibility_2026_c}, where the total momentum was shown to be accessible to internal agents through communication (see also Ref.~\cite{doat_what_2026}), and our framework provides an intuitive explanation for it (see Appendix~\ref{app:total_P} for an explicit example and its connection with the discussion in the literature).

The algebraic framework therefore shows that a unitary connection between the internal perspectives is guaranteed only in approaches where the reduction from the external to the internal description is invertible. Consequently, once such a connection is established, Alice and Bob can reconstruct a global description compatible with it, as gauge-based or symmetry-based depending on their beliefs. This description is unique only up to the operationally indistinguishable alternatives grouped by colour in Table~\ref{tab:approaches_summary}, and remains a hypothesis consistent with their observations.

\section{Epilogue}\label{sec:epilogue}

In this work we introduced a unified algebraic framework for ideal quantum reference frames associated with the translation, boost and Galilei groups. Within it, we reproduced all current approaches to QRFs in this setting and constructed further possibilities. It therefore offers common ground on how the different approaches can be tested and compared directly. Indeed, it shows that, at least for ideal frames, these approaches are different instances of a single, simple construction. We also provide an \href{https://m4gic42.github.io/qrf-map/}{interactive meta-map} summarizing the main results of the paper: the elements of the framework, the approaches it reproduces, and their connections. We believe it offers an intuitive overview of all the essential information and can  give considerable insight into our proposal.

Within the framework, the differences between the approaches can be traced back to two sources. The first is a genuine physical difference in the setting under consideration: which systems are used as references and which observables they define (II), and which of these are actually directly accessible to internal agents (III). The second is interpretational, and concerns the status of the external structure (I): whether it is regarded as, in principle, operationally accessible to an agent, or as fundamentally inaccessible and thus a mere mathematical artefact. In other words, the question is whether it encodes a physical symmetry or a gauge redundancy~\cite{brading_are_2004,greaves_empirical_2014}. At least for ideal frames of particles on a line, the framework makes clear that this second difference is purely interpretational: it reflects the agents' beliefs, which cannot be operationally distinguished from within. \textit{This suggests that some of the debate in the field stems from differences between communities with distinct aims and backgrounds, rather than from differences in physical content}.

The framework also highlights that none of the approaches provides an operational description of how states are prepared and measured within the internal perspectives (for a recent attempt in this direction, see Ref.~\cite{vanrietvelde_specifying_2026a}). In Section~\ref{sec:persp} we argued that, within the Perspectival description, internal agents can infer the QRF approach and the global description only if they can share information and compute the QRF transformation connecting their perspectives. This shows the central role of the Perspectival approach, since in practice everyone starts in the position of internal agents lacking an external reference frame. Such agents have little choice but to infer the unitary relating their perspectives from what each of them can observe and from comparing their results. Whichever approach supplies a candidate unitary, it is unclear what it would mean to use it as a change of perspective if it failed to relate the data observed by the internal agents. Conversely, once such a unitary is found, the internal agents may, if they wish, use it to formulate hypotheses about the external structure. In both directions, however, we assumed that all agents can, in principle, perform full tomography on their relational states. Note that this would imply the preparation of multiple copies of these states. This is not guaranteed in general, as it depends on how such states can be prepared and which resources are available to the agents~\cite{castroruiz2026_c}. The assumption is also tied to the fact that we work with a \textit{shared Heisenberg cut}, with all agents and their measurement apparatuses on the classical side.

One may also question the physical meaning of the idealized setting considered here. If Alice and Bob are powerful enough to in principle perform tomography and to prepare the relevant states, it is natural to regard them as possessing, at least implicitly, sufficiently good reference frames for these tasks. In the case in which the states are equivalent to those that are available to Eve, one could then ask why their internal perspectives should be considered independently of the external structure to which they appear to have access. The present analysis thus also highlights the limitations of idealized approaches and the need to treat more realistic scenarios, including the use of non-ideal QRFs~\cite{loveridge_symmetry_2018,miyadera_approximating_2016,delaHamette_2021_entanglement,hamette_perspectiveneutral_2021,Glowacki_2023,garmier_perspectives_2025,Riera2025}.

At the same time, this setting can be understood as a well-controlled experiment designed to test ideal descriptions: the agents are assumed to disregard any pre-existing external notions and to reason only from the relational information available to them. Alternatively, one may imagine a game arranged by Eve, who provides Alice and Bob with all relational statistics and asks them to play the role of internal agents. In either case, the situation resembles what can be implemented in realistic laboratory experiments, where classical external reference structures are always available in practice but can be deliberately ignored in order to test the predictions of an internal description.

Ultimately, however, the framework exposes a significant limitation of the approaches it reproduces. It makes explicit what many in the field may have suspected: for ideal QRFs with a shared Heisenberg cut, \textit{all the approaches amount to standard quantum mechanics expressed in different tensor product structures and with different accessible information, that is, to standard quantum information theory}.\footnote{Our framework suggests that this also holds for some of the frames recently proposed in Ref.~\cite{ludescher_quantum_2026} for a generalized Perspective Neutral construction, which do not necessarily correspond to a tensor factor subsystem. For ideal frames of particles on a line, the centre of mass frame considered there, for example, may still be understood as a subsystem in a different TPS. Whether a generalized version of the algebraic framework exists for the other cases studied in that work remains open.} Genuinely new fundamental descriptions of QRFs can only be expected in less idealized settings, involving limited resources, more complex symmetry groups, or perspective-dependent Heisenberg cuts, as in Wigner's friend-type scenarios. In the non-ideal cases in particular, physical symmetries and gauge redundancies may become operationally distinguishable, so that this interpretational difference discussed above could become operational. A generalized the algebraic framework may exist for these cases; alternatively, it may turn out that no such unified construction is possible and that more fundamental differences between the approaches emerge. Either outcome would help clarify these differences. In our view, however, establishing common ground for this simple example, often the starting point of work on QRFs, is an important result and a preparatory step towards addressing these less trivial aspects in a way that is more transparent and accessible to the whole community.

\vspace{-6pt}
\paragraph*{Note.} During the completion of this work, we became aware of independent work~\cite{mattei_galilei_2026} which explores questions that partially overlap with the analysis presented here. This work, which appeared on the arXiv on the same day, presents a construction based on relational phase-space charts that encompasses different approaches to ideal and non-ideal quantum reference frames for Galilei symmetry, and introduces an operational definition of QRF perspectives, clarifying the physical meaning of the loss of subsystem independence for non-ideal frames.

\begin{acknowledgments}
\setlength{\parskip}{6pt}%
The authors warmly thank Esteban Castro-Ruiz, Carlo Cepollaro, Nathan Cohen, Flaminia Giacomini, Apostolos Giovanakis, Davide Mattei, Bruna Sahdo, and Antoine Soulas for insightful discussions. ACdlH acknowledges support from the Institute for Theoretical Studies at ETH Z\"urich through a Junior Research Fellowship. GB acknowledges funding from the France 2030 plan through project ANR-22-PETQ-0006. This research was funded in whole or in part by the
Austrian Science Fund (FWF) [No. 10.55776/F71] and
[No. 10.55776/COE1]. This publication was made possible through the financial support of the ``WOST'' and ``Open Quantum Systems and Causal Structure of Reality'' grants from the John Templeton Foundation. This work contributes to the European Union COST Action CA23130 ``BridgeQG'' and to the
European Union COST Action CA23115 ``RQi''. This work has been supported by the Klaus Tschira Foundation. For the purpose of open access, the authors have applied a CC BY license to any author-accepted manuscript version arising from this submission. During the preparation of this work, the authors used the AI models Claude (Anthropic) and ChatGPT (OpenAI) to assist with text editing, calculations in the appendices and the coding of the interactive meta-map. The authors reviewed all outputs and take full responsibility for the content of this publication.
\end{acknowledgments}

\makeatletter
\newcommand{\bibsmall}{\fontsize{9.5pt}{11pt}\selectfont}
\renewcommand{\bibfont}{\let\small\bibsmall\@clubpenalty\clubpenalty}
\makeatother
\bibliographystyle{bibstyle.bst}
\bibliography{references.bib,manual.bib}
\clearpage
\onecolumngrid
\appendix

\section{Hilbert space factorizations and QRF transformations}\label{app:unitaries}

In this appendix we present the unitaries used in the main text. They are of two different kinds. The first are the unitaries connecting different TPSs of the full Hilbert space, i.e.\ implementing element (II): from Eve's TPS of Eq.~\eqref{eq:og_basis} to the TPSs of Table~\ref{tab:tps_choices}, and between the TPSs of different agents (Sections~\ref{app:general_U} and~\ref{app:ext_to_int}). They act on the full external (or kinematical) Hilbert space, involve no loss of information and are therefore just changes of factorization. The second are the QRF transformations connecting the relational descriptions of two internal agents, which are only defined after element (III) has been applied. In Section~\ref{app:jump_from_U} we show how the latter can be obtained from the former, and in Section~\ref{app:int_to_int} we present those not written explicitly in the main text.

Throughout we set $\hbar=1$. A unitary $\mathcal{U}_{E\to A}$ is a passive transformation that maps a state written in Eve's natural basis to the same state written in the natural basis associated with Alice, $\ket{\psi}^{A}=\mathcal{U}_{E\to A}\ket{\psi}^{E}$; in the gauge-based case, it acts in the same way on the kinematical Hilbert space $\mathcal{H}^{\mathrm{kin}}$. As in the main text, the label $A$ ($B$) on algebras, generators and TPSs refers to the choice of element (II) made for Alice (Bob). Note that these are still described from the external perspective, and Alice's (Bob's) perspective is obtained only after element (III). A QRF transformation $\hat{S}_{A\to B}$ then maps Alice's relational state onto Bob's, so that $\hat{S}_{A\to B}\,\hat{O}\,\hat{S}_{A\to B}^\dagger$ expresses an operator of Alice's Perspectival description in terms of the generators of Bob.

\subsection{General form of the TPS unitaries}\label{app:general_U}

All the TPSs of Table~\ref{tab:tps_choices} are transformations in which the position-like generators of the new local algebras are linear combinations of Eve's positions only, and the momentum-like ones of Eve's momenta only. Denoting by $\hat{Q}_{a|\Lambda}$ and $\hat{\Pi}_{a|\Lambda}$ the canonical pair generating $\mathcal{A}_{a|\Lambda}$, $a=1,\dots,N$, we thus have
\begin{equation}\label{eq:point_tr}
    \hat{Q}_{a|\Lambda}=\sum_b \Lambda_{ab}\,\hat{x}_b,\qquad
    \hat{\Pi}_{a|\Lambda}=\sum_b \left(\Lambda^{-1}\right)_{ba}\,\hat{p}_b ,
\end{equation}
with $\Lambda$ an invertible real matrix. The choice of their form is thus not completely free. Given a choice of new positions, momenta must be linear in the $\hat{p}_b$, satisfying $[\hat{Q}_{a|\Lambda},\hat{\Pi}_{b|\Lambda}]=i\delta_{ab}$. Once all $N$ positions are fixed, the conjugate momenta are thus uniquely determined, and vice versa. Subsystem independence and completeness then hold automatically.

The unitary $\mathcal{U}_\Lambda$ implements the passive change of basis from Eve's TPS to the new one. It is defined by requiring that the new positions and momenta take the standard form,
\begin{equation}\label{eq:unitary_action}
    \hat{Q}_{a|\Lambda}^{\Lambda}:=\mathcal{U}_\Lambda\hat{Q}_{a|\Lambda}\mathcal{U}_\Lambda^\dagger=\hat{x}_a,\qquad
    \hat{\Pi}_{a|\Lambda}^{\Lambda}:=\mathcal{U}_\Lambda\hat{\Pi}_{a|\Lambda}\mathcal{U}_\Lambda^\dagger=\hat{p}_a,
\end{equation}
which fixes $\mathcal{U}_\Lambda$ up to an irrelevant global phase. The superscript indicates that $\hat{Q}_{a|\Lambda}^{\Lambda}$ and $\hat{\Pi}_{a|\Lambda}^{\Lambda}$ act on states written in the new basis, to distinguish them from $\hat{Q}_{a|\Lambda}$ and $\hat{\Pi}_{a|\Lambda}$ of Eq.~\eqref{eq:point_tr}, which act on states written in Eve's basis. In the new basis, the new positions and momenta are therefore described by the same operators $\hat{x}_a$ and $\hat{p}_a$ that, in Eve's basis, describe the positions and momenta of the particles.

When $\Lambda=e^{L}$ for a real matrix $L$, the unitary can be written in exponential form as~\cite{moshinsky_linear_1971, adesso_continuous_2014}:
\begin{equation}\label{eq:U_exp}
    \mathcal{U}_\Lambda=\exp\!\left[-\frac{i}{2}\sum_{a,b}L_{ab}\,\left(\hat{x}_b\hat{p}_a+\hat{p}_a\hat{x}_b\right)\right].
\end{equation}
We can also compute the unitary connecting two TPSs, specified by $\Lambda$ and $\Lambda'$, as
\begin{equation}\label{eq:comp_rule}
    \mathcal{U}_{\Lambda'}\,\mathcal{U}_{\Lambda}^\dagger=\mathcal{U}_{\Lambda'\Lambda^{-1}}.
\end{equation} 

A building block that appears repeatedly in the following is the rescaling of a single position, $\hat{Q}_{a|\Lambda}=\lambda\hat{x}_a$ with $\lambda>0$, all other positions being unchanged, which in turn scales its corresponding momentum $\hat{\Pi}_{a|\Lambda}=\lambda^{-1}\hat{p}_a$. In this case $L_{aa}=\ln\lambda$ is the only non-vanishing entry, and $\mathcal{U}_\Lambda$ is the scale operator~\cite{adesso_continuous_2014}
\begin{equation}\label{eq:squeeze}
    \hat{D}_a(\lambda):=\exp\!\left[-\frac{i}{2}\ln\lambda\,\left(\hat{x}_a\hat{p}_a+\hat{p}_a\hat{x}_a\right)\right].
\end{equation}
For $\lambda<0$ we define $\hat{D}_a(\lambda):=\hat{\mathcal{P}}_a\hat{D}_a(|\lambda|)$, where $\hat{\mathcal{P}}_a$ changes the sign of $\hat{x}_a$ and $\hat{p}_a$, i.e.\ it acts as the parity-swap operator~\cite{giacomini_quantum_2019_c} already introduced after Eq.~\eqref{eq:gen_QRF}, without any exchange of labels. Combined with other transformations through Eq.~\eqref{eq:comp_rule}, this also covers the matrices with $\det\Lambda<0$, which cannot be written as $e^{L}$ with a real $L$.

\subsection{Unitaries for the TPSs of Table~\ref{tab:tps_choices}}\label{app:ext_to_int}

In this section we apply the general formulas of Section~\ref{app:general_U} to derive the transformations connecting the TPSs of Table~\ref{tab:tps_choices}. We will denote $\mathcal{U}_\Lambda$ by $\mathcal{U}_{E\to A}$ ($\mathcal{U}_{E\to B}$), and replace the label $\Lambda$ by $A$ ($B$) in both subscripts and superscripts, when $\Lambda$ specifies the TPS Eve associates with Alice (Bob). The unitaries for Bob follow from those for Alice by replacing $k$ (and $j$) by $h$ (and $l$), and those between different agents from the composition rule in Eq.~\eqref{eq:comp_rule}.

\paragraph{Relative positions}\label{par:U_TPS_rel_pos}
In Section~\ref{par:rel_pos}, we start implementing element (II) by fixing the relative positions $\hat{r}_{i|k}=\hat{x}_i-\hat{x}_k$, $i\neq k$, which alone do not specify the TPS. Completeness requires one more position, which we generically write as a linear combination of Eve's positions. The new positions are thus
\begin{equation}\label{eq:Q_rp}
    \hat{Q}_{i|A}=\hat{r}_{i|k}=\hat{x}_i-\hat{x}_k,\qquad
    \hat{Q}_{k|A}=\sum_a c_a\hat{x}_a=C\,\hat{x}_k+\sum_{i\neq k}c_i\,\hat{r}_{i|k},
\end{equation}
with $C:=\sum_a c_a$, which must be non-zero for $\Lambda$ to be invertible. To derive $\Lambda^{-1}$, we invert Eq.~\eqref{eq:Q_rp}, writing Eve's positions in terms of the new ones,
\begin{equation}
    \hat{x}_k=\frac{1}{C}\left(\hat{Q}_{k|A}-\sum_{i\neq k}c_i\,\hat{Q}_{i|A}\right),\qquad
    \hat{x}_i=\hat{Q}_{i|A}+\hat{x}_k,
\end{equation}
from which Eq.~\eqref{eq:point_tr} gives the momenta
\begin{equation}\label{eq:fam_rp}
    \hat{\Pi}_{k|A}=\frac{\hat{P}}{C},\qquad
    \hat{\Pi}_{i|A}=\hat{p}_i-\frac{c_i}{C}\,\hat{P}.
\end{equation}
From Eq.~\eqref{eq:Q_rp} we can build the new positions in three simple steps:
\begin{enumerate}
    \item shift each $\hat x_i$, for $i\neq k$, by $-\hat x_k$, which gives the relative positions $\hat r_{i|k}$;
    \item rescale $\hat x_k$ by $C$;
    \item shift it by $\sum_{i\neq k}c_i \hat r_{i|k}$, which gives $\hat Q_{k|A}$.
\end{enumerate}
Shifting a position $\hat x_a$ by an amount $u$ that depends only on positions left unchanged, as in steps 1 and 3, is done by the standard translation operator $e^{-iu\hat{p}_a}$, while the rescaling of step 2 is done by the scale operator in Eq.~\eqref{eq:squeeze}. In step 3, the relative positions obtained in step 1 and the momentum of the shifted position are thus described by $\hat{r}^{A}_{i|k}$ and $\hat{\Pi}^{A}_{k|A}$, which equal $\hat{x}_i$ and $\hat{p}_k$ by Eq.~\eqref{eq:unitary_action}, and combining the three steps through Eq.~\eqref{eq:comp_rule} gives
\begin{equation}\label{eq:U_fam_rp}
   \boxed{\;\mathcal{U}_{E\to A}^{rp}
    =\exp\!\left[-i\,\hat{\Pi}^{A}_{k|A}\sum_{i\neq k}c_i\,\hat{r}^{A}_{i|k}\right]\,
    \hat{D}_k(C)\,
        \exp\!\left[i\,\hat{x}_k\sum_{i\neq k}\hat{p}_i\right]\;},
\end{equation}
where the factors act from right to left, each on the positions and momenta produced by the previous ones. Equation~\eqref{eq:fam_rp} makes explicit the ambiguity in the momenta discussed in Section~\ref{sec:TPS_choice}: \emph{every choice of the $c_a$ defines a valid TPS}, with different momenta.

\paragraph*{Relative positions -- absolute momenta.}
Choosing $c_a=\delta_{ak}$, so that $\hat{Q}_{k|A}=\hat{x}_k$, Eq.~\eqref{eq:fam_rp} yields
\begin{equation}
\hat{\Pi}_{k|A}=\hat{P},\qquad \hat{\Pi}_{i|A}=\hat{p}_i,
\end{equation}
which, together with the positions of Eq.~\eqref{eq:Q_rp}, is exactly the Relative positions -- absolute momenta TPS of Eq.~\eqref{eq:rel_pos_abs_mom_LO_AL_A}. Here $C=1$ and $c_i=0$ for $i\neq k$, so only the last factor of Eq.~\eqref{eq:U_fam_rp} survives, and
\begin{equation}
    \mathcal{U}^{rp/am}_{E\to A}=\exp\!\left[i\,\hat{x}_k\sum_{i\neq k}\hat{p}_i\right],
\end{equation}
which is precisely Eq.~\eqref{eq:triv}, i.e.\ the refactorization unitary of the Compositional approach~\cite{sahdo_compositionality_2026}, equivalent to the $N$-particle version of the trivialization map of the PN approach~\cite{vanrietvelde_change_2020}.

\paragraph*{Relative positions -- centre of mass momenta.}
Choosing $c_a=m_a/M$, so that $\hat{Q}_{k|A}=\hat{x}_{\mathrm{CM}}$, Eq.~\eqref{eq:fam_rp} yields
\begin{equation}
\hat{\Pi}_{k|A}=\hat{P},\qquad \hat{\Pi}_{i|A}=\hat{p}_i-\frac{m_i}{M}\hat{P}=\hat{\pi}_{i|k},
\end{equation}
which, together with the positions of Eq.~\eqref{eq:Q_rp}, is the Relative positions -- centre of mass momenta TPS of Eq.~\eqref{eq:rel_pos_COM_LO_AL_A}. Again $C=1$, so the rescaling drops out, and
\begin{equation}\label{eq:U_rpcom}
    \mathcal{U}^{rp/com}_{E\to A}=\exp\!\left[-\frac{i}{M}\,\hat{P}^{A}\sum_{i\neq k}m_i\,\hat{r}^{A}_{i|k}\right]\exp\!\left[i\,\hat{x}_k\sum_{i\neq k}\hat{p}_i\right],
\end{equation}
which is the standard transformation to the centre of mass coordinates, found also in Ref.~\cite{angelo_kinematics_2012}.

\paragraph{Relative momenta}\label{par:U_TPS_rel_mom}
In Section~\ref{par:rel_mom}, element (II) starts instead by fixing the relative momenta $\hat{p}_{i|k}=\hat{p}_i-\frac{m_i}{m_k}\hat{p}_k$, $i\neq k$, and the construction is the dual one, with positions and momenta exchanged. Completeness now requires one more momentum, a generic linear combination of Eve's momenta,
\begin{equation}\label{eq:Pi_rm}
    \hat{\Pi}_{i|A}=\hat{p}_{i|k},\qquad
    \hat{\Pi}_{k|A}=\sum_a d_a\hat{p}_a,
\end{equation}
with $\tilde{M}:=\sum_a d_a m_a\neq 0$. Proceeding as above, Eq.~\eqref{eq:point_tr} gives the positions
\begin{equation}\label{eq:fam_rm}
    \hat{Q}_{k|A}=\frac{M}{\tilde{M}}\,\hat{x}_{\mathrm{CM}},\qquad
    \hat{Q}_{i|A}=\hat{x}_i-d_i\,\hat{Q}_{k|A}.
\end{equation}
The unitary is again built in three steps: shifting $\hat{x}_k$ by $\sum_{i\neq k}\frac{m_i}{m_k}\hat{x}_i$, which gives $\frac{M}{m_k}\hat{x}_{\mathrm{CM}}$ and turns the momenta into $\hat{p}_{i|k}$; rescaling it by $m_k/\tilde{M}$; and shifting each $\hat{x}_i$ by $-d_i\hat{Q}_{k|A}$, with the superscript $A$ in the last step as before, giving
\begin{equation}\label{eq:U_fam_rm}
    \boxed{\;\mathcal{U}_{E\to A}^{rm}=\exp\left[i\,\hat{Q}^{A}_{k|A}\sum_{i\neq k}d_i\,\hat{p}^{A}_{i|k}\right]\hat{D}_k\left(\frac{m_k}{\tilde{M}}\right)\exp\left[-\frac{i}{m_k}\,\hat{p}_k\sum_{i\neq k}m_i\hat{x}_i\right]\;}.
\end{equation}

\paragraph*{Relative momenta -- absolute positions.}
Choosing $d_a=\frac{M}{m_k}\delta_{ak}$, so that $\hat{\Pi}_{k|A}=\frac{M}{m_k}\hat{p}_k$, Eq.~\eqref{eq:fam_rm} yields
\begin{equation}
    \hat{Q}_{k|A}=\hat{x}_{\mathrm{CM}},\qquad \hat{Q}_{i|A}=\hat{x}_i,
\end{equation}
which, together with the momenta of Eq.~\eqref{eq:Pi_rm}, is the Relative momenta -- absolute positions TPS of Eq.~\eqref{eq:abs_pos_rel_mom_LO_AL_A}. Here $\tilde{M}=M$ and $d_i=0$ for $i\neq k$, so only the last two factors of Eq.~\eqref{eq:U_fam_rm} survive, and
\begin{equation}\label{eq:U_aprm}
    \mathcal{U}^{rm/ap}_{E\to A}=\hat{D}_k\!\left(\frac{m_k}{M}\right)\exp\!\left[-\frac{i}{m_k}\,\hat{p}_k\sum_{i\neq k}m_i\hat{x}_i\right],
\end{equation}
the analogue of Eq.~\eqref{eq:triv} with the roles of positions and momenta exchanged, up to the rescaling $\hat{D}_k(m_k/M)$.

\paragraph*{Relative momenta -- centre of mass positions.}
Choosing $d_a=1$, so that $\hat{\Pi}_{k|A}=\hat{P}$, Eq.~\eqref{eq:fam_rm} yields
\begin{equation}
    \hat{Q}_{k|A}=\hat{x}_{\mathrm{CM}},\qquad \hat{Q}_{i|A}=\hat{x}_i-\hat{x}_{\mathrm{CM}}=\hat{\chi}_{i|k},
\end{equation}
which, together with the momenta of Eq.~\eqref{eq:Pi_rm}, is the Relative momenta -- centre of mass positions TPS of Eq.~\eqref{eq:rel_mom_com_LO_AL_A}. Here $\tilde{M}=M$, and
\begin{equation}\label{eq:U_rmcom}
    \mathcal{U}^{rm/com}_{E\to A}=\exp\!\left[i\,\hat{x}^{A}_{\mathrm{CM}}\sum_{i\neq k}\hat{p}^{A}_{i|k}\right]\,\hat{D}_k\!\left(\frac{m_k}{M}\right)\exp\!\left[-\frac{i}{m_k}\,\hat{p}_k\sum_{i\neq k}m_i\hat{x}_i\right].
\end{equation}

\paragraph*{Relative positions -- relative momenta.}
Here element (II) fixes both the positions relative to particle $k$ and the momenta relative to particle $j$ (Section~\ref{par:rel_pos_mom}), and the TPS is completed by the centre of mass algebra $\mathcal{A}_{\mathrm{CM}}$ and by the ``extra particle'' algebra $\mathcal{A}_{A|A}$. The new positions are thus
\begin{equation}\label{eq:Q_rprm}
    \hat{Q}_{\mathrm{CM}}=\hat{x}_{\mathrm{CM}},\qquad
    \hat{Q}_{A|A}=\hat r_{A|A}=\hat{x}_k-\hat{x}_{\mathrm{CM}},\qquad
    \hat{Q}_{i|A}=\hat r_{i|k}= \hat{x}_i-\hat{x}_k,\quad i\neq k,j,
\end{equation}
and, proceeding as above, Eq.~\eqref{eq:point_tr} gives the momenta
\begin{equation}\label{eq:Pi_rprm}
    \hat{\Pi}_{\mathrm{CM}}=\hat{P},\qquad
    \hat{\Pi}_{A|A}=\hat p_{A|A}=\hat{P}-\frac{M}{m_j}\,\hat{p}_j,\qquad
    \hat{\Pi}_{i|A}=\hat p_{i|j}=\hat{p}_i-\frac{m_i}{m_j}\,\hat{p}_j,\quad i\neq k,j,
\end{equation}
which are exactly the generators of Eq.~\eqref{eq:ep_alg_choice_A}.

Compared to the Relative positions -- centre of mass momenta TPS, only the $j$-th relative position $\hat{r}_{j|k}$ is replaced by $\hat{r}_{A|A}$. We can thus start from $\mathcal{U}^{rp/com}_{E\to A}$ of Eq.~\eqref{eq:U_rpcom}, which already deals with $\hat{x}_{\mathrm{CM}}$ and all the $\hat{r}_{i|k}$, and then only transform $\hat{r}_{j|k}$ into $\hat{r}_{A|A}$. Using the definition of $\hat{x}_{\mathrm{CM}}$, we can write $\hat{r}_{A|A}$ in terms of the relative positions as
\begin{equation}
\hat{r}_{A|A}=\hat{x}_k-\hat{x}_{\mathrm{CM}}
=\frac{1}{M}\sum_{a}m_a\,(\hat{x}_k-\hat{x}_a)
=-\sum_{a\neq k}\frac{m_a}{M}\,\hat{r}_{a|k}
=-\frac{m_j}{M}\,\hat{r}_{j|k}-\sum_{i\neq k,j}\frac{m_i}{M}\,\hat{r}_{i|k}.
\end{equation}
The position $\hat{r}_{A|A}$ is thus obtained from $\hat{r}_{j|k}$ in two more steps: rescaling it by $m_j/M$ and changing its sign, and shifting it by the last term above, which contains only the other relative positions.

This time the rescaling is done by $\hat{D}_j(m_j/M)$, as in Eq.~\eqref{eq:squeeze}, together with the change of sign by the parity $\hat{\mathcal{P}}_j$, needed here because $\det\Lambda=-m_j/M<0$. One thus finds
\begin{equation}\label{eq:U_rprm}
    \mathcal U^{rp/rm}_{E\to A}
    =\exp\!\left[\frac{i}{M}\,\hat p^{A}_{A|A}\sum_{i\neq k,j}m_i\,\hat r^{A}_{i|k}\right]\,
    \hat{\mathcal{P}}_j\,\hat D_j\!\left(\frac{m_j}{M}\right)\,
    \mathcal{U}^{rp/com}_{E\to A}.
\end{equation}

\paragraph{TPSs sharing the centre of mass algebra}\label{par:shared_com}
The Relative positions -- centre of mass momenta, Relative momenta -- centre of mass positions and Relative positions -- relative momenta TPSs all contain $\mathcal{A}_{\mathrm{CM}}=\langle\hat{x}_{\mathrm{CM}},\hat{P}\rangle$ (see Eqs.~\eqref{eq:rel_pos_COM_LO_AL_A},~\eqref{eq:rel_mom_com_LO_AL_A} and~\eqref{eq:ep_alg_choice_A}). Moreover, in all three the remaining positions, $\hat{r}_{i|k}$, $\hat{\chi}_{i|k}$ and $\hat{r}_{A|A}$, are combinations of the relative positions $\hat{r}_{i|k}$ alone. Going from one of these TPSs to another leaves $\hat{x}_{\mathrm{CM}}$ unchanged and the remaining positions are only recombined among themselves. By the linear combinations in Eq.~\eqref{eq:point_tr}, the same holds for the centre of mass momentum $\hat{P}$ and the remaining momenta. The unitary obtained through the composition rule in Eq.~\eqref{eq:comp_rule} connecting two of these TPSs, labelled by $X$ and $Y$, therefore acts trivially on $\mathcal{A}_{\mathrm{CM}}$ and only changes the coordinates of the remaining subsystems, i.e.\ it takes the form
\begin{equation}\label{eq:U_shared_com}
    \mathcal{U}^{X}_{E\to A}\,\mathcal{U}^{Y\,\dagger}_{E\to A}=\mathbb{I}_{\mathrm{CM}}\otimes\hat{V}^{Y\to X},
\end{equation}
where $\mathbb{I}_{\mathrm{CM}}$ is the identity on $\mathcal{A}_{\mathrm{CM}}$ and $\hat{V}^{Y\to X}$ acts only on the remaining subsystems. In particular, between the Relative positions -- centre of mass momenta and the Relative momenta -- centre of mass positions TPSs, the remaining subsystems are the relational ones, which are thus only reparametrized, as stated in Section~\ref{par:rel_mom}. Between these and the Relative positions -- relative momenta TPS, the remaining subsystems also include the ``extra particle'' algebra $\mathcal{A}_{A|A}$, so this TPS is also only a reparametrization of the subsystem complementary to $\mathcal{A}_{\mathrm{CM}}$. The same holds for the TPSs associated with Bob and, since $\mathcal{A}_{\mathrm{CM}}$ is the same for Alice and Bob, also for the unitaries connecting a TPS associated with Alice to one associated with Bob.

\subsection{From TPS unitaries to QRF transformations}\label{app:jump_from_U}
The unitary $\mathcal{U}_{A\to B}:=\mathcal{U}_{E\to B}\,\mathcal{U}^{\dagger}_{E\to A}$ of Eq.~\eqref{eq:comp_rule} is a change of TPS on the full Hilbert space, not a QRF transformation. To obtain one we have to impose element (III), and the result is a QRF transformation valid for all states only if this does not remove access to observables involved in the change of TPS. A QRF transformation is thus obtained in two cases: either the unitary factorizes and acts trivially on the discarded subsystem, or it is controlled by an operator of the discarded subsystem whose value is not lost by element (III). We show this explicitly for the Relative positions -- centre of mass momenta and Relative positions -- absolute momenta TPSs.

\paragraph*{Relative positions -- centre of mass momenta.}
Both TPSs associated with Alice and Bob share the centre of mass algebra, so by Eq.~\eqref{eq:U_shared_com} the unitary connecting them factorizes as
\begin{equation}\label{eq:U_AB_rpcom}
    \mathcal{U}^{rp/com}_{A\to B}=\mathbb{I}_{\mathrm{CM}}\otimes\hat{S}_{A\to B},
\end{equation}
where $\hat{S}_{A\to B}$ implements the change from Alice's to Bob's relative positions,
\begin{equation}
    \hat{r}_{i|h}=\hat{r}_{i|k}-\hat{r}_{h|k},\qquad
    \hat{r}_{k|h}=-\hat{r}_{h|k},\qquad i\neq k,h.
\end{equation}
As in Section~\ref{app:ext_to_int}, it is obtained in two steps: a translation of the relative positions $\hat{r}_{i|k}$ by $-\hat{r}_{h|k}$, followed by the parity-swap $\hat{\mathcal{P}}_{AB}$, which changes the sign of $\hat{r}_{h|k}$ and exchanges the labels $k$ and $h$. This gives precisely the QRF transformation of the QIT approach for Galilei and of the Original PN approach~\cite{giacomini_quantum_2019_c,vanrietvelde_change_2020} in Eqs.~\eqref{eq:QRF_Persp} and~\eqref{eq:OPN_jump},
\begin{equation}\label{eq:QRF_persp_app}
    \hat{S}_{A\to B}=\hat{\mathcal{P}}_{AB}\exp\left[i\,\hat{r}^{A}_{h|k}\sum_{i\neq k,h}\hat{\pi}^{A}_{i|k}\right].
\end{equation}
Since $\mathcal{U}^{rp/com}_{A\to B}$ acts trivially on the centre of mass, tracing it out gives
\begin{equation}
    \mathrm{Tr}_{\mathrm{CM}}\left[\mathcal{U}^{rp/com}_{A\to B}\,\hat\rho^A\,\mathcal{U}^{rp/com\,\dagger}_{A\to B}\right]
    =\hat{S}_{A\to B}\,\mathrm{Tr}_{\mathrm{CM}}\left[\hat\rho^A\right]\hat{S}^{\dagger}_{A\to B},
\end{equation}
for any state $\hat{\rho}^A$ on the full Hilbert space, Eve's one or the kinematical one in the gauge-based approaches, written in Alice's basis. \emph{Alice's and Bob's relational states are thus always related by the QRF transformation of Eq.~\eqref{eq:QRF_persp_app}, both for the QIT approach for Galilei (Section~\ref{par:QIT_gal}) and for the Original PN approach (Section~\ref{par:og_PN})}, where we have $\hat{P}=0$ and absolute and centre of mass momenta coincide.

\paragraph*{Relative positions -- absolute momenta.}
In this case the non-relative algebras associated with Alice and Bob, $\mathcal{A}_{k|A}=\langle\hat{x}_k,\hat{P}\rangle$ and $\mathcal{A}_{h|B}=\langle\hat{x}_h,\hat{P}\rangle$, differ, and the unitary does not factorize. Bob's positions in terms of Alice's are
\begin{equation}
    \hat{x}_h=\hat{x}_k+\hat{r}_{h|k},\qquad
    \hat{r}_{k|h}=-\hat{r}_{h|k},\qquad
    \hat{r}_{i|h}=\hat{r}_{i|k}-\hat{r}_{h|k},\quad i\neq k,h.
\end{equation}
The unitary is obtained as in the previous case, except that the translation now also shifts the reference position $\hat{x}_k$ by $\hat{r}_{h|k}$. Since the momentum conjugate to $\hat{x}_k$ is $\hat{P}$, this gives
\begin{equation}\label{eq:U_AB_rpam}
    \mathcal{U}^{rp/am}_{A\to B}
    =\hat{\mathcal{P}}_{AB}\exp\left[i\,\hat{r}^{A}_{h|k}\left(\sum_{i\neq k,h}\hat{p}^{A}_i-\hat{P}^{A}\right)\right].
\end{equation}
Since $\hat{P}^{A}$ commutes with the exponent and is mapped onto itself, the unitary splits into total momentum sectors,
\begin{equation}\label{eq:U_AB_rpam_P}
    \mathcal{U}^{rp/am}_{A\to B}=\int\mathrm{d}P\,\ket{P}_{h|B}\!\bra{P}_{k|A}\otimes\hat{S}^{P}_{A\to B},
\end{equation}
where in each sector the relative algebras transform with
\begin{equation}\label{eq:gen_QRF_app}
    \hat{S}^{P}_{A\to B}:=\hat{\mathcal{P}}_{AB}\exp\left[i\,\hat{r}^{A}_{h|k}\left(\sum_{i\neq k,h}\hat{p}^{A}_i-P\right)\right],
\end{equation}
which is the transformation of Eqs.~\eqref{eq:gen_QRF} and~\eqref{eq:PN_ext_trnsf}, found in Ref.~\cite{hamette_accessibility_2026_c} for the PN approach in a non-zero total momentum sector. The unitary is thus \emph{controlled by the total momentum}, which belongs to both non-relative algebras.

Applying element (III):
\begin{itemize}
    \item for discard-option ($\beta$), the dephasing in the eigenbasis of $\hat{P}$ commutes with Eq.~\eqref{eq:U_AB_rpam}, and Alice and Bob keep access to the value of the total momentum (the ``extra particle''). Therefore their states are connected precisely by the unitary in Eq.~\eqref{eq:U_AB_rpam}, corresponding to the one for the Compositional approach for translations (Section~\ref{par:EP_tr}) in Eq.~\eqref{eq:gen_QRF_EP};
    \item for discard-option ($\alpha$), access to both the reference position and the total momentum is removed and traced out. Alice's and Bob's relational states are then
    \begin{equation}
    \begin{aligned}
        &\mathrm{Tr}_{k|A}\left[\hat{\rho}^A\right]=\int\mathrm{d}P\,\hat{\rho}^A_P,\\
        &\mathrm{Tr}_{h|B}\left[\mathcal{U}^{rp/am}_{A\to B}\,\hat{\rho}^A\,\mathcal{U}^{rp/am\,\dagger}_{A\to B}\right]=\int\mathrm{d}P\,\hat{S}^{P}_{A\to B}\,\hat{\rho}^A_P\,\hat{S}^{P\,\dagger}_{A\to B},
    \end{aligned}
    \end{equation}
    with $\hat{\rho}^A_P:=\bra{P}\hat{\rho}^A\ket{P}_{k|A}$, as follows directly from Eq.~\eqref{eq:U_AB_rpam_P}. In other words, Bob's state is obtained by applying a different unitary in each total momentum sector. It thus depends on the decomposition of Alice's state into these sectors, \emph{which is not accessible to her, and in general it cannot be obtained from Alice's state alone} (see Section~\ref{par:Op_tr}). Only if $\hat{\rho}^A$ is supported in a single sector $P$ does a single term survive, and $\hat{S}^{P}_{A\to B}$ of Eq.~\eqref{eq:gen_QRF_app} gives the QRF transformation of the Operational approach for translations (Section~\ref{par:Op_tr}), for a total momentum eigenstate. For $P=P_0$, it also gives the one of its gauge-based counterpart, the Extended PN approach (Section~\ref{par:gen_PN}), whose physical states lie in this sector by construction.
\end{itemize}

The same two mechanisms cover the other TPSs of Table~\ref{tab:tps_choices}. The Relative momenta -- centre of mass positions and Relative positions -- relative momenta TPSs associated with Alice and Bob also share $\mathcal{A}_{\mathrm{CM}}$, so the unitary factorizes as in Eq.~\eqref{eq:U_AB_rpcom}, and tracing out only the centre of mass gives a QRF transformation for any state. For the Relative positions -- relative momenta TPS, this is discard-option ($\beta$). Discard-option ($\alpha$), which yields the Operational approach for Galilei (see Section~\ref{par:EP_gal}), also removes the ``extra particle'' algebra. Since the unitary acts non-trivially on this algebra, a QRF unitary is not guaranteed to exist. The Relative momenta -- absolute positions TPS is instead the analogue of the Relative positions -- absolute momenta one, with the roles of positions and momenta exchanged. The explicit QRF transformations are given in Section~\ref{app:int_to_int}, where the superscript $A$ is dropped.

\subsection{Transformations between internal perspectives}\label{app:int_to_int}

We finally collect the QRF transformations between the relational descriptions of Alice and Bob that are not written explicitly in the main text. Those for the Relative positions -- centre of mass momenta and Relative positions -- absolute momenta TPSs, Eqs.~\eqref{eq:QRF_Persp},~\eqref{eq:gen_QRF},~\eqref{eq:gen_QRF_EP} and~\eqref{eq:PN_ext_trnsf}, were derived in Section~\ref{app:jump_from_U}. The remaining ones are obtained in the same way by writing the relation between Alice's and Bob's accessible generators, and building the unitary implementing it from translations, rescalings and the parity-swap, as in Sections~\ref{app:ext_to_int} and~\ref{app:jump_from_U}.

\paragraph*{QIT approach for Galilei in a different basis.}
For the Relative momenta -- centre of mass positions TPSs associated with Alice and Bob in Eq.~\eqref{eq:rel_mom_com_LO_AL_A}, the relational generators are related by the map in Eq.~\eqref{eq:rm_com_tr}, with $i\neq k,h$,
\begin{equation}\label{eq:rm_com_tr_app}
\begin{aligned}
&\hat{\chi}_{i|k}\mapsto \hat{\chi}_{i|h}, 
\qquad\qquad
\hat{\chi}_{h|k}\mapsto -\frac{1}{m_h}\sum_{a\neq h}m_a\hat{\chi}_{a|h},\\
&\hat{p}_{i|k}\mapsto \hat{p}_{i|h}-\frac{m_i}{m_k}\hat{p}_{k|h}, 
\qquad
\hat{p}_{h|k} \mapsto -\frac{m_h}{m_k}\hat p_{k|h}.
\end{aligned}    
\end{equation}
Since the TPSs associated with Alice and Bob share $\mathcal{A}_{\mathrm{CM}}=\langle\hat{x}_{\mathrm{CM}},\hat{P}\rangle$, by Eq.~\eqref{eq:U_shared_com}, the unitary $\mathcal{U}^{rm/com}_{A\to B}$ connecting the two factorizes, acting trivially on the centre of mass subsystem, so that the QRF transformation acts only on the relational subsystem. It is implemented by
\begin{equation}\label{eq:QRF_Persp_rm}
    \hat{S}_{A \to B}
    = \hat{\mathcal{P}}_{AB}\, \hat{D}_h\left(\frac{m_h}{m_k}\right)\,\exp\left[-\frac{i}{m_h}\,\hat{p}_{h|k}\left(\sum_{i\neq k,h} m_i\,\hat{\chi}_{i|k}\right)\right],
\end{equation}
where $\hat{\mathcal{P}}_{AB}$ is the usual parity-swap operator that also exchanges labels. From Eq.~\eqref{eq:squeeze}, the scale operator is
\begin{equation}\label{eq:rescaling_map}
 \hat{D}_h\left(\frac{m_h}{m_k}\right)=\exp\left[\frac{i}{2}\ln\left(\frac{m_k}{m_h}\right)\left(\hat{\chi}_{h|k}\hat{p}_{h|k}+\hat{p}_{h|k}\hat{\chi}_{h|k}\right)\right].
\end{equation} 

One can then directly verify that $\hat{S}_{A\to B}\,\hat{O}\,\hat{S}_{A\to B}^\dagger$ reproduces the map in Eq.~\eqref{eq:rm_com_tr_app}. The exponential leaves the positions $\hat{\chi}_{i|k}$, $i\neq k,h$, invariant and shifts the momenta as $\hat{p}_{i|k}\mapsto\hat{p}_{i|k}+\frac{m_i}{m_h}\hat{p}_{h|k}$, while $\hat D_h(m_h/m_k)$ and $\hat{\mathcal{P}}_{AB}$ account for the mass rescaling and the exchange of the labels $k$ and $h$.
  
This unitary is the dual of Eq.~\eqref{eq:QRF_persp_app}, with positions and momenta exchanged. There, the exponential is a translation of the other particles by the relative position $\hat{r}_{h|k}$, generated by their momenta. Here, $\hat{p}_{h|k}/m_h=\hat{p}_h/m_h-\hat{p}_k/m_k$ is the velocity of particle $h$ relative to particle $k$ (this holds as long as the velocity depends linearly on the momentum through the inverse of the mass, while in general this relation depends on the dynamics, which we do not consider here), and the exponential is a boost of the relational subsystem by this velocity, generated by the mass-weighted positions. The additional rescaling $\hat D_h(m_h/m_k)$, absent in Eq.~\eqref{eq:QRF_persp_app}, ensures that it is the relative velocity, rather than the relative momentum, that changes sign, $\hat{p}_{h|k}/m_h\mapsto-\hat{p}_{k|h}/m_k$ (see Eq.~\eqref{eq:rm_com_tr_app}). 

Moreover, since the TPSs associated with Alice and Bob share $\mathcal{A}_{\mathrm{CM}}$ also with their Relative positions -- centre of mass momenta ones, by Eq.~\eqref{eq:U_shared_com} they are connected to them by unitaries acting only on the relational subsystem, $\hat{V}_A=\hat{V}^{rp/com\to rm/com}$ for Alice and its analogue $\hat{V}_B$ for Bob, so that
\begin{equation}\label{eq:S_reparam}
    \hat{S}^{rm/com}_{A\to B}=\hat{V}_B\,\hat{S}^{rp/com}_{A\to B}\,\hat{V}_A^{\dagger},
\end{equation}
where $\hat{S}^{rp/com}_{A\to B}$ and $\hat{S}^{rm/com}_{A\to B}$ denote the QRF transformations of Eqs.~\eqref{eq:QRF_persp_app} and~\eqref{eq:QRF_Persp_rm}, in the relative position and relative momentum cases, respectively. The two descriptions are thus two parametrizations of the same QIT approach for Galilei (Sections~\ref{par:QIT_gal} and~\ref{par:QIT_gal_diff}). The same transformation connects the perspectives in the relative momentum frame of the Perspective Neutral approach (Section~\ref{par:rel_mom_boost}).

\paragraph*{Operational, Compositional and gauge-based approaches for boosts.}
For the Relative momenta -- absolute positions TPSs associated with Alice and Bob in Eq.~\eqref{eq:abs_pos_rel_mom_LO_AL_A}, the generators are related by
\begin{equation}\label{eq:ap_rm_tr}
\begin{aligned}
&\hat{x}_{i}\mapsto \hat{x}_{i},
\qquad\qquad
\hat{x}_{h}\mapsto \frac{M}{m_h}\,\hat{x}_{\mathrm{CM}}-\frac{1}{m_h}\sum_{a\neq h}m_a\hat{x}_{a},\\
&\hat{p}_{i|k}\mapsto \hat{p}_{i|h}-\frac{m_i}{m_k}\hat{p}_{k|h},
\qquad
\hat{p}_{h|k} \mapsto -\frac{m_h}{m_k}\hat p_{k|h},
\end{aligned}
\end{equation}
with $i\neq k,h$. The momenta transform as in Eq.~\eqref{eq:rm_com_tr_app}, while the position $\hat{x}_h$ of Bob's reference particle now involves $\hat{x}_{\mathrm{CM}}$, which belongs to both non-relative algebras. This is the analogue of the Relative positions -- absolute momenta case of Section~\ref{app:jump_from_U}, with positions and momenta exchanged and the total momentum replaced by the centre of mass position. Compared to Eq.~\eqref{eq:QRF_Persp_rm}, the exponent now also contains $\hat{x}_{\mathrm{CM}}$,
\begin{equation}\label{eq:U_AB_rmap}
    \mathcal{U}^{rm/ap}_{A\to B}
    =\hat{\mathcal{P}}_{AB}\,\hat{D}_h\left(\frac{m_h}{m_k}\right)\exp\left[-\frac{i}{m_h}\,\hat{p}^{A}_{h|k}\left(\sum_{i\neq k,h}m_i\,\hat{x}^{A}_i-M\hat{x}^{A}_{\mathrm{CM}}\right)\right],
\end{equation}
where the scale operator of Eq.~\eqref{eq:rescaling_map} acts on the pair $(\hat{x}_h,\hat{p}_{h|k})$. As in Eq.~\eqref{eq:U_AB_rpam_P}, the unitary is thus controlled by $\hat{x}_{\mathrm{CM}}$, and in each sector $X$ the relative algebras transform with
\begin{equation}\label{eq:QRF_boost}
    \hat{S}^{X}_{A \to B}
    = \hat{\mathcal{P}}_{AB}\,\hat{D}_h\left(\frac{m_h}{m_k}\right)\exp\left[-\frac{i}{m_h}\,\hat{p}_{h|k}\left(\sum_{i\neq k,h} m_i\,\hat{x}_{i}-MX\right)\right],
\end{equation}
where the centre of mass position enters through the translation $\exp\left[i\,(MX/m_h)\,\hat{p}_{h|k}\right]$ of $\hat{x}_h$, the counterpart of the phase $\exp\left[-iP\,\hat{r}_{h|k}\right]$ in Eq.~\eqref{eq:gen_QRF_app}. Element (III) then gives the same cases as in Section~\ref{app:jump_from_U}. With discard-option ($\beta$), which keeps access to the centre of mass position, Eq.~\eqref{eq:U_AB_rmap} is the QRF transformation of the Compositional approach for boosts; with discard-option ($\alpha$), which traces out the whole non-relative algebra and gives the Operational approach for boosts, a QRF unitary is not guaranteed, unless $\hat{\rho}^A$ lies in a single sector $X$, where it is given by Eq.~\eqref{eq:QRF_boost} (Section~\ref{par:OP_EP_boost}). In the gauge-based approach for boosts, the constraint of Eq.~\eqref{eq:xcm_secondary_constraint_main} fixes $X=X_0$ by construction, and the QRF transformation is also given by Eq.~\eqref{eq:QRF_boost}. For $X=0$, Eq.~\eqref{eq:QRF_boost} takes the same form as Eq.~\eqref{eq:QRF_Persp_rm}, consistently with the equivalence of the two descriptions for $X_0=0$ (Section~\ref{par:rel_mom_boost}).

\paragraph*{Compositional approach for Galilei.}
For the Relative positions -- relative momenta TPSs associated with Alice and Bob in Eqs.~\eqref{eq:ep_alg_choice_A} and~\eqref{eq:ep_alg_choice_B}, with Alice's reference particles $k,j$ and Bob's ones $h,l$ all distinct and $i\neq k,j,h,l$, the relational and ``extra particle'' generators are related by
\begin{equation}\label{eq:ep_gal_tr}
\begin{aligned}
&\hat{r}_{i|k}\mapsto \hat{r}_{i|h}-\hat{r}_{k|h},
\quad
\hat{r}_{h|k}\mapsto -\hat{r}_{k|h},
\quad
\hat{r}_{A|A}\mapsto \hat{r}_{k|h}+\hat{r}_{B|B},
\quad
\hat{r}_{l|k}\mapsto -\hat{r}_{k|h}-\frac{M}{m_l}\,\hat{r}_{B|B}-\frac{1}{m_l}\sum_{a\neq h,l}m_a\,\hat{r}_{a|h},\\
&\hat{p}_{i|j}\mapsto \hat{p}_{i|l}-\frac{m_i}{m_j}\,\hat{p}_{j|l},
\quad
\hat{p}_{l|j}\mapsto -\frac{m_l}{m_j}\,\hat{p}_{j|l},
\quad
\hat{p}_{h|j}\mapsto \hat{p}_{B|B}-\sum_{a\neq h,l}\hat{p}_{a|l}-\frac{m_h}{m_j}\,\hat{p}_{j|l},
\quad
\hat{p}_{A|A}\mapsto \hat{p}_{B|B}-\frac{M}{m_j}\,\hat{p}_{j|l}.
\end{aligned}
\end{equation}
These follow directly from the definitions of $\hat{r}_{A|A}$ and $\hat{p}_{A|A}$ in Eqs.~\eqref{eq:Q_rprm} and~\eqref{eq:Pi_rprm}, the analogous ones for Bob, and $\sum_i m_i(\hat{x}_i-\hat{x}_{\mathrm{CM}})=0$.

As in Eq.~\eqref{eq:S_reparam}, this QRF transformation is related to the one of the QIT approach for Galilei, Eq.~\eqref{eq:QRF_persp_app}, by the reparametrizations $\hat{V}_A=\hat{V}^{rp/com\to rp/rm}$ and $\hat{V}_B$, which now also involve the ``extra particle'', consistently with the Compositional approach for Galilei being a different parametrization of the QIT approach for Galilei (Section~\ref{par:EP_gal}). Explicitly, the unitary is
\begin{equation}\label{eq:ep_gal_U}
\begin{aligned}
    \hat{S}_{A\to B}={}&\hat{\mathcal{P}}_{AB}\,
    \exp\left[i\,\hat{r}_{h|k}\left(\sum_{i\neq k,j,h,l}\hat{p}_{i|j}-\hat{p}_{A|A}\right)\right]\hat{D}_l\left(\frac{m_l}{m_j}\right)\\
    &\cdot\exp\left[-\frac{i}{m_l}\left(\sum_{i\neq k,j,h,l}m_i\,\hat{r}_{i|k}+M\,\hat{r}_{A|A}+(m_h+m_j)\,\hat{r}_{h|k}\right)\hat{p}_{l|j}\right],
\end{aligned}
\end{equation}
where the scale operator of Eq.~\eqref{eq:squeeze} acts on the pair $(\hat{r}_{l|k},\hat{p}_{l|j})$, and $\hat{\mathcal{P}}_{AB}$ is the usual parity-swap, which acts as
\begin{align}
    (\hat{r}_{h|k},\hat{p}_{h|j})&\mapsto(-\hat{r}_{k|h},-\hat{p}_{k|l}), & (\hat{r}_{l|k},\hat{p}_{l|j})&\mapsto(-\hat{r}_{j|h},-\hat{p}_{j|l}),\\
    (\hat{r}_{A|A},\hat{p}_{A|A})&\mapsto(\hat{r}_{B|B},\hat{p}_{B|B}), & (\hat{r}_{i|k},\hat{p}_{i|j})&\mapsto(\hat{r}_{i|h},\hat{p}_{i|l}),\quad i\neq k,j,h,l.
\end{align}
The same unitary connects the perspectives in the gauge-based model of Section~\ref{par:PN_EP}, for all the constraints considered there, since these leave the relational and ``extra particle'' algebras unchanged.

The transformation in Eq.~\eqref{eq:ep_gal_U} is a combination of the QRF transformations for translations and boosts. The first exponential has the same structure as Eq.~\eqref{eq:U_AB_rpam} and changes the reference for the positions from $k$ to $h$; the rescaling, together with the second exponential, has the same structure as Eq.~\eqref{eq:U_AB_rmap} and changes the reference for the momenta from $j$ to $l$; and the parity-swap exchanges both pairs of labels. In both, the ``extra particle'' takes the role of the reference operator controlling the transformation, as in the Compositional approaches for translations and boosts (Sections~\ref{par:EP_tr} and~\ref{par:OP_EP_boost}): $\hat{p}_{A|A}$, the total mass times the velocity of the centre of mass relative to particle $j$, replaces the total momentum in the translation, and $-\hat{r}_{A|A}$, the centre of mass position relative to particle $k$, replaces $\hat{x}_{\mathrm{CM}}$ in the boost. Unlike in those cases, however, the two now form a single canonical pair, the ``extra particle'' system, which is therefore kept as a whole rather than as a classical label.

For discard-option ($\alpha$), which yields the Operational approach for Galilei (Section~\ref{par:EP_gal}), Eq.~\eqref{eq:ep_gal_tr} shows why a QRF unitary is not guaranteed, as anticipated in Section~\ref{app:jump_from_U}. Indeed, some of Alice's relational generators, e.g.\ $\hat{r}_{l|k}$ and $\hat{p}_{h|j}$, are mapped onto combinations involving Bob's ``extra particle'' generators, which are then traced out.

\section{Gauge-based models: constraints and details}\label{app:gauge_models}

In the Perspective Neutral approach~\cite{vanrietvelde_change_2020}, one starts from a redundant kinematical Hilbert space and, following Dirac's quantization of constrained systems~\cite{henneaux_quantization_1992}, imposes a constraint to project onto the physical subspace. For a constraint on the total momentum this, up to normalization, reads
\begin{equation}\label{eq:phys_proj_app}
    \ket{\psi}^{\mathrm{phys}}
    =\delta(\hat P-P_0)\ket{\psi}^{\mathrm{kin}}
    =\int\mathrm{d}a\,e^{i(\hat P-P_0)a}\ket{\psi}^{\mathrm{kin}},
\end{equation}
with $P_0=0$ in the original formulation and $P_0\neq 0$ in the extension of Ref.~\cite{hamette_accessibility_2026_c}. The perspective of reference $k$ is then obtained by applying the trivialization map, Eq.~\eqref{eq:triv}, followed by the Schr\"odinger reduction map $\mathcal{R}_S^{(k)}(0)=\sqrt{2\pi}\,\bra{0}_k$.

In the first three sections of this appendix, Sections~\ref{app:machian_model}, \ref{app:toy_model} and~\ref{app:xcm_gauge_model}, we briefly review the constrained-system origin of the gauge conditions employed in the main text, starting from the corresponding Lagrangians. Their purpose is not to derive the dynamics of the models in full generality, but to distinguish the Machian PN constraint from gauge models in which different values of the constraint label sectors that can be told apart, either of a gauge-invariant total momentum or of the centre of mass position. In the last section, Section~\ref{app:rel_mom_boost}, we present the detailed treatment of the relative momentum TPSs with the centre of mass constraint, summarized in Section~\ref{par:rel_mom_boost}.

\subsection{The Machian Perspective Neutral model}
\label{app:machian_model}

The original Perspective Neutral (PN) construction can be formulated through the Machian Lagrangian (so called because it depends only on relative velocities, in the spirit of Mach's principle). This Lagrangian is given by
\begin{equation}\label{eq:mach_L_app}
    L_{\mathrm{Mach}}
    =
    \frac{1}{2}\sum_i m_i\dot{x}_i^2
    -
    \frac{1}{2M}
    \left(\sum_i m_i\dot{x}_i\right)^2,
\end{equation}
with, as usual, $M:=\sum_i m_i$.
The canonical momenta are
\begin{equation}\label{eq:mach_momenta_app}
    p_i
    :=
    \frac{\partial L_{\mathrm{Mach}}}{\partial\dot{x}_i}
    =
    m_i\dot{x}_i
    -
    \frac{m_i}{M}\sum_jm_j\dot{x}_j.
\end{equation}
Their sum vanishes identically,
\begin{equation}\label{eq:mach_primary_constraint}
    P:=\sum_i p_i=0.
\end{equation}
The Legendre transform is thus non-invertible, and
Eq.~\eqref{eq:mach_primary_constraint} is a primary constraint in the
sense of Dirac.

The Machian Lagrangian was originally constructed to be invariant under any time-dependent global shift~\cite{barbour_machs_1982,ferraro_relational_2016},
\begin{equation}\label{eq:mach_time_shift}
    x_i\longmapsto x_i+\theta(t)
    \qquad
    \forall i.
\end{equation}
Indeed, Eq.~\eqref{eq:mach_L_app} can be written entirely in terms of relative velocities,
\begin{equation}
    L_{\mathrm{Mach}}
    =
    \frac{1}{4M}
    \sum_{i,j}m_im_j
    \left(\dot{x}_i-\dot{x}_j\right)^2,
\end{equation}
which are left unchanged by such a shift. For $\theta(t)=a+bt$, Eq.~\eqref{eq:mach_time_shift} reduces to global translations and Galilei boosts, so that the model is in particular Galilei invariant. By contrast, the Lagrangian of $N$ free particles, given by the first term of Eq.~\eqref{eq:mach_L_app}, changes under a boost by a total time derivative, and is thus invariant only up to such a term. Conversely, requiring exact invariance under translations and boosts already restricts any Lagrangian depending only on positions and velocities to their relative values, and hence guarantees invariance under any $\theta(t)$.

Applying the Legendre transform and adding the primary constraint, one obtains the total Hamiltonian
\begin{equation}
    H_{\mathrm{Mach}}
    =
    \sum_i\frac{p_i^2}{2m_i}
    +
    v(t)P,
\end{equation}
where $v(t)$ is a Lagrange multiplier. Preservation of $P=0$ generates no further constraints, since $P$ commutes with all the momenta, and hence the Poisson bracket $\{P,H_{\mathrm{Mach}}\}$ vanishes. Thus $P$ is the only constraint of the model, and it is first class. It generates common translations of the coordinates, and the freedom in the choice of $v(t)$ is the Hamiltonian counterpart of the invariance under Eq.~\eqref{eq:mach_time_shift}. Indeed, Hamilton's equations and the inversion of Eq.~\eqref{eq:mach_momenta_app} give, respectively,
\begin{equation}
    \dot{x}_i=\frac{p_i}{m_i}+v(t),
    \qquad
    \dot{x}_i=\frac{p_i}{m_i}+\dot{x}_{\mathrm{CM}}.
\end{equation}
From the first, changing $v(t)$ shifts all velocities by the same amount, exactly as a time-dependent global shift does, with a constant change corresponding to a Galilei boost. Comparing the two, one finds $v(t)=\dot{x}_{\mathrm{CM}}$, while the momenta only fix the velocities relative to the centre of mass. Since $v(t)$ is not fixed by any equation, the velocity of the centre of mass itself is an arbitrary function of time. This is a first indication that the entire centre of mass degree of freedom is gauge, and thus unphysical. Note that, while this velocity is arbitrary, the total momentum stays fixed at $P=0$, so that it carries no information on the motion of the centre of mass.

A shifted version of the constraint can be obtained by adding a total
derivative,
\begin{equation}\label{eq:tot_dev_l_L}
    L_{\mathrm{Mach}}'
    =
    L_{\mathrm{Mach}}
    +
    \frac{\mathrm{d}}{\mathrm{d}t}
    \left(
        \frac{c}{M}\sum_i m_i x_i
    \right).
\end{equation}
The canonical momenta then become
\begin{equation}\label{eq:shifted_mom}
    p_i'
    =
    p_i+\frac{m_i}{M}c,
\end{equation}
and therefore satisfy
\begin{equation}
    \sum_i p_i'=c.
\end{equation}
Since the added term is a total derivative, the Euler--Lagrange equations are unchanged, and only the convention for the momenta is modified. Changing the value in the constraint thus always amounts to such a redefinition. This is precisely where the exact Galilei invariance of the Machian model plays a role. For $N$ free particles, a boost $x_i\mapsto x_i+bt$ changes the standard Lagrangian by a total derivative,
\begin{equation}
    \frac{1}{2}\sum_i m_i\dot{x}_i^2
    \longmapsto
    \frac{1}{2}\sum_i m_i\dot{x}_i^2
    +
    \frac{\mathrm{d}}{\mathrm{d}t}
    \left(
        b\sum_i m_i x_i+\frac{1}{2}Mb^2t
    \right),
\end{equation}
which, apart from the last term, has the same form as in Eq.~\eqref{eq:tot_dev_l_L} with $c=Mb$, and accordingly shifts the momenta as in Eq.~\eqref{eq:shifted_mom}. For free particles, however, this shift reflects a physical change in the state of motion of the whole system, since their total momentum is $M\dot{x}_{\mathrm{CM}}$. In the Machian model, instead, boosts leave the Lagrangian, and hence the momenta, unchanged. The same total derivative can therefore only be added by hand, as a change of convention, and the value of the total momentum has no physical meaning.

In the quantum case, the same freedom appears in the phases of the position eigenstates, which, as noted by Dirac~\cite{dirac_principles_1981}, are arbitrary and can be changed without affecting the canonical commutation relations. Multiplying each position eigenstate by a phase depending on $x_{\mathrm{CM}}$, through the unitary $e^{ic\hat x_{\mathrm{CM}}}$, shifts the momenta as in Eq.~\eqref{eq:shifted_mom},
\begin{equation}\label{eq:quantum_shift}
e^{-ic\,\hat x_{\mathrm{CM}}}\,\hat p_i\,e^{ic\,\hat x_{\mathrm{CM}}}
=
\hat p_i+\frac{m_i}{M}c,
\end{equation}
and thus maps the sector $P=0$ into the sector $P=c$. This again shows that \emph{$c$ is a convention in the Machian model}, rather than a physical parameter labelling distinct sectors.

Operationally, this shift amounts to a recalibration of how the momenta are measured, i.e.\ to a choice of where the zero of momentum is set. Since in the Machian model all physical states satisfy the same constraint, Alice and Bob can always absorb a non-zero value of the total momentum by such a recalibration. This is no longer possible if they observe states with different total momenta while keeping their calibration fixed, as happens in the Operational approach for translations when Eve prepares states in different definite sectors (see Section~\ref{app:toy_model}). Such observations are incompatible with the Machian model. To account for them while keeping a non-believer stance on element (I), we show in the following that a different gauge model can be constructed.

\subsection{A translation-gauge toy model with non-zero sectors}
\label{app:toy_model}

As discussed in Section~\ref{sec:gauge-based}, the Lagrangian of such a model is a proposal of the internal agents, constructed to reproduce their observation that different values of the total momentum can be told apart. Its form is nevertheless the natural one. Starting from free particles, the global translation symmetry is promoted to a gauge symmetry by replacing the velocities with covariant ones, $\dot x_i\mapsto\dot x_i-\lambda$, where the auxiliary variable $\lambda$ transforms as $\lambda\mapsto\lambda+\dot\theta(t)$ under $x_i\mapsto x_i+\theta(t)$. The simplest additional term that is gauge-invariant up to a total derivative is a coupling $\lambda P_0$ to a constant source. This gives
\begin{equation}
    L_{\mathrm{toy}}^{P_0}=\frac{1}{2}\sum_i m_i(\dot x_i-\lambda)^2+\lambda P_0,
\end{equation}
which is the analogue of minimal coupling in electromagnetism, with $\lambda$ playing the role of the scalar potential and $P_0$ that of a static external charge. For $P_0=0$, eliminating $\lambda$ through its equation of motion, $\lambda=\dot x_{\mathrm{CM}}$, yields precisely the Machian Lagrangian, which is thus the source-free member of the same family (cf.\ the best-matching procedure of Ref.~\cite{barbour_machs_1982}). Expanding the square, the Lagrangian reads
\begin{equation}\label{eq:toy_lagrangian}
    L_{\mathrm{toy}}^{P_0}
    =
    \frac{1}{2}\sum_i m_i\dot{x}_i^2
    -
    \lambda
    \left(
        \sum_i m_i\dot{x}_i-P_0
    \right)
    +
    \frac{M}{2}\lambda^2,
\end{equation}
where $P_0$ is a free parameter of the model. The canonical momenta are
\begin{equation}\label{eq:mom_ext_PN_app}
    p_\lambda
    =
    \frac{\partial L_{\mathrm{toy}}^{P_0}}
    {\partial\dot{\lambda}}
    =
    0,
    \qquad
    p_i
    =
    \frac{\partial L_{\mathrm{toy}}^{P_0}}
    {\partial\dot{x}_i}
    =
    m_i(\dot{x}_i-\lambda).
\end{equation}
The first equality gives the primary constraint $p_\lambda=0$.

Applying the Legendre transform and adding the primary constraint, one obtains the total Hamiltonian
\begin{equation}\label{eq:toy_hamiltonian}
    H_{\mathrm{toy}}^{P_0}
    =
    \sum_i\frac{p_i^2}{2m_i}
    +
    \lambda
    \left(
        \sum_i p_i-P_0
    \right)
    +
    u(t)p_\lambda,
\end{equation}
where $u(t)$ enforces the primary constraint. Requiring preservation of the primary constraint in Eq.~\eqref{eq:mom_ext_PN_app} gives
\begin{equation}
    \dot{p}_\lambda
    =
    \{p_\lambda,H_{\mathrm{toy}}^{P_0}\}
    =
    -
    \left(
        \sum_i p_i-P_0
    \right)
    =0.
\end{equation}
Thus one obtains the secondary constraint
\begin{equation}\label{eq:toy_secondary_constraint}
    \mathcal{C}_{P_0}
    :=
    \sum_i p_i-P_0
    =0.
\end{equation}
No further constraints arise. The two first-class constraints generate the gauge transformation
\begin{equation}\label{eq:toy_gauge_transformation}
    x_i\longmapsto x_i+\theta(t),
    \qquad
    \lambda\longmapsto\lambda+\dot{\theta}(t).
\end{equation}
The combination $\dot{x}_i-\lambda$ is invariant under Eq.~\eqref{eq:toy_gauge_transformation}, and hence so are the momenta in Eq.~\eqref{eq:mom_ext_PN_app}.
The secondary constraint is therefore a gauge-invariant relation,
\begin{equation}
    \sum_i p_i=P_0.
\end{equation}

For a fixed value of $P_0$, eliminating $\lambda$ through its equation of motion, $\lambda=\dot x_{\mathrm{CM}}-P_0/M$, gives 
\begin{equation}
    L_{\mathrm{toy}}^{P_0}=\left.L_{\mathrm{Mach}}'\right|_{c=P_0}-\frac{P_0^2}{2M},
\end{equation}
where $L_{\mathrm{Mach}}'$ is in Eq.~\eqref{eq:tot_dev_l_L} and the total Hamiltonians coincide up to a constant and a redefinition of the Lagrange multiplier. A single sector is thus just the shifted Machian model, and its value could again be absorbed by a recalibration. What the model adds is that its gauge-invariant momenta $p_i=m_i(\dot x_i-\lambda)$ are defined in the same way for all values of $P_0$, whereas the shifted Machian momenta $p_i'$ in Eq.~\eqref{eq:shifted_mom} explicitly contain the constraint value $c$. Different values of $P_0$ can therefore be described with the same momenta, that is, with a fixed calibration, and their differences cannot be absorbed, as expected when Alice and Bob can tell different charge sectors apart. This is the sense in which $P_0$ plays a role analogous to a global charge (see Section~\ref{par:ext_PN}).

This can also be seen from the transformation between the internal perspectives in the Extended PN approach, Eq.~\eqref{eq:gen_QRF_app} with $P=P_0$. The change of phases of Eq.~\eqref{eq:quantum_shift} appears there only as a relative phase depending on $\hat r_{h|k}$,
\begin{equation}\label{eq:recal_S}
\hat S^{P_0}_{A\to B}\,e^{-ic\,\hat r_{h|k}}=\hat S^{P_0+c}_{A\to B}.
\end{equation}
For a single value of $P_0$, choosing $c=-P_0$ thus gives back the transformation of the Original PN approach in Eq.~\eqref{eq:QRF_persp_app}, consistently with a single sector being internally indistinguishable from the Machian model. A second value $P_0'$ with the same calibration, however, yields $\hat S^{P_0'-P_0}_{A\to B}$, and this difference can no longer be removed, so that the two models can be told apart.

\subsection{A gauge model with a centre of mass position constraint}
\label{app:xcm_gauge_model}

As a further possibility, one may constrain the centre of mass position rather than the total momentum. Such a model is again a proposal that the internal agents, not believing in the external structure, may construct. It is the gauge-based counterpart of the Operational approach for boosts, accounting for the observations made when Eve prepares states in different definite centre of mass position sectors. The Lagrangian is thus built with the aim of obtaining a model in which the absolute positions $x_i$ and the relative momenta $p_i-\frac{m_i}{m_k}p_k$ are gauge-invariant, in contrast to the previous models, where these roles were swapped.

Recall the definitions
\begin{equation}
    {x}_{\mathrm{CM}}
    :=
    \frac{1}{M}\sum_i m_i x_i,
    \qquad
    M:=\sum_i m_i,
\end{equation}
and consider
\begin{equation}\label{eq:xcm_gauge_lagrangian}
    L_{\mathrm{CM}}
    =
    \frac{1}{2}\sum_i m_i
    \left(\dot{x}_i-\dot{{x}}_{\mathrm{CM}}\right)^2
    +
    P\,\dot{{x}}_{\mathrm{CM}}
    -
    \lambda M
    \left({x}_{\mathrm{CM}}-X_0\right).
\end{equation}
Here, $P$ and $\lambda$ are auxiliary variables, while $X_0$ is a free parameter of the model. The centre of mass kinetic term has been removed and replaced by the first-order term $P\dot{{x}}_{\mathrm{CM}}$. The particle momenta are
\begin{equation}\label{eq:xcm_particle_momenta}
    p_i
    :=
    \frac{\partial L_{\mathrm{CM}}}
    {\partial\dot{x}_i}
    =
    m_i\left(\dot{x}_i-\dot{{x}}_{\mathrm{CM}}\right)
    +
    \frac{m_i}{M}P.
\end{equation}
Since neither $\dot P$ nor $\dot\lambda$ appears in Eq.~\eqref{eq:xcm_gauge_lagrangian}, their conjugate momenta give the primary constraints $\pi_P=0$ and $p_\lambda=0$. Moreover, summing Eq.~\eqref{eq:xcm_particle_momenta} over $i$ eliminates the velocities and yields a third primary constraint,
\begin{equation}\label{eq:xcm_P_identification}
    \mathcal{C}_P:= P_{\mathrm{tot}}-P= 0,
    \qquad
    P_{\mathrm{tot}}:=\sum_i p_i.
\end{equation}
Since $\{\pi_P,\mathcal{C}_P\}=1$, the pair $(\pi_P,\mathcal{C}_P)$ is second class. Passing to the Dirac bracket eliminates $(P,\pi_P)$ and sets $P=P_{\mathrm{tot}}$, leaving the brackets of the particle variables unchanged.
Consequently,
\begin{equation}\label{eq:xcm_velocity_relation}
    \dot{x}_i-\dot{{x}}_{\mathrm{CM}}
    =
    \frac{p_i}{m_i}
    -
    \frac{P_{\mathrm{tot}}}{M}.
\end{equation}
In particular, the momenta determine only the velocity differences. The common velocity $\dot{{x}}_{\mathrm{CM}}$ is not determined by the Legendre transform, but by the equations of motion, as shown below. Using Eq.~\eqref{eq:xcm_velocity_relation}, one finds
\begin{equation}\label{eq:xcm_legendre_first_term}
    \sum_i p_i\dot{x}_i
    =
    \sum_i p_i
    \left(
        \frac{p_i}{m_i}
        -
        \frac{P_{\mathrm{tot}}}{M}
        +
        \dot{{x}}_{\mathrm{CM}}
    \right)
    =
    \sum_i\frac{p_i^2}{m_i}
    -
    \frac{P_{\mathrm{tot}}^2}{M}
    +
    P_{\mathrm{tot}}\dot{{x}}_{\mathrm{CM}},
\end{equation}
where Eq.~\eqref{eq:xcm_P_identification} was used. Similarly,
\begin{equation}\label{eq:xcm_legendre_kinetic_term}
    \frac{1}{2}\sum_i m_i
    \left(\dot{x}_i-\dot{{x}}_{\mathrm{CM}}\right)^2=
    \frac{1}{2}\sum_i m_i
    \left(
        \frac{p_i}{m_i}
        -
        \frac{P_{\mathrm{tot}}}{M}
    \right)^2
    =
    \frac{1}{2}\sum_i\frac{p_i^2}{m_i}
    -
    \frac{P_{\mathrm{tot}}^2}{2M}.
\end{equation}

The canonical Hamiltonian is therefore
\begin{equation}\label{eq:xcm_hamiltonian}
    H_{\mathrm{CM}}=
    \sum_i p_i\dot{x}_i-L_{\mathrm{CM}}
    =
    \frac{1}{2}\sum_i\frac{p_i^2}{m_i}
    -
    \frac{P_{\mathrm{tot}}^2}{2M}
    +
    \lambda M
    \left({x}_{\mathrm{CM}}-X_0\right).
\end{equation}
Equivalently, since
$P_{\mathrm{tot}}=\sum_i p_i$,
\begin{equation}\label{eq:xcm_hamiltonian_particle_form}
    H_{\mathrm{CM}}
    =
    \frac{1}{2}\sum_i\frac{1}{m_i}\left(p_i-\frac{m_i}{M}P_{\mathrm{tot}}\right)^2
    +
    \lambda M
    \left({x}_{\mathrm{CM}}-X_0\right).
\end{equation}
Thus, although $P_{\mathrm{tot}}$ appears when the Hamiltonian is written in terms of the particle momenta, it occurs only through the momenta relative to the centre of mass. There is no physical centre of mass kinetic term of the form $P_{\mathrm{tot}}^2/(2M)$.

The momentum conjugate to $\lambda$ vanishes,
\begin{equation}
    p_\lambda=0,
\end{equation}
so that $\lambda$ acts as a Lagrange multiplier. Preservation of $p_\lambda=0$ gives the secondary constraint
\begin{equation}\label{eq:xcm_secondary_constraint}
    \mathcal{C}_{X_0}
    :=
    {x}_{\mathrm{CM}}-X_0
    =0.
\end{equation}
Since the two kinetic contributions in Eq.~\eqref{eq:xcm_hamiltonian} have opposite brackets with $x_{\mathrm{CM}}$, 
\begin{equation}
    \left\{x_{\mathrm{CM}},\frac{1}{2}\sum_i \frac{p_i^2}{m_i}\right\}=-\left\{x_{\mathrm{CM}},-\frac{P_{\mathrm{tot}}^2}{2M}\right\}=\frac{P_{\mathrm{tot}}}{M},
\end{equation} 
one therefore has
\begin{equation}
    \dot{\mathcal{C}}_{X_0}
    =
    \dot{{x}}_{\mathrm{CM}}
    =
    \{x_{\mathrm{CM}},H_{\mathrm{CM}}\}
    =
    0,
\end{equation}
in agreement with the Euler--Lagrange equation for $P$, rather than $\dot{{x}}_{\mathrm{CM}}=P_{\mathrm{tot}}/M$. Hence preservation of $\mathcal{C}_{X_0}$ generates no further condition on $P_{\mathrm{tot}}$, and $p_\lambda=0$ and $\mathcal{C}_{X_0}=0$ are first class.

Consider a shift of the auxiliary variable $P$ by $-\varepsilon(t)$, an arbitrary function of time. Since $P$ multiplies only $\dot{x}_{\mathrm{CM}}$, if $\varepsilon$ is constant this changes the Lagrangian only by a total derivative. When $\varepsilon$ depends on time, the remaining term proportional to $\dot{\varepsilon}$ is absorbed by a suitable change of $\lambda$, which plays the same role as in the translation-gauge toy model. The resulting gauge transformation, which leaves all positions unchanged, is
\begin{equation}\label{eq:xcm_gauge_transformation}
    \delta_\varepsilon P
    =
    -\varepsilon(t),
    \qquad
    \delta_\varepsilon\lambda
    =
    \frac{\dot{\varepsilon}(t)}{M},
    \qquad
    \delta_\varepsilon x_i=0.
\end{equation}
Indeed, the Lagrangian then changes by
\begin{equation}
    \delta_\varepsilon L_{\mathrm{CM}}
    =
    -\varepsilon\dot{{x}}_{\mathrm{CM}}
    -
    \dot{\varepsilon}
    \left({x}_{\mathrm{CM}}-X_0\right)
    =
    -\frac{\mathrm{d}}{\mathrm{d}t}
    \left[
        \varepsilon
        \left({x}_{\mathrm{CM}}-X_0\right)
    \right],
\end{equation}
so that the equations of motion are not affected. With $\delta_\varepsilon x_i=0$, Eq.~\eqref{eq:xcm_particle_momenta} gives
\begin{equation}
    \delta_\varepsilon p_i
    =
    -\frac{m_i}{M}\,\varepsilon(t),
    \qquad
    \delta_\varepsilon P_{\mathrm{tot}}
    =
    -\varepsilon(t).
\end{equation}
All momenta are thus shifted in proportion to the masses, as in a time-dependent boost with velocity $-\varepsilon(t)/M$. This is precisely what $\varepsilon\,\mathcal{C}_{X_0}$ generates, since $\{p_i,x_{\mathrm{CM}}\}=-m_i/M$. As a consequence, the total momentum is gauge-dependent, rather than being fixed as in the Machian model, while the absolute positions $x_i$ and the relative momenta $p_i-\frac{m_i}{m_k}p_k$ are gauge-invariant. The physical content of the constraint lies instead in the centre of mass position, fixed to $X_0$. Overall, the model realizes boost invariance as a gauge symmetry, complementary to the models discussed above, in which translations are gauge and the constraint is on the total momentum.
\subsection{Relative momentum TPSs and the centre of mass constraint}
\label{app:rel_mom_boost}

We provide here the details of the analysis summarized in Section~\ref{par:rel_mom_boost}. Consider the TPSs in which particle $k$ defines the relative momenta. We use the definitions
\begin{equation}\label{eq:relpos_app}
     \hat{p}_{i|k}
    :=
    \hat{p}_i-\frac{m_i}{m_k}\hat{p}_k,
    \qquad
    \hat{\chi}_{i|k}
    :=
    \hat{x}_i-\hat{x}_{\mathrm{CM}}.  
\end{equation}

The two choices of local algebras are
\begin{equation}\label{eq:rel_mom_ags_app}
\begin{aligned}
    &\mathcal{A}_{k|A}
    =
    \langle\hat{x}_{\mathrm{CM}},\tfrac{M}{m_k}\hat{p}_k\rangle,
    \qquad
    \mathcal{A}_{i|A}
    =
    \langle\hat{x}_i,\hat{p}_{i|k}\rangle;\\
    &\mathcal{A}_{\mathrm{CM}}
    =
    \langle\hat{x}_{\mathrm{CM}},\hat{P}\rangle,
    \qquad
    \,\,\,\,\,\,\,\,\,\mathcal{A}_{i|A}
    =
    \langle\hat{\chi}_{i|k},\hat{p}_{i|k}\rangle.
\end{aligned}
\end{equation}

First impose element (I) through the total momentum constraint, either  in its Machian form or in a non-zero sector. The first TPS contains gauge-dependent variables in every local algebra. Consequently, after element (III) is applied, only the momenta, which commute with the constraint, remain accessible in each local algebra. Since their conjugate positions are removed, they are classical variables, and this TPS gives no quantum relational description.

For the second TPS, the constraint fixes the total momentum sector in the non-relative algebra, while the relational variables remain accessible. In the zero sector, this can be written schematically as
\begin{equation}
    \mathcal{A}_{\mathrm{CM}}
    =
    \langle\hat{x}_{\mathrm{CM}},0\rangle,
    \qquad
    \mathcal{A}_{i|A}
    =
    \langle\hat{\chi}_{i|k},\hat{p}_{i|k}\rangle.
\end{equation}
Element (III) removes the non-relative algebra and leaves $\mathcal{A}_{i|A}=\langle\hat{\chi}_{i|k},\hat{p}_{i|k}\rangle$.
The resulting description is the relative momentum frame of the Perspective Neutral approach, obtained using a different gauge procedure than in Ref.~\cite{zelezny_quantum_2023}. It should be regarded as an alternative parametrization of the Perspective Neutral relational structure, rather than as a distinct physical theory. The same equivalence appears in the QIT approach for Galilei discussed in Section~\ref{par:QIT_gal_diff}.

We next implement element (I) through the centre of mass constraint
\begin{equation}
    \left(\hat{x}_{\mathrm{CM}}-X_0\right)
    \ket{\psi}^{\mathrm{phys}}
    = 0.
\end{equation}
The two choices of local algebras then become
\begin{equation}\label{eq:rel_mom_xcm_ags_app}
\begin{aligned}
    &\mathcal{A}_{k|A}
    =
    \langle X_0,{\tfrac{M}{m_k}}\hat{p}_k\rangle,
    \qquad
    \mathcal{A}_{i|A}
    =
    \langle\hat{x}_i,\hat{p}_{i|k}\rangle;\\
    &\mathcal{A}_{\mathrm{CM}}
    =
    \langle X_0,\hat{P}\rangle,
    \qquad
    \,\,\,\,\,\,\,\,\,\mathcal{A}_{i|A}
    =
    \langle\hat{x}_i-X_0,\hat{p}_{i|k}\rangle.
\end{aligned}
\end{equation}

The operators $\hat{p}_k$ and $\hat{P}$ in the non-relative algebras are not gauge-invariant, since neither of them commutes with the centre of mass position. Therefore, element (III) removes the non-relative algebra in both TPSs. The relational variables in both TPSs commute with the centre of mass constraint and remain accessible.

For $X_0=0$, the constraint sets the centre of mass position to zero, so that, by Eq.~\eqref{eq:relpos_app}, on the physical subspace the positions $\hat{x}_i$ coincide with the positions relative to the centre of mass, $\hat{\chi}_{i|k}$. Both TPSs therefore lead to the same relative algebra, $\mathcal{A}_{i|A}=\langle\hat{\chi}_{i|k},\hat{p}_{i|k}\rangle$. The resulting description is again the relative momentum frame of the PN approach and is indistinguishable from the corresponding alternative basis in the QIT approach for Galilei. For $X_0\neq 0$, the two TPSs differ before the non-relative algebra is discarded. Nevertheless, the second TPS has the same relational content as in the zero sector. Indeed, since on the physical subspace the constraint sets $\hat{x}_{\mathrm{CM}}$ equal to $X_0$, by Eq.~\eqref{eq:relpos_app} the positions $\hat{x}_i-X_0$ coincide with $\hat{\chi}_{i|k}$. The accessible positions of this TPS are thus defined relative to the centre of mass and are independent of the choice of $X_0$. They satisfy $\sum_a m_a\hat{\chi}_{a|k}=0$, where the sum runs over all $N$ particles. The second TPS consequently gives the same relative momentum frame for all values of $X_0$.

The first TPS has a different interpretation. Its absolute positions are restricted to the sector in which the centre of mass position has the definite value $X_0$. After the non-relative algebra is removed, we obtain the gauge-based approach for boosts of Section~\ref{par:rel_mom_boost}, whose relational description is internally indistinguishable from the Operational approach for boosts discussed in Section~\ref{par:OP_EP_boost}, provided that the global state associated with Eve is prepared in a definite centre of mass position sector. The transformation between perspectives is given by Eq.~\eqref{eq:QRF_boost}. As for $P_0$ in Section~\ref{app:toy_model}, a single value of $X_0$ can be absorbed by a recalibration of the origin of positions, while different values can be told apart by the internal agents with a fixed calibration.

\section{Accessibility of the total momentum through communication}\label{app:total_P}

In this appendix we use a simple example to clarify in which sense the total momentum can be accessed by internal agents, as found in Ref.~\cite{hamette_accessibility_2026_c}, and how this depends on the choice of the three elements characterizing our algebraic framework. In particular, the possibility of deducing the total charge is found to be in perfect accordance with the symmetry and the accessible observables singled out by the three elements. Consider three particles $A$, $B$ and $S$, where $A$ and $B$ serve as Alice's and Bob's references and $S$ is another system. Since we consider only three particles, we use these labels in place of $k$ and $h$ in the subscripts, so that, for instance, $A|A$ denotes the reference subsystem $k|A$ with $k=A$, generated by $\langle\hat x_A,\hat P\rangle$, and not the ``extra particle'' algebra $\mathcal{A}_{A|A}$ of Section~\ref{par:rel_pos_mom}. Let Eve prepare
\begin{equation}\label{eq:eve_state_totP}
    \ket{\psi}^{E}
    =
    \frac{1}{\sqrt2}
    \left(\ket{x_1}_A\ket{z_1}_B\ket{y_1}_S+e^{i\phi}\ket{x_2}_A\ket{z_2}_B\ket{y_2}_S\right),
\end{equation}
and then project it onto a definite total momentum $P$, as assumed in Section~\ref{par:Op_tr} and in Ref.~\cite{hamette_accessibility_2026_c},
\begin{equation}\label{eq:eve_state_totP_proj}
    \ket{\psi}^{E,P}=\delta(\hat P-P)\ket{\psi}^{E}=\frac{1}{\sqrt2}\int \mathrm{d}x\,e^{-iPx}
    \left(\ket{x_1-x}_A\ket{z_1-x}_B\ket{y_1-x}_S+e^{i\phi}\ket{x_2-x}_A\ket{z_2-x}_B\ket{y_2-x}_S\right),
\end{equation}
up to a normalization factor. This projection is effectively part of the state preparation performed by Eve. Although it is mathematically equivalent to the projection used in the gauge-based model, its interpretation is different. There, element (I) is implemented by imposing a constraint on a redundant kinematical state, which defines the physical subspace of the theory rather than selecting a particular preparation (see Sections~\ref{par:og_PN} and~\ref{par:gen_PN}, and Eq.~\eqref{eq:phys_proj_app}).

Throughout, we consider the situation of Section~\ref{sec:persp}. For each preparation, Alice and Bob reconstruct their relational states by measuring many copies, and repeat this for many different runs, keeping the same momentum calibration and comparing their results through classical communication. However, they have no information about how Eve prepares the states, or whether she even exists. Therefore they in principle know nothing about the values of $\phi$ and $P$, nor any relation between different runs. Any such information would concern the external structure, which is not available within the Perspectival approach.

\paragraph{Relative positions -- absolute momenta}
In the TPS associated with Alice, obtained with the unitary in Eq.~\eqref{eq:triv}, the state factorizes, up to normalization, as $\ket{P}_{A|A}\otimes\ket{\psi}^{P}_{BS|A}$. By employing discard-option ($\alpha$) through a partial trace of the $A|A$ subsystem, we get, up to a global phase, the relational state in the \textbf{Operational approach for translations} (Section~\ref{par:Op_tr}):
\begin{equation}\label{eq:rel_ket_A_totP}
    \ket{\psi}^{P}_{BS|A}
    =
    \frac{1}{\sqrt2}
    \left(\ket{s_1}_{B|A}\ket{y_1-x_1}_{S|A}
    +e^{i\theta_A}\ket{s_2}_{B|A}\ket{y_2-x_2}_{S|A}\right),
    \qquad \theta_A:=\phi+P(x_1-x_2),
\end{equation}
where $s_n:=z_n-x_n$ is the position of Bob's reference relative to Alice's in branch $n$. Analogously, for Bob,
\begin{equation}\label{eq:rel_ket_B_totP}
    \ket{\psi}^{P}_{AS|B}
    =
    \frac{1}{\sqrt2}
    \left(\ket{-s_1}_{A|B}\ket{y_1-z_1}_{S|B}
    +e^{i\theta_B}\ket{-s_2}_{A|B}\ket{y_2-z_2}_{S|B}\right),
    \qquad \theta_B:=\phi+P(z_1-z_2).
\end{equation}
The $P$ dependence of the relative phase enters through the position of each agent's own reference particle, which is the position appearing in the non-relative algebra $\mathcal{A}_{k|A}=\langle\hat x_k,\hat P\rangle$. It is therefore perspective dependent, and the two relational kets are connected by the extended QRF transformation of Eq.~\eqref{eq:gen_QRF_app}, whose $P$ dependence compensates exactly for the different relative phases.

By state tomography of their accessible observables, Alice and Bob can each determine the relative phase between the two branches, $\theta_A$ and $\theta_B$. Neither phase alone reveals $P$, since the preparation phase $\phi$ is unknown to them. Their difference, however, does not depend on $\phi$:
\begin{equation}\label{eq:P_from_phases}
    \theta_A-\theta_B=P\,(x_1-x_2-z_1+z_2)
    \quad\Longrightarrow\quad
    P=\frac{\theta_A-\theta_B}{s_2-s_1},\quad s_1\neq s_2.
\end{equation}
By comparing their relational states through classical communication, Alice and Bob thus access the total momentum, which neither can access individually. In principle, the value they find could also stem from a different calibration of their momenta, which, as Eq.~\eqref{eq:recal_S} shows, shifts the value of $P$ in the transformation between their perspectives. Once Alice and Bob have calibrated their momenta beforehand, removing any such shift, the value they observe corresponds instead to the physical total momentum. For $s_1=s_2$, instead, Bob's reference has the same position relative to Alice's in both branches. Changing perspective then translates both branches by the same amount, which only adds a global phase, so that $\theta_A=\theta_B$ and the total momentum cannot be inferred.

The total momentum, which Alice and Bob can access from the states above only through communication, is directly accessible to each of them in the \textbf{Compositional approach for translations} (Section~\ref{par:EP_tr}), where it plays the role of the ``extra particle''. That approach is obtained instead through discard-option ($\beta$), namely the dephasing channel in the eigenbasis of $\hat P$ of Eq.~\eqref{eq:deph_chan}, applied to the same TPS. In that case, the total momentum enters the QRF transformation, Eq.~\eqref{eq:U_AB_rpam}, as an accessible operator rather than as a parameter inferred through communication.

Therefore, the fact that Alice and Bob can deduce the total momentum is completely coherent with the choice of element (II) producing this TPS, which implies that \emph{the agents access the same reference for momentum as Eve, i.e.\ the absolute momenta}. It is thus \emph{not surprising that the total momentum is in principle accessible from the internal perspectives}. This also explains why the relational Perspectival description obtained in this case corresponds only to translation symmetry and allows for absolute momentum measurements (as is indeed also specified in Ref.~\cite{hamette_accessibility_2026_c}). Nevertheless, it is interesting to notice that if one does not allow the agents to directly access the total momentum as the ``extra particle'' system, neither of them can deduce its value alone. By communicating, however, they can do so in two ways. They can combine their momentum measurements, since Alice has access to $\hat p_B$ and $\hat p_S$, and Bob to $\hat p_A$, as we argued for the Extended PN approach (see Section~\ref{par:gen_PN}). Alternatively, they can compare the relative phases above, which amounts to deriving the QRF transformation connecting their perspectives (see Section~\ref{sec:persp}). Furthermore, in the Operational approach for translations, if Eve prepares a general global state that is not an eigenstate of the total momentum, the total momentum has no definite value, and a unitary connecting the two perspectives is not guaranteed to exist.

\paragraph{Relative positions -- centre of mass momenta}
In Alice's TPS of Eq.~\eqref{eq:rel_pos_COM_LO_AL_A}, which contains the centre of mass subsystem and is obtained through $\mathcal{U}^{rp/com}_{E\to A}$, each branch is mapped to $\ket{c_n}_{\mathrm{CM}}\ket{s_n}_{B|A}\ket{y_n-x_n}_{S|A}$, where the centre of mass position in branch $n$ is
\begin{equation}
    c_n:=\frac{m_Ax_n+m_Bz_n+m_Sy_n}{M},\qquad M:=m_A+m_B+m_S.
\end{equation}
Since the state has been prepared as an eigenstate of the total momentum, it factorizes, up to normalization, as $\ket{P}_{\mathrm{CM}}\otimes\ket{\psi}^{P}_{BS|A}$, with the centre of mass subsystem written in the eigenbasis of $\hat P$. In this case the discard-options ($\alpha$) and ($\beta$) both coincide with the partial trace of the centre of mass subsystem, yielding the relational state in the \textbf{QIT approach for Galilei} (see Section~\ref{par:QIT_gal})
\begin{equation}\label{eq:rel_ket_A_totP_com}
    \ket{\psi}^{P}_{BS|A}
    =
    \frac{1}{\sqrt2}
    \left(\ket{s_1}_{B|A}\ket{y_1-x_1}_{S|A}
    +e^{i\theta}\ket{s_2}_{B|A}\ket{y_2-x_2}_{S|A}\right),
    \qquad \theta:=\phi+P(c_1-c_2),
\end{equation}
and analogously for Bob,
\begin{equation}\label{eq:rel_ket_B_totP_com}
    \ket{\psi}^{P}_{AS|B}
    =
    \frac{1}{\sqrt2}
    \left(\ket{-s_1}_{A|B}\ket{y_1-z_1}_{S|B}
    +e^{i\theta}\ket{-s_2}_{A|B}\ket{y_2-z_2}_{S|B}\right).
\end{equation}
The $P$ dependence now enters through the centre of mass positions, which appear in both TPSs before the trace, since $\mathcal{A}_{\mathrm{CM}}=\langle\hat x_{\mathrm{CM}},\hat P\rangle$ is the same non-relative algebra for Alice and Bob. The relative phase is therefore perspective independent and the two kets are connected by the $P$-independent QRF transformation of Giacomini et al.~\cite{giacomini_quantum_2019_c}, Eq.~\eqref{eq:QRF_persp_app}. \emph{No comparison of relational states can thus reveal the total momentum}. Moreover, the $P$ dependence of each relational ket can always be absorbed into the unknown preparation phase, $\phi\mapsto\phi+P(c_1-c_2)$, so that the set of relational states available in a sector $P\neq0$ coincides with the one available for $P=0$. The same holds for any global state, whether or not it is an eigenstate of $\hat P$, since the transformation between Alice's and Bob's relational descriptions never depends on $P$. This case also corresponds to the original Perspectival approach of Ref.~\cite{giacomini_quantum_2019_c}.

Note that this conclusion does not rely on Alice and Bob having access to a single preparation. Suppose that, besides the state above, Eve prepares a second one with the same total momentum and opposite phase $-\phi$, and that, contrary to the rules established above, Alice is told about this. Adding the two reconstructed phases, she would obtain
\begin{equation}
    \theta+\theta'=2P(c_1-c_2),
\end{equation}
which still involves the displacement $c_1-c_2$ of the centre of mass position between the two branches, a quantity belonging to the centre of mass algebra and thus not accessible to her. She therefore cannot isolate $P$, and to her the second state simply looks like a different preparation. The same holds for Bob, and communication does not help, since the two phases coincide. Nor can they combine their momentum measurements, as in the Operational approach for translations, since they only access the momenta relative to the centre of mass, which always add up to zero. More generally, $P$ can be inferred from the relational phases only when it multiplies a quantity accessible to the agents, which in this example happens only for the difference $\theta_A-\theta_B$ of Eq.~\eqref{eq:P_from_phases} in the Operational approach for translations. There too, a single agent cannot infer $P$ from two such runs, since $\theta_A+\theta_A'=2P(x_1-x_2)$ depends on the absolute positions of Alice's reference in the two branches, so that communication is necessary.

\paragraph{Gauge-based derivation}
Let us now consider the standard quantization procedure for gauge theories~\cite{henneaux_quantization_1992}. We start by applying the \textbf{Original Perspective Neutral} procedure presented in Ref.~\cite{vanrietvelde_change_2020} (see Appendix~\ref{app:gauge_models}), which yields exactly the same result as the one obtained within our framework (Section~\ref{par:og_PN}). We take as the kinematical state $\ket{\psi}^{\text{kin}}$ the state in Eq.~\eqref{eq:eve_state_totP} with the phase $\phi$ replaced by a generally different $\phi'$. We then project onto the physical subspace by applying $\delta(\hat P)$, i.e.\ the projection onto the trivial momentum sector, yielding up to normalization
\begin{equation}\label{eq:PN_state_totP}
    \ket{\psi}^{\text{phys}}=\delta(\hat P)\ket{\psi}^{\text{kin}}=\frac{1}{\sqrt2}\int \mathrm{d}x\,
    \left(\ket{x_1-x}_A\ket{z_1-x}_B\ket{y_1-x}_S+e^{i\phi'}\ket{x_2-x}_A\ket{z_2-x}_B\ket{y_2-x}_S\right).
\end{equation}
To get the Perspectival states, we then just need to apply the Schr\"odinger reduction map $\mathcal{R}_S^{(k)}(0)=\sqrt{2\pi}\,\bra{0}_k$ (Appendix~\ref{app:gauge_models}), yielding
\begin{align}
   \ket{\psi}^{(A)}_{BS}&= \mathcal{R}_S^{(A)}(0)\ket{\psi}^{\text{phys}}
    =
    \frac{1}{\sqrt2}
    \left(\ket{z_1-x_1}_{B|A}\ket{y_1-x_1}_{S|A}
    +e^{i\phi'}\ket{z_2-x_2}_{B|A}\ket{y_2-x_2}_{S|A}\right),
    \label{eq:PN_rel_A_totP}\\
   \ket{\psi}^{(B)}_{AS}&= \mathcal{R}_S^{(B)}(0)\ket{\psi}^{\text{phys}}
    =
    \frac{1}{\sqrt2}
    \left(\ket{x_1-z_1}_{A|B}\ket{y_1-z_1}_{S|B}
    +e^{i\phi'}\ket{x_2-z_2}_{A|B}\ket{y_2-z_2}_{S|B}\right).
    \label{eq:PN_rel_B_totP}
\end{align}
These relational kets are exactly equivalent to Eqs.~\eqref{eq:rel_ket_A_totP_com} and~\eqref{eq:rel_ket_B_totP_com} upon identifying $\phi'=\phi+P(c_1-c_2)$. This means that the Original PN procedure yields relational states that are operationally indistinguishable, for the internal perspectives, from those of the QIT approach for Galilei, and the total momentum cannot be measured even upon communication. Hence, even if Eve projects onto a non-zero eigenstate of $\hat P$, the relational description obtained in the QIT approach for Galilei from her prepared state is equivalent to the one obtained in the Original PN approach from a different kinematical state. The kinematical state of the PN approach is thus in general different from the state prepared by Eve, but the two yield the same internal perspectives, and since the agents do not have access to the external state, they will never be able to distinguish the two.

Of course, the states of the Operational approach for translations, Eqs.~\eqref{eq:rel_ket_A_totP} and~\eqref{eq:rel_ket_B_totP}, cannot be obtained in this way, since no single choice of $\phi'$ reproduces both $\theta_A$ and $\theta_B$ unless $x_1-x_2=z_1-z_2$, i.e.\ $s_1=s_2$. They are instead obtained with the \textbf{Extended Perspective Neutral} procedure of Ref.~\cite{hamette_accessibility_2026_c} (Section~\ref{par:gen_PN}), projecting the kinematical state with $\phi'=\phi$ onto the sector $P_0=P$ and then applying the Schr\"odinger reduction map:
\begin{equation}\label{eq:extPN_rel_totP}
    \mathcal{R}_S^{(A)}(0)\,\delta(\hat P-P)\ket{\psi}^{E}
    = e^{-iPx_1}\ket{\psi}^{P}_{BS|A},
    \qquad
    \mathcal{R}_S^{(B)}(0)\,\delta(\hat P-P)\ket{\psi}^{E}
    = e^{-iPz_1}\ket{\psi}^{P}_{AS|B},
\end{equation}
which, up to a global phase, are exactly the states in Eqs.~\eqref{eq:rel_ket_A_totP} and~\eqref{eq:rel_ket_B_totP}.

\paragraph{Operational meaning of the total momentum}

In practice, physical statements always rest on implicit background assumptions: one works with several runs, calibrates the apparatuses, and reaches conclusions through repeated trials, estimates and cross-checks. The conditions above make these assumptions explicit for this setting, and within them we can now state the meaning of the total momentum for the internal agents. Even in the Operational approach for translations and in the Extended PN approach, within a single sector the $P$ dependence of the transformation can always be absorbed into a relative calibration of Alice's and Bob's momenta (see Eq.~\eqref{eq:recal_S}), so that the value obtained from Eq.~\eqref{eq:P_from_phases}, or by combining their momentum measurements, is only defined relative to that calibration. Therefore \textit{within the Perspectival approach associated with the internal agents, the value of the total momentum in a single sector has no operational meaning.} What has operational meaning is a change of the total momentum value between different runs with a fixed calibration, since such a change can no longer be absorbed. Whether it can be detected is determined by elements (II) and (III). It can in the Operational and Compositional approaches for translations and in the Extended PN approach, but not in the QIT approach for Galilei and the Original PN approach, where the transformation never depends on $P$.

\paragraph{The role of the elements}
The above results allow us to clarify a recurring discussion in the literature. Symmetry-based approaches imposing only translation invariance allow states supported on multiple total momentum sectors, while the Original PN approach forces the physical states into the trivial sector. This raised the question of why only the zero sector should be singled out, motivating the proposal of Ref.~\cite{hamette_accessibility_2026_c}. Furthermore, the two approaches were compared in several works~\cite{castro-ruiz_interpreting_2025_c,castro-ruiz_relative_2025,doat_what_2026}, concluding that they yield incompatible results, since in the former the total momentum can be non-zero, while in the latter it is always zero, therefore suggesting that either the gauge-based or the symmetry-based approach (also referred to as the strong and weak approaches) should be preferred over the other in certain situations.

Our framework resolves this discussion by separating two questions that were conflated in these comparisons. The first is whether the total momentum is physically accessible to the internal agents. As shown above, this is not decided by element (I), but by elements (II) and (III), and ultimately by what the agents observe. In fact, for both choices of element (I) there are approaches in which a change of total momentum is detectable, namely the Operational approach for translations and the Extended PN approach, and approaches in which it is not, namely the QIT approach for Galilei and the Original PN approach. The second question is how the projection onto a definite sector is interpreted, and only this depends on element (I). While in symmetry-based approaches it is a preparation performed by Eve, in gauge-based approaches it is part of the definition of the model. The two interpretations are mathematically identical and operationally indistinguishable for the internal agents. Moreover, the comparisons above involve approaches to different symmetries, since the Original PN approach describes a model with Galilei invariance, not with translation invariance alone. The gauge-based counterpart of the Operational approach for translations is instead the Extended PN approach (Sections~\ref{par:gen_PN} and~\ref{app:toy_model}), which is the model for translations implicitly considered in Ref.~\cite{hamette_accessibility_2026_c}. Arguing in favour of one choice of element (I) over the other on the basis of the total momentum is therefore unjustified. At least in the idealized setting considered here, this choice is purely a matter of belief of the internal agents.
\end{document}